%% file: main_arxiv.tex
\documentclass[a4paper, notitlepage, 12pt]{article}
\usepackage{geometry}
\fontfamily{times}
\usepackage{setspace,relsize}               
\usepackage{moreverb}                        
\usepackage{xurl}
\usepackage{hyperref}
\hypersetup{colorlinks=true,citecolor=magenta}
\usepackage{amsmath}
\usepackage{mathtools} 
\usepackage{amsthm}
\usepackage{amssymb}
\usepackage{indentfirst}
\usepackage{todonotes}
\usepackage[authoryear,round]{natbib}
\usepackage[pdftex]{lscape}
\usepackage[utf8]{inputenc}
\usepackage{algpseudocode}
\usepackage{booktabs}
\usepackage{multirow}
\usepackage{array}
\usepackage[T1]{fontenc}
\usepackage{algorithm}
\usepackage{algpseudocode}
\usepackage{physics}
\usepackage{scalerel}
\usepackage{stackengine}
\usepackage{enumerate}
\usepackage{enumitem}
\usepackage{float}
\usepackage{libertine}
\usepackage[libertine]{newtxmath}

\usepackage{xcolor}
\usepackage{pagecolor}
\usepackage{lipsum}  

\usepackage [autostyle, english = british]{csquotes}
\MakeOuterQuote{"}

\title{\vspace{-9ex}\centering \bf Variational approximations for the normalised power prior}
\author{
Yure Oliveira$^1$, Ezequiel Braga$^1$, Xinxin Chen$^2$,\\ Diego Mesquita$^1$, Joseph Ibrahim$^2$, Luiz Max Carvalho$^{1,2}$
\footnote{
Corresponding author (\href{mailto:lmax.fgv@gmail.com}{lmax.fgv@gmail.com})\\
1 - School of Applied Mathematics, Getulio Vargas Foundation, Brazil.\\
2 - Department of Biostatistics, University of North Carolina Chapel Hill, Chapel Hill, North Carolina,  27599-7420, United States of America.}
}

\DeclareMathOperator*{\argmin}{arg\,min}
\DeclareMathOperator*{\argmax}{arg\,max}
\DeclareMathOperator{\E}{\mathbb{E}}
\DeclareMathOperator{\R}{\mathbb{R}}
\newtheorem{theorem}{Theorem}[]
\newtheorem{corollary}{Corollary}[]
\newtheorem{lemma}{Lemma}[]
\newtheorem{proposition}{Proposition}[]

\begin{document}
\maketitle

\begin{abstract}

Borrowing information from previous studies in a principled manner is a fundamental problem in the Bayesian analysis of randomised clinical trials (RCTs) and statistical analyses more broadly.
The normalised power prior (NPP) has emerged as an important method for eliciting informative prior distributions by raising the likelihood of the historical data to a discounting factor between zero and one -- it is thus a variation of the larger class of Gibbs posteriors, here employed as a prior.
Despite its popularity, adoption of the NPP is hampered by double intractability induced by the need to compute the prior normalisation constant.
Moreover, current approximate methods do not scale well with model dimension or data size because they depend on approximating high-dimensional integrals with respect to the power prior for many values of the discounting factor.
In this paper we first establish a number of important asymptotic results about the power prior (PP) and its normalised version, including a Bernstein--von Mises theorem.
This then motivates the development of variational approximations, for which we give concentration guarantees when the historical and current data are compatible.
We finish by providing empirical evidence that the variational normalised power prior (VNPP) works well in real-world settings including model selection in logistic regression to evaluate HIV treatment protocols and survival analysis in melanoma trials.

\end{abstract}

\tableofcontents

\input{001-intro}
\input{002-asymptotics}
\input{003-variational}
\input{004-experiments}
\input{005-discussion}

\section*{Code availability} 

All the code to reproduce our empirical examples can be found at~\url{https://github.com/yure-sdo/variational_npp}.

\section*{Acknowledgements}
YO, EB and LMC acknowledge funding from the School of Applied Mathematics, Getulio Vargas Foundation.
YO acknowledges a PICME scholarship from CNPq.
EB was partly funded by a CNPq MSc scholarship.
LMC was partly funded by FAPERJ (Grants No.~260003\slash 013252\slash 2024 and 260003\slash 005679\slash 2023) and CNPq (Grant No.~303625\slash 2026-0).

\bibliography{refs}

\input{app}

\end{document}

%% file: 001-intro.tex
\section{Introduction}
\label{sec:intro}

A major strength of the Bayesian approach to statistical inference is the ability to incorporate external and/or historical information and to update beliefs sequentially in a straightforward and principled manner~\citep{Berger2013,Gelman2013}.
Within the realm of randomised clinical trials (RCTs), the importance of Bayesian methods has recently been acknowledged by the United States Food and Drug Administration (FDA) guidances "for industry on complex innovative trial designs" \citep{FDA2020} and the "use of Bayesian methodology in clinical trials of drug and biological products" \citep{FDA2026}, marking a shift in the attitude towards Bayesian methods for RCT design and analysis~\citep{Lee2026}.

In this context, Bayesian methods lend themselves particularly well to incorporating information from previous trials in the form of historical data.
Although many methods exist~\citep{Lesaffre2024}, the power prior -- introduced by \cite{Ibrahim2000} and given formal optimality grounding by~\cite{Ibrahim2003} -- provides a widely adopted semi-automatic mechanism for incorporating historical data into a Bayesian analysis~\citep{Chen2024,Chen2026}.
The core construction raises the likelihood of the historical data to a discounting factor $\eta \in [0, 1]$, yielding an informative prior on the model parameters $\theta$.
This interpolates between complete disregard of the historical evidence ($\eta=0$) and its full incorporation ($\eta=1$), and admits interpretation as a measure of commensurability between past and present studies.
\cite{Ibrahim2003} established that this construction is optimal in the sense that the resulting posterior minimises a convex combination of two Kullback--Leibler divergences, one anchored at the no-borrowing posterior and the other at the posterior obtained by pooling the historical and current data entirely -- see also~\cite{Ye2022}.
Importantly, the power prior provides a semi-automatic way of leveraging information from historical or external data without the need for specifying a full hierarchical structure for the current and historical datasets, although in some situations it is possible to show a mapping between a Bayesian hierarchical model (BHM) and the power prior~\citep{Chen2006}.

Selecting the fractional power is central to the power prior and has many parallels in the statistical literature, albeit from a different perspective, mostly concerned with model misspecification. 
For instance, \cite{Holmes2017} propose picking the fractional power based on the expected Fisher information \textit{a priori}, while one of the approaches discussed in \cite{Miller2019} suggests setting it based on the relative entropy between the correct and the misspecified models.
\cite{Grunwald2012} investigates setting the power so as to minimise the posterior expected loss of prediction -- see also \cite{Grunwald2017} and Section~F of their supplementary material.
\cite{Bissiri2016} discuss generalised updates, including fractional posteriors, and their paper is a key reference in the generalised Bayesian literature -- see Section~\ref{sec:asymptotics}.
A key difference from our setting, however, is that we have two separate datasets (`historical' and `current', see below) and we are interested in a different question, related to misspecification but not encompassed by it, namely how much to borrow from the historical dataset in order to provide a Bayesian analysis of the current data.

The need for taking the discrepancy between the two data sources into account then motivates the development of \emph{adaptive} borrowing strategies, i.e., learning how much to borrow from the discrepancy between the datasets~\citep{Lesaffre2024} -- this is the so-called Bayesian dynamic borrowing (BDB).
When the discounting factor is treated as unknown and jointly estimated from the combined data, however, one needs to retain the normalising constant of the power prior in the posterior density~\citep{Neuenschwander2009}, leading to the normalised power prior and creating a doubly intractable problem \citep{Carvalho2021}.
For general models where this normalising constant is not known in closed form, the main approach is to view it as a function $c_0(\eta)$, estimate it on a grid of values of $\eta$ and interpolate $c_0(\eta)$ on $[0,1]$ \citep{Carvalho2021,Han2023}.
While this approach usually works well in practice and efficient approximations exist for a restricted class of models \citep{Han2023}, it is difficult to provide good theoretical guarantees under this function emulation approach~\citep{Park2018, Park2020}.
Moreover, the approximate normalisation approach does not scale well with model dimensionality, creating a computational bottleneck for the implementation of the NPP.

In this paper we thus take a variational approach~\citep{Blei2017} to the normalised power prior, seeking to use a tractable and flexible variational family to approximate the resulting joint posterior over model parameters and the discounting factor.

\subsection{Contributions}
\label{sec:contrib}

Our contributions to the methodological canon for fractional posteriors and the normalised power prior can be summarised as follows:
\begin{enumerate}
    \item We prove a general Bernstein--von Mises (BvM) theorem (Theorem~\ref{thm:BvM}) for the power posterior resulting from the power prior (fixed $\eta$), and a BvM theorem (Theorem~\ref{thm:npp-consistency}) for the marginal of the model parameters on the normalised power prior (random $\eta$), which extends previous results in the literature and opens the way for variational inference using a multivariate normal variational distribution;
    \item We also prove general concentration results (Theorem~\ref{thm:concentration_eta} and Theorem~\ref{thm:npp-consistency}), showing that the marginal distribution of the discounting parameter concentrates at zero asymptotically when the historical and current data-generating distributions differ;
    \item Finally, we provide a complete variational inference approach to the PP and the NPP, giving concentration guarantees for the variational approximations (Theorem~\ref{thm:concentration}, Proposition~\ref{prop:unif-renyi-bound} and Corollary~\ref{cor:conc-vnpp}), which is then demonstrated on simulated and real-world applications in Section~\ref{sec:experiments}.
\end{enumerate}

The remainder of this paper is organised as follows. A brief review of the main objects and notation used throughout the paper is given in Section~\ref{sec:notation}.
In Section~\ref{sec:asymptotics} we provide a thorough asymptotic analysis of the power prior and its normalised version.
The variational approximations and their guarantees are then discussed in Section~\ref{sec:var_npp}.
The behaviour of the proposed methods is first investigated in linear regression with conjugate priors (Section~\ref{sec:linreg}, an example for which the normalising constant is available in closed form). 
Finally, we illustrate how the VNPP can be used in challenging real-world situations to perform important statistical tasks such as model selection in logistic regression (Section~\ref{sec:logreg}) and survival analysis (Section~\ref{sec:survival}).
Section~\ref{sec:discussion} discusses our findings, their limitations and avenues for future research.

\subsection{Background and notation}
\label{sec:notation}

Let $\{P_\theta : \theta \in \Theta \}$ be a collection of probability distributions with a common dominating measure $\mu$, and put $\dd P_\theta/ \dd \mu = p_\theta$.
We observe two collections of random variables, the historical data $D_0 = (D_0^{(1)}, \dots, D_0^{(n_0)})$, with $n_0$ i.i.d. observations, and the current data $D = (D^{(1)}, \dots, D^{(n)})$, with $n$ i.i.d. observations.
We assume that this model is well specified, that is, there exist two points $\theta_0$ and $\theta_1$ in the parameter space corresponding to the data-generating process: $D_0^{(i)} \sim P_{\theta_0}$ and $D^{(i)} \sim P_{\theta_1}$.
The joint distribution of the observed data is denoted $P_{n,n_0}$.
The likelihoods of the historical and current datasets are denoted $L(D_0 | \theta) = \prod_{i=1}^{n_0} p_\theta(D_0^{(i)})$ and $L(D | \theta) = \prod_{i=1}^n p_\theta(D^{(i)})$, and we write $\ell_n(\theta) = \frac{1}{n}\log{L(D | \theta)}$ and $\ell_{n_0}(\theta) = \frac{1}{n_0}\log{L(D_0 | \theta)}$.

Let $\pi_0$ be a Lebesgue density on $\Theta \subset \mathbb{R}^d$.
For a fixed $\eta \in [0,1]$, the \emph{power prior} \citep{Ibrahim2000, Ibrahim2015} is defined as the probability measure with density
\begin{equation}
\pi_{\scriptscriptstyle \mathrm{PP}}^{(\eta)}(\theta | D_0) := \frac{L(D_0 | \theta)^\eta \pi_0(\theta)}{c_0(\eta)},
\label{eq:pp}
\end{equation}
where $c_0(\eta) = \int L(D_0 | \theta)^\eta \pi_0(\dd \theta)$ is a normalising constant.
The power prior is thus an example of a \emph{fractional posterior}, where a likelihood is raised to a fractional power and combined with a prior via Bayes' rule \citep{Bhattacharya2019, Alquier2020}.

The distribution in \eqref{eq:pp} is then used as a prior for analysing the current data $D$, resulting in the posterior distribution $p_{\scriptscriptstyle \mathrm{PP}}^{(\eta)}(\theta | D, D_0) \propto L(D | \theta) \pi_{\scriptscriptstyle \mathrm{PP}}^{(\eta)}(\theta | D_0)$.
Note that this can also be written as $p_{\scriptscriptstyle \mathrm{PP}}^{(\eta)}(\theta | D, D_0) \propto L(D_0 | \theta)^{\eta} p(\theta | D)$, where $p(\theta | D)$ is the usual posterior using $\pi_0$ as a prior, and thus the distribution $p_{\scriptscriptstyle \mathrm{PP}}^{(\eta)}$ is also a fractional posterior.

Since inferences might be sensitive to the value of $\eta$, one might want to model it as random and assign a prior distribution with density $\pi_A(\eta)$.
The historical data are then used to construct a joint distribution over $\theta$ and $\eta$.
The resulting distribution is called the \emph{normalised power prior} \citep{Duan2006a} and is defined as follows:
\begin{equation}
\pi_{\scriptscriptstyle \mathrm{NPP}}(\theta, \eta \mid D_0) := \pi_{\scriptscriptstyle \mathrm{PP}}^{(\eta)}(\theta \mid D_0) \pi_A(\eta) \propto \frac{L(D_0 \mid \theta)^\eta}{c_0(\eta)}\pi_0(\theta) \pi_A(\eta).
\label{eq:npp}
\end{equation}

Let $\eta \in (0,1)$ and $P,Q$ be probability measures with densities $p = \dd P \dd\mu$ and $q = \dd Q/ \dd\mu$.
The $\eta$-Rényi divergence between $P$ and $Q$ is defined by
\begin{align*}
    & D_\eta(P, Q) = \frac{1}{\eta-1} \log{\int p^\eta q^{1-\eta} \dd\mu}.
\end{align*}
Taking the limit as $\eta \to 1$, we obtain the Kullback--Leibler (KL) divergence between $P$ and $Q$,
\begin{align*}
    & D_{\mathrm{KL}}(P, Q) = \int p \log{\frac{p}{q}} \dd\mu.
\end{align*}

Throughout, $\mathrm{Normal}(m, S)$ and $\phi(\cdot \mid m, S)$ denote the Gaussian distribution and its density with mean $m$ and variance (or covariance matrix) $S$.

%% file: 002-asymptotics.tex
\section{Asymptotic properties of the (normalised) power prior}
\label{sec:asymptotics}

We now investigate the large-sample behaviour of the posterior distributions using the power prior and the normalised power prior as the number of observations goes to infinity.
Beyond providing a principled basis for choosing the variational family, these asymptotic guarantees also stand as an independent theoretical contribution.

There are different possible asymptotic regimes that can be considered:
when $n$ remains fixed and $n_0 \to \infty$ the prior for $\theta$ concentrates at $\theta_0$ \citep{Bhattacharya2019}, and the posterior may also concentrate around $\theta_0$, eventually overwhelming the information from the current dataset;
when $n \to \infty$ and $n_0$ remains fixed, standard asymptotic Bayesian theory \citep{Ghosal2000} applies, and the posterior concentrates around the true parameter $\theta_1$ of the current data.
The historical data contribute only a finite adjustment, which vanishes asymptotically.
Here, we study the case where both $n$ and $n_0$ go to infinity but at a fixed ratio $r = n_0/n$.
This scenario is relevant in practice when both historical and current datasets are large and we wish to borrow information proportionally from each source. 

The power posterior can be seen as a generalised Bayesian update \citep{Bissiri2016} that takes the form $p_{\scriptscriptstyle \mathrm{PP}}^{(\eta)}(\theta \mid D, D_0) \propto e^{n\ell_{n,\eta}(\theta)} \pi_0(\theta)$, where $\ell_{n,\eta}(\theta)  = \ell_n(\theta) + \eta r \ell_{n_0}(\theta)$.
Under the loss function $-\ell_{n,\eta}$, the empirical risk minimiser is
\begin{equation}
    \hat{\theta}_{n,\eta} = \argmin_{\theta \in \Theta} \qty{-\ell_{n,\eta}(\theta)} = \argmax_{\theta \in \Theta} \qty{ L(D\mid\theta)L(D_0 \mid\theta)^\eta}.
    \label{eq:emp_risk_min}
\end{equation}

Denoting $\ell_\eta(\theta) = \E_{\theta_1} [\log p_\theta(X)] + \eta r \E_{\theta_0}[\log p_\theta (X)]$, the population analogue of $\hat{\theta}_{n,\eta}$ is 
\begin{equation}
    \theta_\eta^* = \argmin_{\theta \in \Theta} \qty{ - \ell_\eta(\theta) } = \argmin_{\theta \in \Theta} \qty{ D_{\mathrm{KL}}(P_{\theta_1}, P_\theta) + \eta r D_{\mathrm{KL}}(P_{\theta_0}, P_\theta)}.
    \label{eq:risk_min}
\end{equation}

The parameter $\theta_\eta^*$ represents a \emph{pseudo-true value} under the combined self-information loss functions \citep{Huber1967}, reflecting a compromise between fitting the current data and remaining close to the historical model.
The relative influence of the historical data is modulated by both $\eta$ and $r$.
Throughout, we shall assume that the minimisers in \eqref{eq:emp_risk_min} and \eqref{eq:risk_min} are unique.

To characterise the asymptotic behaviour of $p_{\scriptscriptstyle \mathrm{PP}}^{(\eta)}(\theta \mid D, D_0)$ around $\theta_\eta^*$, we adopt a (uniform) stochastic \emph{local asymptotic normality} (LAN) framework \citep{Vaart2000}.
The LAN condition describes the local shape of the weighted log-likelihood ratio in a neighbourhood of $\theta_\eta^*$, allowing a quadratic approximation analogous to a Taylor expansion in probability.
Formally, there exist nonsingular matrices $V_{\eta}$ and random vectors $\Delta_{n,\eta}$ such that $\sup_{\eta \in [0,1]} \|\Delta_{n,\eta}\|$ is bounded in probability, and for every compact set $\mathcal{H} \subset \R^d$,
\begin{equation}
    \sup_{\eta \in [0,1]}\sup_{h \in \mathcal{H}}\ \left|\
    \log \frac{L(D \mid \theta_\eta^* + h/\sqrt{n}) L(D_0 \mid \theta_\eta^* + h/\sqrt{n})^\eta}{L(D \mid \theta_\eta^*) L(D_0 \mid \theta_\eta^*)^\eta}
    - h^\top V_{\eta} \Delta_{n,\eta} + \frac{1}{2} h^\top V_{\eta} h
    \ \right| \to 0,
    \label{eq:LAN}
\end{equation}
in $P_{n,n_0}$-probability.
Intuitively, \eqref{eq:LAN} states that locally around $\theta_\eta^*$, the log-likelihood behaves like a multivariate quadratic function plus a stochastic linear term.
The following lemma provides sufficient conditions for the LAN property to hold in smooth models.

\begin{lemma}
\label{lemma:LAN}
Suppose that the map $\eta \mapsto \theta_\eta^*$ is continuous and that
$\mathcal T := \{\theta_\eta^*:\eta\in[0,1]\} \subset \operatorname{int}(\Theta).$
Assume that there exists an open set $U$ such that $\mathcal T \subset U$, $\overline U \subset \operatorname{int}(\Theta)$, and, for $i\in\{0,1\}$, the following conditions hold.

\begin{enumerate}[label=\textup{(A\arabic*)}]
    \item For $P_{\theta_i}$-almost every $x$, the map $\theta\mapsto\log p_\theta(x)$ is twice continuously differentiable on $U$.
    Moreover, there exists a measurable function $F$ satisfying $\E_{\theta_i}[F(X)^2]<\infty$ such that, for every $\theta\in U$, $\|\nabla_\theta \log{p_\theta}(X)\|+\|\nabla^2_\theta \log{p_\theta}(X)\| \leq F(X).$

    \item The matrices $\mathcal{I}_{i,\eta} := -\E_{\theta_i}[\nabla^2_{\theta} \log{p_\theta}(X) \eval_{\theta = \theta_{\eta}^*}]$ are continuous in $\eta$, and there exists $c>0$ such that $ \inf_{\eta\in[0,1]} \lambda_{\min}(\mathcal{I}_{1,\eta}+\eta r\mathcal{I}_{0,\eta}) \geq c$.

    \item The empirical maximisers satisfy $\sup_{\eta\in[0,1]} \|\hat\theta_{n,\eta}-\theta_\eta^*\| \xrightarrow{P_{n,n_0}}0.$
\end{enumerate}

Then \eqref{eq:LAN} holds with $\Delta_{n,\eta} = \sqrt{n}(\hat\theta_{n,\eta} - \theta_\eta^*)$ and $V_\eta = \mathcal{I}_{1,\eta}+\eta r\mathcal{I}_{0,\eta}$.
\end{lemma}

The conditions of Lemma~\ref{lemma:LAN} are similar to those under which \citet{Kleijn2012} establish local asymptotic normality in misspecified situations.
A simple set of sufficient conditions for (A1) and (A2) is available in smooth, strongly concave models:
if $\Theta$ is open and convex, and for $P_{\theta_0}$- and $P_{\theta_1}$-almost every $x$, the map $\theta\mapsto\log p_\theta(x)$ is twice continuously differentiable with derivatives up to order two dominated uniformly in $\theta$ by a square-integrable envelope,
then (A1) holds, and the uniform law of large numbers applies to the likelihood and its first two derivatives on compact subsets of $\Theta$.
If, in addition, there exists $c>0$ such that $-\E_{\theta_1}\left[\nabla^2 \log p_\theta(X)\right] - \eta r\,\E_{\theta_0}\left[\nabla^2 \log p_\theta(X)\right] \succeq c I_d$
for every $\eta\in[0,1]$ and every $\theta$ in a neighbourhood of $\{\theta_\eta^*:\eta\in[0,1]\}$, then (A2) holds.
Finally, (A3) follows from standard uniform consistency results for $M$-estimators; for example, it is sufficient that $\ell_{n,\eta}$ converges uniformly to $\ell_\eta$ on compact subsets of $\Theta$ and that the empirical maximisers remain in a common compact set with probability tending to one (see Lemma~\ref{lemma:unif_conv_theta_hat} in Appendix~\ref{app:sec:proofs}).

\begin{theorem}[Bernstein--von Mises for the power posterior]
    \label{thm:BvM}
    Suppose that the map $\eta \mapsto \theta_\eta^*$ is continuous and
    $\{\theta_\eta^* : \eta \in [0,1]\} \subset \operatorname{int}(\Theta)$.
    Suppose that the LAN property \eqref{eq:LAN} holds with $\Delta_{n,\eta} = \sqrt{n}(\hat\theta_{n,\eta} - \theta_\eta^*)$, and $V_\eta$ with $\inf_{\eta \in [0,1]} \lambda_{\min}(V_\eta) > 0$.
    Assume that $\pi_0$ is continuous and positive and that the power posterior concentrates at rate $\sqrt{n}$ uniformly in $\eta$, in the sense that, for every deterministic sequence $M_n \to \infty$, $\sup_{\eta \in [0,1]} p_{\scriptscriptstyle \mathrm{PP}}^{(\eta)}(\sqrt{n} \|\theta - \theta_\eta^*\| > M_n \mid D, D_0) \to 0$ in $P_{n,n_0}$-probability.
    Then
    \[
        \sup_{\eta \in [0,1]} d_{\mathrm{TV}}
        \qty(p_{\scriptscriptstyle \mathrm{PP}}^{(\eta)}(\cdot\mid D,D_0), \phi\qty(\cdot\mid \hat\theta_{n,\eta}, V_\eta^{-1}/n)) \to 0
    \]
    in $P_{n,n_0}$-probability, where $\phi(\cdot \mid \hat{\theta}_{n,\eta}, V_{\eta}^{-1}/n)$ is the density of a multivariate normal with mean $\hat{\theta}_{n,\eta}$ and covariance $V_{\eta}^{-1}/n$.
\end{theorem}

Theorem~\ref{thm:BvM} generalises the classical Bernstein--von Mises result to the case where power posteriors incorporate discounted historical information.
This is in contrast to the usual literature \citep[e.g.,][]{Medina2022, Kleijn2012}, where a single dataset is considered; in our setting one must consider both the historical data in the fractional posterior and the current data.
For each fixed $\eta$, a similar result could be obtained by applying the theory for generalised posteriors developed by \citet{Miller2021};
here, however, we establish the approximation uniformly in $\eta \in [0,1]$, which is required for our subsequent analysis of the normalised power prior.

The uniform $\sqrt{n}$-concentration condition is not restrictive in smooth models. Lemma~\ref{lemma:unif-conc-rate} in Appendix~\ref{app:sec:proofs} proves it under conditions (A1)--(A3) of Lemma~\ref{lemma:LAN} together with conditions (B1)--(B3) of Theorem~\ref{thm:concentration_eta}.

The role of $\eta$ can be understood in terms of both the location and dispersion of the power posterior.
As $\eta$ increases, the historical data exert greater influence on the posterior mode;
when the historical and current distributions differ, this introduces an asymptotic bias for inference on $\theta_1$.
At the same time, increasing $\eta$ increases the weighted curvature and thus typically reduces the posterior variance.
This reduction in posterior dispersion, however, should not in general be interpreted as an equivalent gain in frequentist efficiency.
Because the historical likelihood is fractionally weighted, the posterior covariance need not coincide with the sampling covariance of its centring sequence, so credible regions are not necessarily asymptotically calibrated as confidence regions.

Now we consider the posterior distribution of the discounting factor $\eta$ itself under the normalised power prior.
When the historical and current data-generating processes differ (i.e., $P_{\theta_1} \neq P_{\theta_0}$), we expect the posterior to assign vanishing mass to the event $\eta > \varepsilon$ for every $\varepsilon > 0$, effectively downweighting the historical information~\citep{Ibrahim2015,Ye2022,Pawel2023}.
Theorem \ref{thm:concentration_eta} states that when the historical and current data are generated from distinct distributions, the posterior of $\eta$ under the normalised power prior asymptotically places all its mass on discounting factors $\eta$ arbitrarily close to zero.
It is, to the best of our knowledge, the most general result in this direction. 
Similar results have been proven for the exponential family (Theorem 2.1 in \cite{Shen2026}) and for specific models, such as the normal location and binomial models~\citep{Pawel2023}.

\begin{theorem}
\label{thm:concentration_eta}
Suppose that $P_{\theta_1} \neq P_{\theta_0}$, that the densities $\pi_0$ and $\pi_A$ are continuous and positive, and that the map $(\theta,\eta) \mapsto \ell_\eta(\theta)$ is jointly continuous. 
Assume there exist a compact set $K \subset \Theta$ and $\kappa > 0$ satisfying the following conditions: \footnote{The expressions in conditions (B2)--(B4) may be non-measurable. These statements must then be understood in outer probability.}
\begin{enumerate}[label=\textup{(B\arabic*)}]
    \item $ \{\theta_0\} \cup \{\theta_\eta^* : \eta \in [0,1]\} \subset \operatorname{int}(K)$.
    \item $ \sup_{\eta\in[0,1]} \sup_{\theta\in K} |\ell_{n,\eta}(\theta) - \ell_\eta(\theta)| \xrightarrow{P_{n,n_0}} 0.$
    \item $ P_{n,n_0} \qty( \sup_{\eta\in[0,1]} \qty{ \sup_{\theta \in K^C} \ell_{n,\eta}(\theta) - \ell_\eta(\theta_\eta^*) } \leq -\kappa ) \to 1. $
    \item $\hat\ell_{n_0} := \sup_{\theta\in\Theta}\ell_{n_0}(\theta) = O_{P_{\theta_0}}(1).$
\end{enumerate}

Then, for every $0 <\lambda < D_{\mathrm{KL}}(P_{\theta_1}, P_{\theta_1^*}) + rD_{\mathrm{KL}}(P_{\theta_0}, P_{\theta_1^*})$, there exists $Q_n = O_{P_{n,n_0}}(1)$ such that $p(\eta>\varepsilon\mid D,D_0) \leq Q_n e^{-\lambda n\varepsilon}$
simultaneously for every $\varepsilon\in(0,1]$.
In particular,
\[
\lim_{M\to\infty} \limsup_{n\to\infty} P_{n,n_0} \qty( p_{\scriptscriptstyle \mathrm{NPP}}(\eta>M/n\mid D,D_0)>\delta ) =0
\]
for every $\delta>0$.
Thus the posterior contracts to zero at rate $n^{-1}$.
\end{theorem}

In the setting of concave and coercive log-likelihoods, conditions (B1)--(B4) admit relatively simple sufficient conditions.
We may take $K=\bar B(0,M)$, with $M$ sufficiently large that $\theta_0\in\operatorname{int}(K)$ and
$\ell_\eta(\theta) < \inf_{\eta\in[0,1]}\ell_\eta(\theta_\eta^*)-\kappa$ for every $\eta\in[0,1], \|\theta\|>M$ for some $\kappa>0$.
This gives (B1) and provides the population separation underlying (B3).
For (B2), note that, for each fixed $\theta$, the function $\ell_{n,\eta}(\theta)-\ell_\eta(\theta)$ is affine in $\eta$, so its absolute value is convex in $\eta$ and its supremum over $\eta\in[0,1]$ is attained at one of the endpoints.
At the two endpoints, the empirical criteria are concave in $\theta$, so pointwise convergence in probability to their finite population limits implies uniform convergence over any compact set \citep[Theorem II.1]{Andersen1982}.
Taking the maximum of the two endpoint errors therefore establishes (B2).
Condition (B4) requires only that the maximised normalised historical log-likelihood be stochastically bounded.
This condition is satisfied, for example, whenever the empirical historical criterion is coercive with probability tending to one, its maximisers remain in a fixed compact set with probability tending to one, and $\ell_{n_0}$ converges uniformly on that set.

Finally, we combine the asymptotic behaviour of the parameter $\theta$ and the discounting factor $\eta$ to characterise the joint posterior distribution.
We have established that when data conflict exists, $\eta$ converges to zero. 
It follows that the influence of the historical data vanishes asymptotically, and the posterior for $\theta$ should behave as if only the current data $D$ were observed.
This implies that the joint posterior concentrates around the pair $(\theta_1, 0)$ as Theorem~\ref{thm:npp-consistency} shows.

\begin{theorem}[Bernstein--von Mises for the marginal on the parameters]
    If $P_{\theta_0} \neq P_{\theta_1}$ and the conditions in Theorem~\ref{thm:BvM} and Theorem~\ref{thm:concentration_eta} hold, then:
    \begin{enumerate}
        \item For every $\varepsilon > 0$, $p_{\scriptscriptstyle \mathrm{NPP}}\qty( \norm{(\theta, \eta) - (\theta_1,0)} > \varepsilon \mid D, D_0) \xrightarrow{P_{n,n_0}} 0.$

        \item If, in addition, conditions (A1)--(A3) of Lemma~\ref{lemma:LAN} hold, then
        \[
            d_{\mathrm{TV}}\qty( \int_0^1 p_{\scriptscriptstyle \mathrm{NPP}}(\theta, \eta \mid D, D_0)\ \dd \eta,\ \phi(\theta \mid \hat\theta_{n,0}, V_0^{-1}/n)) \xrightarrow[]{P_{n,n_0}} 0,
        \]
        i.e., a Bernstein--von Mises result holds for the marginal posterior of $\theta$.
    \end{enumerate}
    \label{thm:npp-consistency}
\end{theorem}

Theorem~\ref{thm:npp-consistency} validates the use of the normalised power prior as a consistent borrowing method.
Unlike a standard power prior with fixed $\eta \in (0,1]$, which would concentrate around a biased compromise between $\theta_1$ and $\theta_0$, the NPP automatically eliminates the bias, at least asymptotically.
By detecting the mismatch and sending $\eta$ towards 0, the method recovers consistency with respect to the true parameter $\theta_1$ of the current data.
This positions the normalised power prior as an attractive semi-automatic \textit{dynamic borrowing} method~\citep{Lesaffre2024,Chen2026}.

Beyond its inferential interpretation, this result is also relevant computationally: 
it suggests that Gaussian approximations can capture the asymptotic behaviour of the posterior for the parameter of interest \citep{Wang2019}, even though the joint posterior remains more complicated because of the additional discounting parameter.
This observation provides a natural motivation for the variational approximations developed in the next section.

%% file: 003-variational.tex
\section{Variational approximations}
\label{sec:var_npp}

We now build on the asymptotic analysis of the previous section to propose a variational approach based on a Gaussian variational family.
Our main motivation is to provide a computationally tractable method for inference under the PP and the NPP whilst being able to give guarantees on the quality of the variational approximation (see Theorem~\ref{thm:concentration} below).

Let $\mathcal{F}$ be a family of probability densities over $\Theta$. 
Given a prior $\pi(\theta)$ and a likelihood $L(X \mid \theta)$, the variational approximation $\tilde{p}$ for the posterior $p(\theta\mid X)$ is the distribution in $\mathcal{F}$ that minimises the KL divergence with respect to the posterior \citep{Jordan1999,Blei2017,Knoblauch2022}:
\[
\tilde{p} = \argmin_{q \in \mathcal{F}} D_{\mathrm{KL}}(q(\theta), p(\theta \mid X)).
\]

The KL divergence is intractable in general, since it depends on the posterior $p(\theta \mid X)$, which itself requires computing the marginal likelihood $p(X)$.
Variational inference (VI) thus relies on an alternative objective function.
Let $\mathbb{H}(q) = - \E_q[\log q(\theta)]$ denote the entropy of $q$. 
We can decompose the log marginal likelihood (or \emph{evidence}) as $\log p(X) = \mathcal{L}(q) + D_{\mathrm{KL}}(q(\theta), p(\theta \mid X))$, where
\[
\mathcal{L}(q) := \E_q [\log p(\theta, X)] + \mathbb{H}(q)
\]
is called the \emph{evidence lower bound} (ELBO).
As $\log p(X)$ is constant with respect to $q$, minimising the KL divergence $D_{\mathrm{KL}}(q(\theta), p(\theta \mid X))$ is equivalent to maximising the ELBO $\mathcal{L}(q)$.
The optimisation problem is thus transformed into
\[
\tilde{p} = \argmax_{q \in \mathcal{F}} \mathcal{L}(q).
\]
This objective is computationally tractable as it only depends on the joint distribution $p(\theta,X)$ and the variational density $q(\theta)$, bypassing the need to compute the marginal $p(X)$.

For the power prior in \eqref{eq:pp}, the joint distribution of the current data $D$ and the parameter $\theta$ is given by
\begin{equation}
p^{(\eta)}(\theta, D | D_0) = L(D\mid\theta)\frac{L(D_0\mid\theta)^\eta}{c_0(\eta)} \pi_0(\theta).
\end{equation}
The log-joint is then $\log p^{(\eta)}(\theta, D \mid D_0) = n\ell_{n,\eta}(\theta) + \log \pi_0(\theta) - \log c_0(\eta)$.
The variational approximation $\tilde p_{\scriptscriptstyle \mathrm{PP}}^{(\eta)}$ for the power posterior $p_{\scriptscriptstyle \mathrm{PP}}^{(\eta)}(\theta \mid D, D_0)$ is the solution of the ELBO maximisation problem
\begin{align}
\tilde p_{\scriptscriptstyle \mathrm{PP}}^{(\eta)} &= \argmax_{q \in \mathcal{F}} \qty{ \E_q[\log p^{(\eta)}(\theta, D \mid D_0)] + \mathbb{H}(q)} \nonumber \\
&= \argmax_{q \in \mathcal{F}} \qty{ \E_q \qty[ n\ell_{n,\eta}(\theta) + \log \pi_0(\theta) ] - \log c_0(\eta) + \mathbb{H}(q)}.
\label{eq:elbo_pp}
\end{align}

Since the term $\log c_0(\eta)$ is a constant with respect to the optimisation variable $q$, it does not affect the optimisation and can be dropped.
This yields the tractable objective
\begin{equation}
\tilde p_{\scriptscriptstyle \mathrm{PP}}^{(\eta)} = \argmax_{q \in \mathcal{F}} \qty{ \E_q \qty[ n\ell_{n,\eta}(\theta) + \log \pi_0(\theta) ] + \mathbb{H}(q)}.
\end{equation}
This is a standard VI problem.
The same, however, will not be true for the normalised power prior, where $\eta$ itself is a random variable.

Let $\mathcal{F}'$ be a family of probability densities over $\Theta \times (0,1)$.
The variational approximation for the posterior $p_{\scriptscriptstyle \mathrm{NPP}}(\theta,\eta|D,D_0)$ is
\begin{align}
\tilde p_{\scriptscriptstyle \mathrm{NPP}} &= \argmin_{q \in \mathcal{F}'} D_{\mathrm{KL}}(q(\theta, \eta), p_{\scriptscriptstyle \mathrm{NPP}}(\theta, \eta \mid D,D_0)) \nonumber \\
&= \argmax_{q \in \mathcal{F}'} \qty{ \E_q[n\ell_{n,\eta}(\theta) - \log c_0(\eta) + \log \pi_0(\theta) + \log \pi_A(\eta) ] + \mathbb{H}(q) }.
\end{align}
 Notice that in this case, the ELBO itself is intractable.
 The intractability arises from the term $\E_q[\log c_0(\eta)]$, because $c_0(\eta) = \int L(D_0 \mid \theta)^\eta \pi_0(\dd\theta)$ is itself an intractable integral that depends on the random variable $\eta$.
 While the ELBO cannot be evaluated directly, it can still be optimised via stochastic gradient methods, which we explore in Section~\ref{sec:computation}.

\subsection{Stochastic optimisation for the doubly intractable ELBO}
\label{sec:computation}

We aim to approximate the joint posterior distribution $p_{\scriptscriptstyle \mathrm{NPP}}(\theta, \eta \mid D, D_0)$ arising from the normalised power prior. Since the parameter $\eta \in [0,1]$ is constrained, we first map it to an unconstrained space with the transformation $\alpha = \mathrm{logit}(\eta)$.
This allows us to work in the Euclidean space $\mathbb{R}^{d+1}$, which is more convenient for gradient-based optimisation.
The strategy of transforming constrained parameters to an unconstrained space and then performing variational inference is standard in automatic procedures such as ADVI \citep{Kucukelbir2017}.

We consider a factorised variational family $q_{\phi}(\theta, \alpha) = q_{T,\phi}(\theta)q_{A,\phi}(\alpha)$ over the full unconstrained space.
Specifically, we set $q_{T,\phi}$ as a $d$-dimensional multivariate Gaussian and $q_{A,\phi}$ as a univariate Gaussian distribution.
The variational family is parametrised by $\phi  = (\mu_\theta, C_\theta, \mu_\alpha, \sigma_\alpha)$, where $\mu_\theta \in \mathbb{R}^{d}$ is the mean vector of $\theta$, $C_\theta$ is the lower-triangular Cholesky factor of the covariance matrix, $\mu_\alpha$ is the mean of $\alpha$ and $\sigma_\alpha$ is its standard deviation.
We can then draw samples of $q_\phi$ by first drawing $\varepsilon \sim \operatorname{Normal}(0_{d+1}, I_{d+1})$ and setting $\theta = \mu_\theta + C_\theta \varepsilon_{1:d}$ and $\alpha = \mu_\alpha + \sigma_\alpha \varepsilon_{d+1}$.
This reparametrisation enables low-variance gradient estimation through the reparametrisation trick \citep{Mohamed2020}.

Under the change of variables from $\eta$ to $\alpha$, the target density becomes
\[
p'_{\scriptscriptstyle \mathrm{NPP}}(\theta, \alpha \mid D, D_0)
= p_{\scriptscriptstyle \mathrm{NPP}}(\theta, \eta \mid D, D_0)\, \qty|\dv{\eta}{\alpha}|,
\]
and the ELBO for this target is
\begin{align*}
\mathcal{L}(\phi)
&= \mathbb{E}_{q_\phi} \big[ \log p'(\theta, \alpha, D \mid D_0)\big] + \mathbb{H}(\phi)\\
&= \mathbb{E}_{q_\phi} \Big[
n\,\ell_{n,\eta}(\theta)
+ \log \pi_0(\theta)
+ \log \pi_A(\eta)
- \log c_0(\eta)
+ \log \left|\dv{\eta}{\alpha}\right|
\Big]
+ \mathbb{H}(\phi),
\end{align*}
where $\eta = \mathrm{logit}^{-1}(\alpha)$.
Writing $U(\theta, \eta) = n\ell_{n,\eta}(\theta) + \log{\pi_0(\theta)} + \log{\pi_A(\eta)} + \log|\dv{\eta}{\alpha}|$ for the tractable part of the integrand, we have
\begin{align*}
\mathcal{L}(\phi)
= \mathbb{E}_{\varepsilon} \qty[ U(\theta, \eta) 
- \log c_0\qty(\eta) ] + \mathbb{H}(\phi).
\end{align*}

Gradients of $\mathcal{L}(\phi)$ can now be obtained by differentiating inside the expectation:
\begin{align*}
\nabla_\phi \mathcal{L}(\phi)
= \mathbb{E}_{\varepsilon} \qty[
\nabla_\phi U(\theta, \eta) - \nabla_\phi \log c_0(\eta)
] + \nabla_\phi \mathbb{H}(\phi).
\end{align*}

In practice, this expectation is approximated using Monte Carlo samples of $\varepsilon$, since the gradient of $U(\theta, \eta)$ is straightforward to evaluate using automatic differentiation.
The main difficulty arises from the logarithm of the normalising constant $c_0(\eta)$, which is typically intractable.
However, its derivative admits a useful representation \citep{Friel2008}:
differentiating under the integral sign yields
\begin{align*}
\dv{\eta} \log c_0(\eta)
&= \dv{\eta} \log \int L(D_0 \mid \theta)^\eta \, \pi_0(\theta)\, \dd \theta \\
&= \frac{1}{c_0(\eta)} \int \dv{\eta} \big( L(D_0 \mid \theta)^\eta \big)\, \pi_0(\theta)\, \dd \theta \\
&= \int \log L(D_0 \mid \theta)\,
\frac{L(D_0 \mid \theta)^\eta}{c_0(\eta)} \, \pi_0(\theta)\, \dd \theta \\
&= \mathbb{E}_{\pi_{\scriptscriptstyle\mathrm{PP}}^{(\eta)}} \big[ \log L(D_0 \mid \theta) \big],
\end{align*}
where $\pi_{\scriptscriptstyle\mathrm{PP}}^{(\eta)}(\theta)$ denotes the normalised density of the power prior based on $D_0$.

The gradient of $\mathcal{L}(\phi)$ can then be written as
\begin{align}
    \nabla_\phi \mathcal{L}(\phi) = \mathbb{E}_{\varepsilon} \qty[ \int \qty{ \nabla_\phi U(\theta, \eta) - \nabla_\phi \eta \cdot \log{L(D_0 \mid \xi)} } \pi_{\scriptscriptstyle \mathrm{PP}}^{(\eta)}(\dd \xi) ] + \nabla_\phi \mathbb{H}(\phi).
    \label{eq:elbo-grad}
\end{align}

Since this expectation will be used for gradient updates, we ideally need an unbiased estimate of it to guarantee the convergence of the stochastic optimisation algorithm.
In Appendix~\ref{suppsec:norm_const_estimation} we explore a few possible estimators for the derivative of the log-constant.

While importance sampling provides a consistent estimator, it typically suffers from weight degeneracy in high dimensions \citep{Bengtsson2008}, leading to high-variance gradient estimates and unstable optimisation.
A practical alternative is to draw approximate samples from $\pi_{\scriptscriptstyle\mathrm{PP}}^{(\eta)}$ using Markov chain methods. 
We propose to use the unadjusted Langevin algorithm (ULA), which leverages gradient information to efficiently explore high-dimensional spaces \citep{Dalalyan2017, durmus2019}.
For a fixed $\eta$, ULA generates samples via 
\begin{equation}
    \xi_{t+1} = \xi_{t} + \gamma \nabla_\theta \log \qty( L(D_0 \mid \xi_t)^\eta \pi_0(\xi_t) ) + \sqrt{2\gamma} Z_t
    \label{eq:langevin}
\end{equation}

where $\gamma > 0$ is the step size and the $Z_t$ are i.i.d. standard Gaussian random vectors.

After $T$ iterations, the derivative of $\log{c_0}(\eta)$ can be estimated as $\log L(D_0 \mid \xi_T)$.
This estimator is biased, since $\xi_T$ does not exactly follow the distribution $\pi_{\scriptscriptstyle \mathrm{PP}}^{(\eta)}$.
However, it is asymptotically unbiased, in the sense that it is guaranteed to be distributed as $\pi_{\scriptscriptstyle \mathrm{PP}}^{(\eta)}$ when $T \to \infty$ and $\gamma \to 0$ under standard regularity conditions.
To avoid running this chain until convergence at each iteration of the VI optimisation, we run only a small number of steps per iteration and in the next one start the chain from its previous state.
This method is known as persistent contrastive divergence \citep{Tieleman2008, Song2021} when used to train energy-based models,
and as SOUL \citep[stochastic optimisation via unadjusted Langevin;][]{DeBortoli2021} for the optimisation of general objective functions.

\begin{algorithm}
\caption{Variational normalised power prior (VNPP)}
\label{alg:vnpp}
\begin{algorithmic}[1]
\State Set the number of iterations $N$, the number of steps for the chain $T$, the weights $\{\delta_k\}_{k=1}^N$, the batch sizes $\{m_k\}_{k=1}^N$ and the step sizes $\{\gamma_k\}_{k=1}^N$.
\State Initialise $\phi_0$ and $\xi \leftarrow \xi_0$
\For{$k = 1, \dots, N$}
    \For{$s = 1, \dots, m_k$}
        \State Draw $(\theta_{k,s}, \alpha_{k,s}) \sim q_{\phi_{k-1}}$ and set $\eta_{k,s} \leftarrow \operatorname{logit}^{-1}(\alpha_{k,s})$
        \State $U_{k,s} \leftarrow \log\Big\{ L(D \mid \theta_{k,s})\, L(D_0 \mid \theta_{k,s})^{\eta_{k,s}}\, \pi_0(\theta_{k,s})\, \pi_A(\eta_{k,s}) \Big\} + \log \left| \dfrac{\mathrm{d}\eta}{\mathrm{d}\alpha} \right|_{\alpha = \alpha_{k,s}}$
        \For{$t = 1, \dots, T$}
            \State Draw $Z \sim \operatorname{Normal}(0_d, I_d)$
            \State $\xi \leftarrow \xi + \gamma_k \nabla_\xi \left[ \eta_{k,s} \log L(D_0 \mid \xi) + \log \pi_0(\xi) \right] + \sqrt{2\gamma_k}\, Z$
        \EndFor
        \State $\nu_{k,s} \leftarrow \log L(D_0 \mid \xi)$
    \EndFor
    \State $\hat\nabla_\phi \mathcal{L} \leftarrow \frac{1}{m_k} \sum_{s=1}^{m_k} \Big[ \nabla_\phi U_{k,s} - \nu_{k,s} \cdot \nabla_\phi \eta_{k,s} \Big] + \nabla_\phi \mathbb{H}(\phi)$
    \State $\phi_k \leftarrow \phi_{k-1} + \delta_{k} \, \hat\nabla_\phi \mathcal{L}$
\EndFor
\State \Return $\hat\phi_N = \qty(\sum_{k=1}^N \delta_k \phi_k)\Big/\qty(\sum_{k=1}^N \delta_k)$
\end{algorithmic}
\end{algorithm}

The proposed method is outlined in Algorithm~\ref{alg:vnpp}.
Convergence guarantees are available for the closely related SOUL scheme.
Theorem S19 in \cite{DeBortoli2021} shows that, if the Markov kernel is uniformly geometrically ergodic, the weights, Langevin step sizes and batch sizes satisfy suitable decay and growth conditions, and the parameter is constrained to a closed convex set whose interior contains the critical points of the objective, then the weighted average of the iterates converges to a critical point.

This result does not apply directly to Algorithm~\ref{alg:vnpp}.
In SOUL the target of the Markov chain is indexed by the optimisation variable itself, whereas here it is indexed by the discounting factor $\eta_{k,s}$, which is redrawn from $q_{\phi_{k-1}}$ at every inner step, so that a single persistent chain tracks a target that changes within each iteration.
With suitable adaptations, such as requiring the kernels associated with \eqref{eq:langevin} to be uniformly geometrically ergodic in $\eta \in [0,1]$ and controlling the additional bias introduced by these changes of target, one may expect an analogous guarantee that $\hat\phi_N$ converges to a critical point of the ELBO.
We do not pursue this here.

More broadly, the use of ULA is not essential.
Alternative sampling or approximation strategies can be employed to estimate expectations under the power posterior, including Metropolis-adjusted Langevin algorithms (MALA), Hamiltonian Monte Carlo (HMC), stochastic gradient Langevin dynamics (SGLD), or even deterministic approximations such as Laplace methods.
The choice of method reflects a trade-off between computational cost and bias and variance of the resulting estimator, and can be adapted to the problem structure.

\subsection{Concentration of variational approximations}

In Section~\ref{sec:asymptotics} we showed that the posterior distribution of $\theta$ under the power prior satisfies a Bernstein--von Mises result (Theorem~\ref{thm:BvM}), and the same holds for the marginal posterior of $\theta$ under the NPP (Theorem~\ref{thm:npp-consistency}) when $P_{\theta_0} \neq P_{\theta_1}$.
These results imply that for a variational family that contains the set of multivariate Gaussians, the variational approximation asymptotically recovers the mean and covariance of the BvM normal law \citep{Wang2019} for fixed $\eta$.

Recent work has investigated the finite-sample concentration properties of fractional posteriors and their variational approximations -- see, e.g., \citet{Bhattacharya2019}, \citet{Alquier2020} and \citet{Yang2020}.
We will now show how these results can also be applied to study the concentration of the power posterior and of the VNPP when the datasets are compatible ($P_{\theta_0} = P_{\theta_1}$).
The following result (Theorem~\ref{thm:concentration}) is a straightforward extension of Theorem~2.4 in \citet{Alquier2020}.

\begin{theorem}
\label{thm:concentration}
Assume that there exist sequences $\varepsilon_{n_0} > 0$ and $\delta_{n_0} > 0$ such that there is a distribution $\rho_{n_0} \in \mathcal{F}$ satisfying
\begin{equation}
\int D_{\mathrm{KL}}(P_{\theta_0}, P_\theta) \rho_{n_0} (\dd \theta) \leq \varepsilon_{n_0}, \quad \int \E \qty[ \log^2 \left( \frac{p_\theta(D_0^{(i)})}{p_{\theta_0}(D_0^{(i)})} \right) ] \rho_{n_0}(\dd \theta) \leq \varepsilon_{n_0},
\label{eq:thm_3_cond_1}
\end{equation}
\begin{equation}
\mathbb{P}\qty[ D_{\mathrm{KL}}(\rho_{n_0}, p( \cdot \mid D)) \leq n_0 \varepsilon_{n_0} ]\geq 1- \delta_{n_0}.
\label{eq:thm_3_cond_2}
\end{equation}
Then, for any $\eta \in (0,1)$, for any $(\zeta_1, \zeta_2) \in (0,1)^2$,
\begin{equation}
\mathbb{P} \qty[ \int D_\eta (P_\theta, P_{\theta_0}) \Tilde{p}_{\scriptscriptstyle \mathrm{PP}}^{(\eta)}(\dd \theta \mid D, D_0) \leq \frac{(1 + \eta)\varepsilon_{n_0} + \eta \sqrt{\frac{\varepsilon_{n_0}}{n_0\zeta_2}} + \frac{\log(\frac{1}{\zeta_1})}{n_0}}{1-\eta} ] \geq 1 - \zeta_1 - \zeta_2 - \delta_{n_0}.
\end{equation}
\end{theorem}

From condition~\eqref{eq:thm_3_cond_1}, we observe that $\rho_{n_0}$ must concentrate around $\theta_0$.
However, for condition~\eqref{eq:thm_3_cond_2} to hold with probability tending to 1 (i.e., $\delta_{n_0} \to 0$), the KL divergence between $\rho_{n_0}$ and the regular posterior $p(\cdot \mid D)$ must grow at a rate of at most $n_0 \varepsilon_{n_0}$.
These conditions must then hold when $\theta_0 = \theta_1$ and both distributions concentrate at the same point.
Lemma~\ref{lemma:kl-posterior} shows that this is actually the case.

\begin{lemma}
\label{lemma:kl-posterior}
Suppose that $\theta_1 = \theta_0$ and there exists a sequence $\varepsilon_{n_0} > 0$ such that there is a distribution $\rho_{n_0} \in \mathcal{F}$ satisfying
\begin{equation}
\int D_{\mathrm{KL}}(P_{\theta_0}, P_\theta) \rho_{n_0} (\dd \theta) \leq \varepsilon_{n_0}, \quad \int \E \qty[ \log^2 \left( \frac{p_\theta(D_0^{(i)})}{p_{\theta_0}(D_0^{(i)})} \right) ] \rho_{n_0}(\dd \theta) \leq \varepsilon_{n_0}, \quad D_{\mathrm{KL}}(\rho_{n_0}, \pi_0) \leq n_0 \varepsilon_{n_0}.    
\end{equation}
Then, for any $\delta_1, \delta_2 > 0$ such that $\delta_1+(n_0 -n)\varepsilon_{n_0} > 0$,
\begin{equation}
\mathbb{P}\qty[ D_{\mathrm{KL}}(\rho_{n_0}, p( \cdot \mid D)) \leq 2n_0 \varepsilon_{n_0} + \delta_1 + \delta_2]
\geq 1 - \frac{n\varepsilon_{n_0}}{(\delta_1 + (n_0 - n)\varepsilon_{n_0})^2} - e^{-\delta_2}.
\end{equation}
\end{lemma}

If a sequence $\varepsilon_{n_0}$ satisfies the conditions of Lemma~\ref{lemma:kl-posterior}, then the conditions of Theorem~\ref{thm:concentration} are satisfied by the sequences
\[
\tilde{\varepsilon}_{n_0} = 2\varepsilon_{n_0} + \frac{\delta_1}{n_0} + \frac{\delta_2}{n_0} \quad \text{and} \quad \tilde{\delta}_{n_0} = \frac{n\varepsilon_{n_0}}{(\delta_1 + (n_0-n)\varepsilon_{n_0})^2} + e^{-\delta_2}.
\]

Choosing $\zeta_1 = \exp(-(3+1/r)n_0\varepsilon_{n_0})$, $\zeta_2 = 1/((3+1/r)n_0\varepsilon_{n_0})$, $\delta_1 = n \varepsilon_{n_0}$ and $\delta_2 = n_0 \varepsilon_{n_0}$, where $r=n_0/n$, we can conclude the following result, which yields a concentration rate for the variational approximation.

\begin{corollary}
Suppose that $\theta_0 = \theta_1$ and the conditions of Lemma~\ref{lemma:kl-posterior} hold.
If $(1/n_0) \ll \varepsilon_{n_0} \ll 1$, we have that
\begin{equation}
\mathbb{P} \qty[ \int D_\eta (P_\theta, P_{\theta_0}) \Tilde{p}_{\scriptscriptstyle \mathrm{PP}}^{(\eta)}(\dd \theta \mid D, D_0) \leq 2\left(3+\frac{1}{r}\right)\frac{1 + \eta}{1-\eta}\varepsilon_{n_0} ] \geq 1- \frac{1}{n_0 \varepsilon_{n_0}} \left( 1 + \frac{1}{r} + \frac{2}{3+1/r} \right). 
\label{eq:conc_bound}
\end{equation}
\label{cor:conc_rate}
\end{corollary}

Corollary~\ref{cor:conc_rate} provides a non-asymptotic guarantee of concentration of the variational approximation to the posterior towards the true parameter $\theta_0$.
It guarantees that, with probability at least $1-O((n_0 \varepsilon_{n_0})^{-1})$, the expected divergence between $P_{\theta_0}$ and the models supported by the variational approximation is bounded by a term proportional to $\varepsilon_{n_0}$.
This quantifies the finite-sample quality of the approximation, demonstrating that it concentrates around $\theta_0$ with rate at least $\varepsilon_{n_0}$.
Since $\varepsilon_{n_0} \gg n_0^{-1}$, this rate is slower than parametric; for instance, $\varepsilon_{n_0} \asymp \log(n_0)/n_0$ gives a near-parametric rate, but the bound~\eqref{eq:conc_bound} then holds with probability $1-O(1/\log n_0)$.

Notice that the bound~\eqref{eq:conc_bound} becomes vacuous when $\eta \to 0$ or $\eta \to 1$.
This behaviour is expected since at $\eta = 0$ or $\eta = 1$ the distribution $p_{\scriptscriptstyle \mathrm{PP}}^{(\eta)}$ is just the regular posterior of $\theta$ conditional on $D$ or on both $D$ and $D_0$, respectively.
In this setting, conditions \eqref{eq:thm_3_cond_1} and \eqref{eq:thm_3_cond_2} alone are not enough to guarantee concentration of the posterior (or its variational approximations) around $\theta_0$. 
Other assumptions on the statistical model must be made, such as the existence of test functions with exponentially decreasing error probabilities or bounds on the entropy numbers of the parameter space \citep{Zhang2020, Ghosal2000}.
\citet{Yang2020} extend some results from \citet{Alquier2020} to models with latent variables.
A similar extension would also be feasible in our setting, but is not pursued here.

Theorem~\ref{thm:concentration} also yields a guarantee for the $\theta$-block of VNPP with the factorised family $q(\theta,\alpha) = q_T(\theta)q_A(\alpha)$ used in Algorithm~\ref{alg:vnpp}.
For fixed $q_A$, the terms $\log c_0(\eta)$, $\log  \pi_A(\eta)$ and $\log |\frac{\dd\eta}{\dd\alpha}|$ in the ELBO do not depend on $\theta$, and $\E_q[\eta \log L(D_0 \mid \theta)] = \bar\eta \E_q[\log L(D_0 \mid \theta)]$ with $\bar\eta = \E_q[\operatorname{logit}^{-1}(\alpha)]$.
Hence
\[
\mathcal{L}(q) = -D_{\mathrm{KL}}(q_T, p_{\scriptscriptstyle \mathrm{PP}}^{(\bar\eta)}) + C(q_A),
\]
where $C(q_A)$ does not depend on $q_T$, so the optimal $q_T$ given $q_A$ is the variational approximation of the power posterior at $\eta = \bar\eta$.
Since $\bar\eta$ depends on the data, Theorem~\ref{thm:concentration} cannot be applied at $\eta = \bar\eta$ directly.
The following uniform version removes this difficulty by measuring concentration with a Rényi divergence of fixed order $\eta_-$.

\begin{proposition}
    Suppose that the conditions of Theorem~\ref{thm:concentration} hold, and let $0 < \eta_- < \eta_+ < 1$.
    Then, for any $(\zeta_1, \zeta_2) \in (0,1)^2$, with probability at least $1-\zeta_1 - \zeta_2 - \delta_{n_0}$, simultaneously for every $\eta \in [\eta_-, \eta_+]$,
    \begin{equation}
        \int D_{\eta_-}(P_\theta, P_{\theta_0})\ \tilde p_{\scriptscriptstyle \mathrm{PP}}^{(\eta)}(\dd\theta \mid D, D_0) \leq \frac{(1+\eta)\varepsilon_{n_0} + \eta \sqrt{\frac{\varepsilon_{n_0}}{n_0 \zeta_2}} + \frac{1}{n_0} \log{\frac{2}{\zeta_1}}}{1 - \eta}.
    \label{eq:unif-renyi-bound}
    \end{equation}
    \label{prop:unif-renyi-bound}
\end{proposition}

The bound~\eqref{eq:unif-renyi-bound} is that of Theorem~\ref{thm:concentration} with $\log(1/\zeta_1)$ replaced by $\log(2/\zeta_1)$, at the price of controlling $D_{\eta_-}$ rather than $D_\eta$.
Since $D_\eta$ is non-decreasing in $\eta$, $D_{\eta_-}$ is the weakest of the divergences $D_\eta$, $\eta \in [\eta_-, \eta_+]$.

\begin{corollary}
    Suppose that the conditions of Theorem~\ref{thm:concentration} hold with $1/n_0 \ll \varepsilon_{n_0}$, let $(q_T^*, q_A^*)$ maximise the ELBO over the factorised family with $q_T \in \mathcal{F}$, and let $\bar\eta = \E_{q_A^*}[\eta]$.
    Then, for any $0 < \eta_- < \eta_+ < 1$,
    \begin{equation}
        \mathbb{P}\qty( \int D_{\eta_-}(P_\theta, P_{\theta_0})\ q_T^*(\dd\theta) \leq \frac{2(1+\eta_+)}{1-\eta_+}\varepsilon_{n_0}) \geq 1-2e^{-n_0 \varepsilon_{n_0}} - \frac{1}{n_0 \varepsilon_{n_0}} - \delta_{n_0} - \mathbb{P}(\bar\eta \notin [\eta_-, \eta_+]).
    \end{equation}
    \label{cor:conc-vnpp}
\end{corollary}

Under compatibility, Lemma~\ref{lemma:kl-posterior} provides sequences $\varepsilon_{n_0}$ and $\delta_{n_0}$ for which the conditions of Theorem~\ref{thm:concentration} hold, so Corollary~\ref{cor:conc-vnpp} gives a concentration guarantee for the $\theta$-block of VNPP around $\theta_0 = \theta_1$, provided $\bar\eta$ remains in a compact subset of $(0,1)$ with high probability.
This last requirement is an assumption on the fitted $q_A^*$; under compatibility the posterior of $\eta$ is not expected to concentrate at 0 or 1 \citep{Pawel2023}.

%% file: 004-experiments.tex
\section{Applications}
\label{sec:experiments}

We now evaluate the proposed variational approximation for the normalised power prior (VNPP) on both of simulated and real-world examples.
We focus on generalised linear models, which constitute a very popular class of models in the power prior and normalised power prior literature, especially in clinical trial applications.
First we consider a linear regression model, where the normalising constant $c_0(\eta)$ can be evaluated exactly (Section~\ref{sec:linreg}).
Since the true posterior is known in closed form -- up to one-dimensional quadrature over $\eta$ --, we also compute the Wasserstein distance to the truth for various dimensions to study whether the VNPP approximation maintains quality as dimension increases.
Then we move to logistic (Section~\ref{sec:logreg}) and Poisson (Section~\ref{sec:survival}) regression models, where the posterior distribution is intractable.

Throughout, we adopt the factorised Gaussian variational family $q_T(\theta)q_A(\alpha)$ for $(\theta,\alpha)$, where $\theta$ denotes all model parameters and $\alpha=\mathrm{logit}(\eta)$.
We compare VNPP with approximate MCMC posterior samples obtained using the \textbf{hdbayes} package in R~\citep{alt2025hdbayes}, which implements a simplified version of the methodology of \citet{Carvalho2021}.
In particular, approximate MCMC estimates $\log c_0(\eta)$ by bridge sampling \citep{Gronau2020} on a fixed grid of values of $\eta$ and interpolates it linearly between the nearest grid points during sampling.
Throughout, the grid has 21 points: $\eta = 0$, where $c_0(0) = 1$, ten geometrically spaced values from $10^{-4}$ to $0.05$, the values $0.1$, $0.2$, $\dots$, $0.9$, and $\eta = 1$.
The grid is denser at small $\eta$, where $\log c_0(\eta)$ is most curved;
with equally spaced points, approximate MCMC can be substantially biased when the posterior of $\eta$ concentrates near 0 (Section~\ref{sec:sim_study}).
At each of the 20 points with $\eta > 0$, the power prior is sampled with four chains of 1,000 warmup and 1,000 sampling iterations.

For VNPP, the mean of $q_T$ and the ULA chain are initialised at the maximum likelihood estimate from the historical data, the covariance of $q_T$ at the identity and $q_A$ at $\mathrm{Normal}(0,1)$, and the chain is first run for 1,000 iterations of \eqref{eq:langevin} at $\eta = 0.5$.
The variational parameters are then initialised by a warmup stage that uses the gradient estimate of Algorithm~\ref{alg:vnpp} without averaging.
The warmup is followed by Algorithm~\ref{alg:vnpp}, with weights $\delta_k = \delta_0 k^{-1/2}$, a constant step size $\gamma_k = \gamma$ and $m_k = 4$ draws per iteration.
Unless stated otherwise, each estimate of $\dv*{\log c_0(\eta)}{\eta}$ takes $T = 20$ steps of the chain;
Appendix~\ref{suppsec:norm_const_estimation} studies this choice, the estimator and the variational family.

All experiments were run on a laptop with an Intel Core i5-1135G7 processor (4 cores, 8 threads, 2.40 GHz) and 16 GB of memory, running Ubuntu 26.04 LTS.
We use R 4.6.0 \citep{R}; VNPP is implemented in C++ with Rcpp 1.1.2 and RcppArmadillo 15.6.0.1, compiled with GCC 15.2, and runs on a single thread.
The MCMC samplers use \textbf{hdbayes} 0.2.0, CmdStan 2.36.0 through \textbf{cmdstanr} 0.9.0, \textbf{bridgesampling} 1.2.1 and \textbf{posterior} 1.7.0, and run their four chains in parallel.
Reported computation times are elapsed (wall-clock) times.



\subsection{Toy example: linear regression}
\label{sec:linreg}

We first study a Bayesian linear regression model with a normal--inverse-gamma initial prior.
Let $X_0$ and $X$ be full-rank matrices of dimensions $n_0\times (p+1)$ and $n\times (p+1)$, respectively, and let $y_0\in\mathbb{R}^{n_0}$ and $y\in\mathbb{R}^n$ denote the observed responses.
The historical data are assumed to follow
\[
    y_{0} \mid \beta, \sigma^2 \sim \mathrm{Normal}(X_0 \beta, \sigma^2 I_{n_0}),
\]
and the current data are assumed to follow the same linear model
\[
    y \mid \beta, \sigma^2 \sim \mathrm{Normal}(X\beta, \sigma^2 I_n),
\]
with shared parameters $(\beta, \sigma^2) \in \R^{p+1} \times (0,\infty)$.
The initial prior is
\begin{align*}
\sigma^2 &\sim \mathrm{InverseGamma}(a_0,b_0),\\
\beta \mid \sigma^2 &\sim \mathrm{Normal}(\mu_0,\,\sigma^2 \Lambda_0^{-1}).
\end{align*}

Under this prior, the power prior \eqref{eq:pp} also yields a normal--inverse-gamma distribution with parameters
\begin{align*}
\Lambda_\eta &= \eta X_0^\top X_0 + \Lambda_0,\\
\mu_\eta &= \Lambda_\eta^{-1}(\Lambda_0\mu_0 + \eta X_0^\top y_0),\\
a_\eta &= a_0 + \tfrac{1}{2}\eta n_0,\\
b_\eta &= b_0 + \tfrac{1}{2}\bigl(\eta y_0^\top y_0 + \mu_0^\top \Lambda_0\mu_0 - \mu_\eta^\top \Lambda_\eta \mu_\eta\bigr),
\end{align*}
and a closed-form normalising constant
\begin{equation}
c_0(\eta)
= (2\pi)^{-n_0\eta/2}
\sqrt{\frac{\det(\Lambda_0)}{\det(\Lambda_\eta)}}
\frac{b_0^{a_0}}{b_\eta^{a_\eta}}
\frac{\Gamma(a_\eta)}{\Gamma(a_0)}.
\label{eq:c0_lin_reg}
\end{equation}

Now we investigate how the variational approximation behaves as the dimension $p$ increases.
We consider ten scenarios with $p\in\{10,20,\dots,90,100\}$.
For each value of $p$, we set $n_0=n=10p$ and sample the covariates in $X_0$ and $X$ from a standard normal distribution.
The responses $y_0$ and $y$ are generated using $\beta=(1,\dots,1)$, variance $\sigma^2=1$, and distinct intercepts for the historical and current datasets (1 for historical, 0 for current).
The prior parameters are fixed at $a_0=2.1$, $b_0=1.1$, $\mu_0=0$, and $\Lambda_0=\tfrac{1}{100}I_{p+1}$, and we assign a uniform prior $\pi_A\sim\mathrm{Uniform}[0,1]$ to the discounting factor $\eta$.

Because the posterior is known up to a normalising constant independent of $(\beta, \sigma^2, \eta)$, we can target the exact posterior distribution via MCMC using the \textbf{hdbayes} package (referred to as exact MCMC), with $c_0(\eta)$ evaluated analytically.
Since \textbf{hdbayes} lacks an approximate sampling routine for this conjugate setting, the approximate MCMC is implemented in Stan \citep{Carpenter2017}, with $\log c_0(\eta)$ estimated on the grid described above.
Both samplers run four chains with 1,000 warmup and 500 sampling iterations, for a total of 2,000 draws.

In this experiment, the variational approximation is constructed over the transformed parameter vector $(\beta, \log{\sigma}, \alpha)$, where $\alpha = \text{logit}(\eta)$.
The logarithmic transformation of $\sigma$ is used to ensure positivity and to improve numerical stability of the optimisation.
Furthermore, in each case, the optimisation is run for 100,000 iterations.
The first 80,000 iterations are used to warm up the iterates with the Adam optimiser \citep{Kingma2014} with learning rate $10^{-3}$,
and the remaining 20,000 iterations are used to estimate the variational parameters according to Algorithm~\ref{alg:vnpp}, with $\delta_k = 3\times 10^{-5} k^{-0.5}$.
In both stages, we set $\gamma = 9\times 10^{-2}/p$ and the chain takes a single step ($T = 1$) per iterate.
The exact variational approximation is computed using the same procedure, except that the Langevin approximation is replaced by the derivative of $\log c_0(\eta)$ computed from \eqref{eq:c0_lin_reg}.
As the baseline for comparing all four methods, we compute the exact posterior integrating $\eta$ numerically.

\begin{figure}[!htb]
    \centering
    \includegraphics[width=\linewidth]{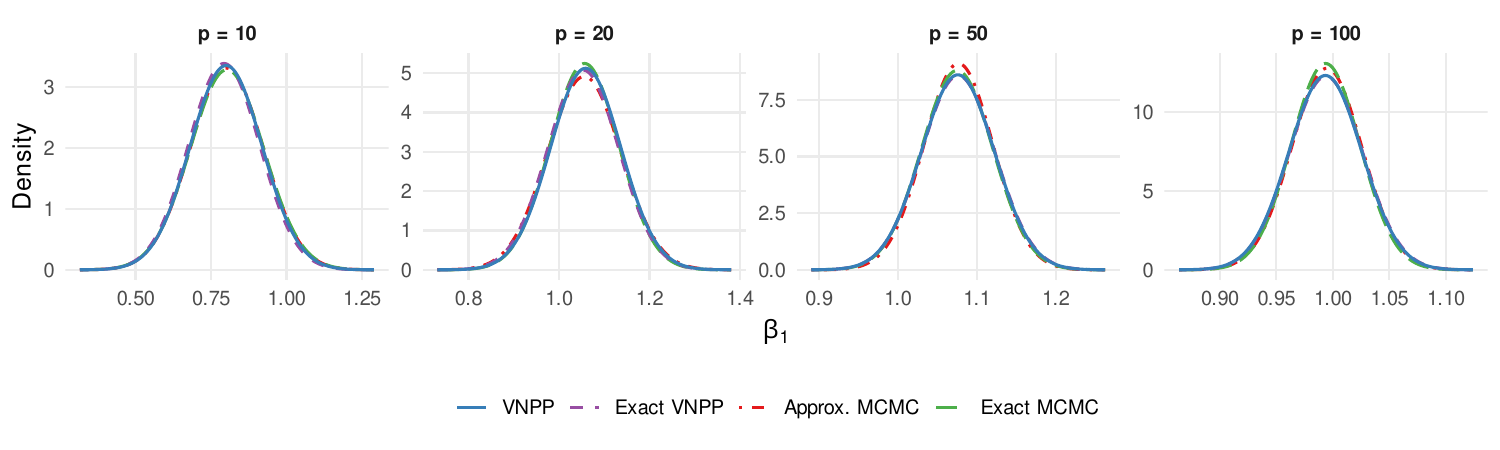}
    \caption{\textbf{Marginal posterior distribution of $\beta_1$ for varying dimension $p$ under approximate MCMC, exact MCMC and the variational approximation.}
    Both approximate methods agree with the true posterior distribution up to dimension $p=100$, showing that VNPP does not lose accuracy appreciably even for quite high dimensions.    
    We also include a version of VNPP where the normalising constant is computed exactly (``Exact VNPP'').
    }
    \label{fig:lin_reg_beta1}
\end{figure}

Posterior marginal distributions of the first coefficient are displayed in Figure~\ref{fig:lin_reg_beta1}.
All methods produce nearly indistinguishable posterior distributions, indicating that the variational approximation preserves accuracy even in moderately high-dimensional settings.

\begin{figure}[!htb]
    \centering
    \includegraphics[width=\linewidth]{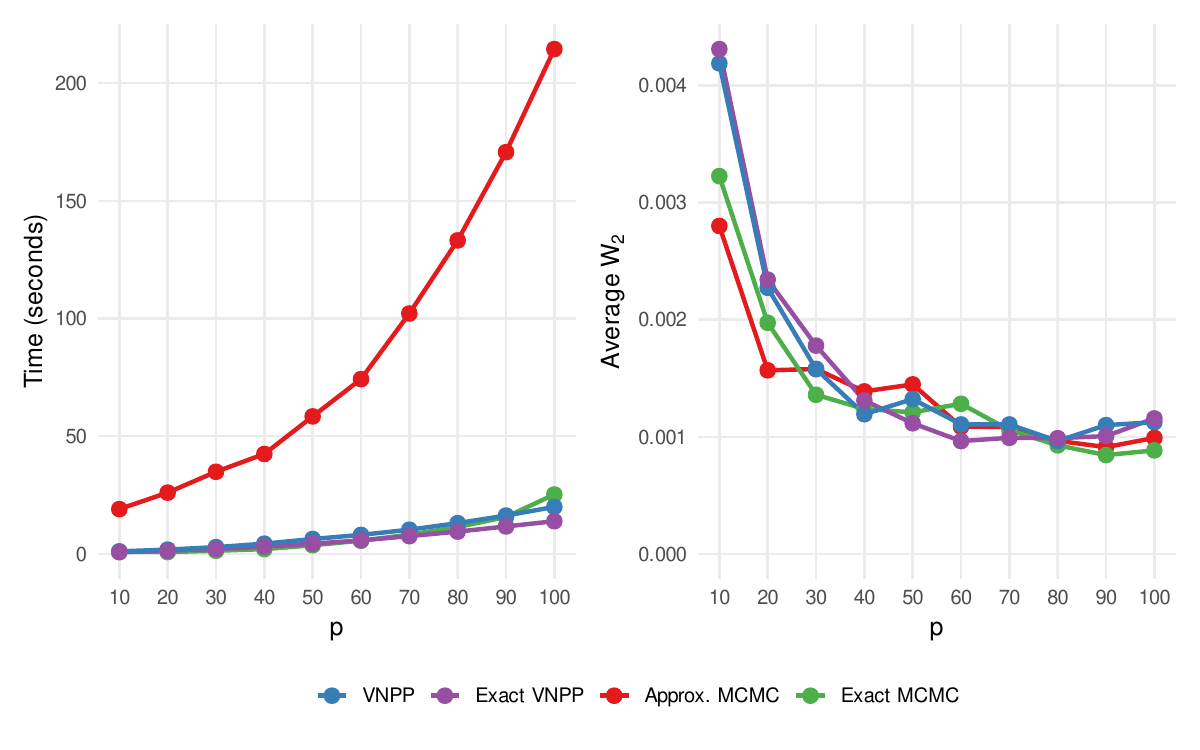}
    \caption{ \textbf{Approximation accuracy and runtime scaling of VNPP.}
    We show (left) the computation time required to obtain 2,000 MCMC samples and to run 100,000 iterations of the variational optimisation algorithm with T = 1; for the approximate MCMC, this includes the time required to estimate $c_0(\eta)$ at the 20 grid points with $\eta > 0$;
    and (right) the average $W_2$ distance between the marginal posterior distributions of the regression coefficients obtained by approximate MCMC, exact MCMC, VNPP and exact VNPP against the exact posterior.}
    \label{fig:lin_reg_time_w2}
\end{figure}

Figure~\ref{fig:lin_reg_time_w2} reports computational time and Wasserstein distances between marginal posterior distributions.
The variational approximation consistently achieves small Wasserstein distances relative to the exact posterior.
They are slightly larger than those of the two MCMC samplers for $p \leq 20$, and comparable for larger $p$.
The computation time of VNPP grows from about 1 second for $p=10$ to 20 seconds for $p=100$.
Approximate MCMC instead takes from 19 to 214 seconds, mostly spent estimating $c_0(\eta)$ on the grid.
The posterior predictive distributions are also virtually identical across the four methods (Table~\ref{tab:pred_summaries} and Figure~\ref{fig:lin_reg_post_pred}).

\input{lin_reg_pred_table}

\subsubsection{Simulation study}
\label{sec:sim_study}

The experiment above uses a single dataset per dimension, with historical and current data that differ only in their intercepts.
We now consider a more discrepant setting, in which the historical and current data are generated from substantially different models, to assess how this discrepancy influences the resulting inference under each method.
To study the frequentist behaviour of the methods in this setting, we repeat the analysis over $R = 500$ simulated replicates of a fixed, moderate-dimensional design in two scenarios.

Each replicate contains current and historical datasets with $n = n_0 = 100$ observations and $p = 9$ predictors along with an intercept, generated from the linear model with $\sigma = 1$.
In the \emph{compatible} scenario, the historical and current data share the regression coefficients $\beta$.
In the \emph{incompatible} scenario, the historical data are generated with a $\beta$ for which the expected Kullback--Leibler divergence between the responses in $D$ and $D_0$ attains a desired discrepancy level \citep{Braga2026}, which makes the historical coefficients about 2.5 times the current ones.
Within each replicate, the predictors of both datasets are centred and scaled using the mean and standard deviation of the current predictors.

We use the normal--inverse-gamma initial prior with $a_0 = 2.1$, $b_0 = 1.1$, $\mu_0 = 0$ and $\Lambda_0 = \tfrac{1}{100} I_{10}$, and a uniform prior on $\eta$.
We use the same implementations of exact and approximate MCMC as described above. 
Both samplers run four chains with 1,000 warmup and 1,000 sampling iterations, for a total of 4,000 posterior draws.
For VNPP, we run 80,000 iterations of Adam warmup with learning rate $10^{-3}$ and 100,000 iterations of Algorithm~\ref{alg:vnpp} with $\delta_k = 10^{-2} k^{-0.5}$.
The step size of the chain is $\gamma = 10^{-2}$ in the incompatible scenario and $\gamma = 10^{-3}$ in the compatible one.
The exact VNPP replaces the Langevin approximation with the derivative of $\log c_0(\eta)$ computed from \eqref{eq:c0_lin_reg}.

For the intercept $\beta_0$, the coefficient of the first predictor $\beta_1$ and $\sigma$, we report the bias and the mean squared error (MSE) of the posterior median, the empirical coverage of the 95\% credible interval, and the weighted interval score (WIS,~\cite{Bracher2021}), a proper scoring rule for quantile forecasts.
All quantities are averaged over the 500 replicates.
Since VNPP is Gaussian on the transformed scale $(\beta, \log\sigma, \alpha)$, its quantiles for $\sigma$ are obtained by exponentiating those of $\log\sigma$.

\begin{figure}[H]
    \centering
    \includegraphics[width=\linewidth]{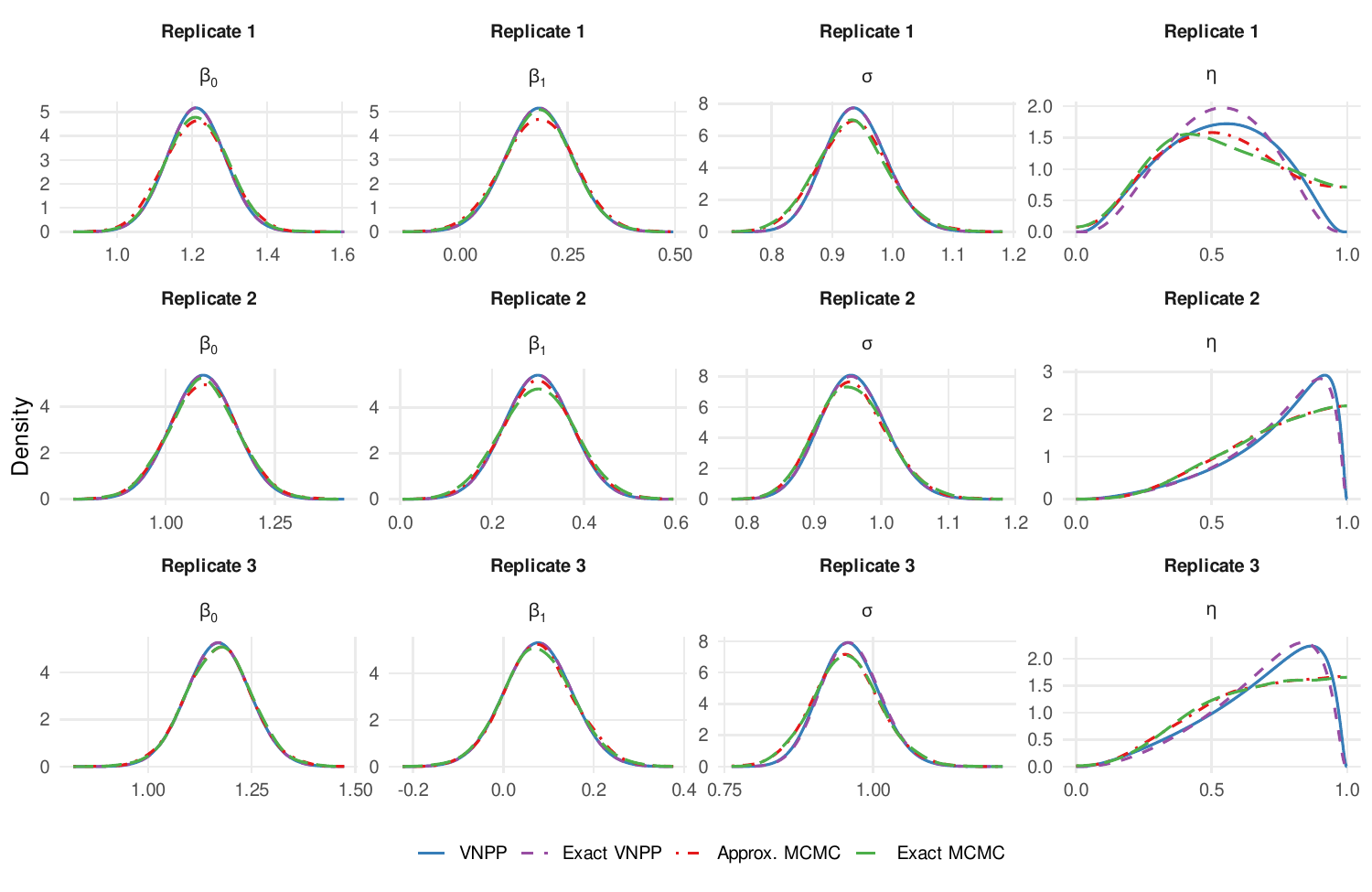}
    \caption{\textbf{Marginal posterior distributions for three replicates of the linear regression simulation study, compatible historical data.} Both variants of VNPP agree with the MCMC samplers for $\beta_0$, $\beta_1$ and $\sigma$, but cannot represent the mass of the posterior of $\eta$ near 1.}
    \label{fig:lin_reg_sim_compat_marginals}
\end{figure}

\begin{figure}[H]
    \centering
    \includegraphics[width=\linewidth]{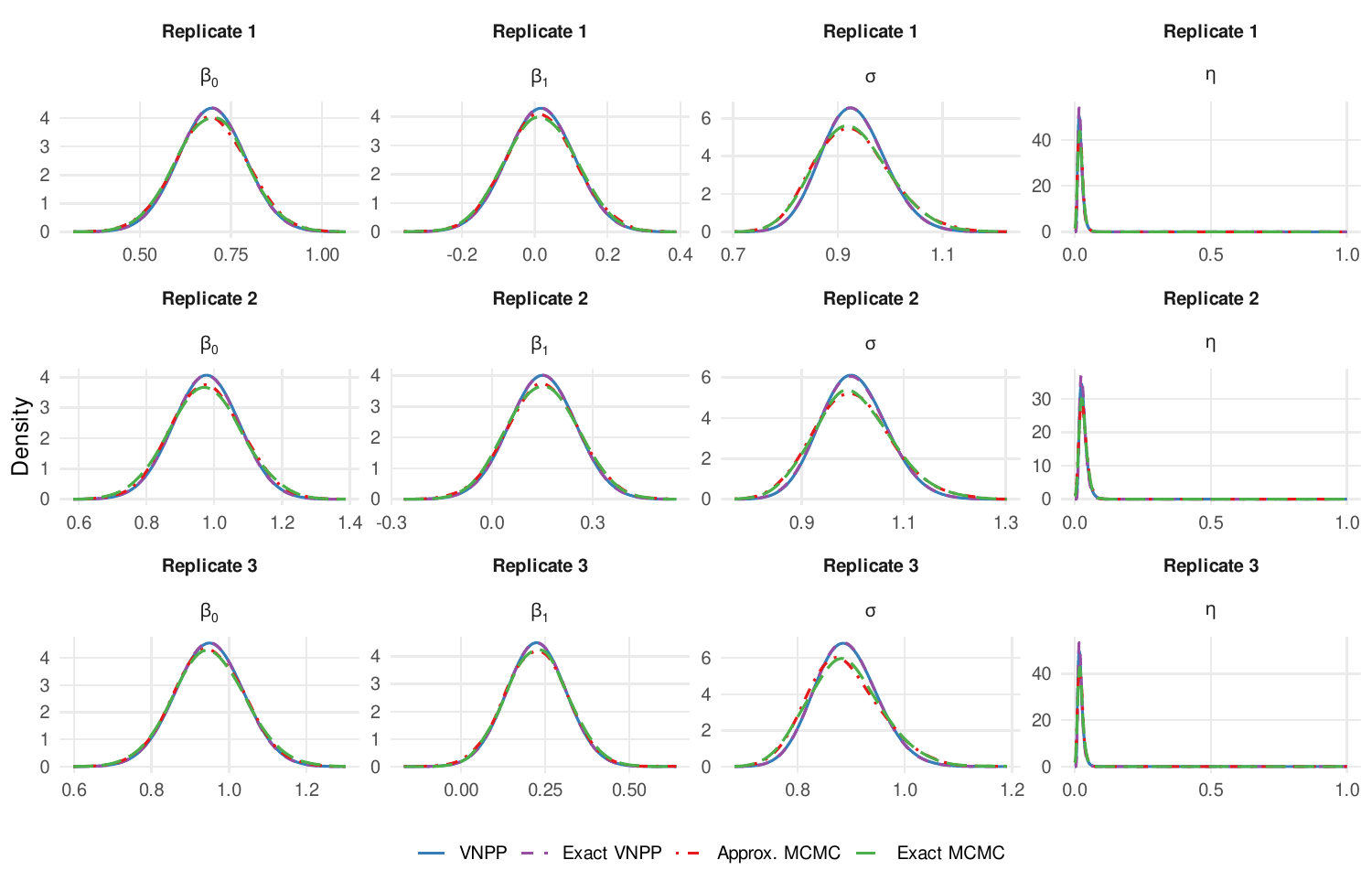}
    \caption{\textbf{Marginal posterior distributions for three replicates of the linear regression simulation study, incompatible historical data.} All methods are nearly indistinguishable, and the posterior of $\eta$ concentrates near 0.}
    \label{fig:lin_reg_sim_incompat_marginals}
\end{figure}

Tables~\ref{tab:lin_reg_incompat} and \ref{tab:lin_reg_sim_compat} show that, in both scenarios, the four methods are practically indistinguishable in terms of bias, MSE and WIS for all three parameters, and that the credible intervals for $\beta_0$ and $\beta_1$ have coverage close to nominal under every method.
For $\sigma$, both variants of VNPP undercover slightly, as the Gaussian approximation to $\log \sigma$ is too narrow (Figures~\ref{fig:lin_reg_sim_incompat_marginals} and \ref{fig:lin_reg_sim_compat_marginals}).
Since VNPP and exact VNPP agree, this is due to the variational family rather than to the Langevin estimate of $\dv*{\log c_0(\eta)}{\eta}$.

Figures~\ref{fig:lin_reg_sim_incompat_marginals} and \ref{fig:lin_reg_sim_compat_marginals} show the marginal posterior distributions of $\beta_0$, $\beta_1$, $\sigma$ and $\eta$ for the first three replicates.
With incompatible historical data, the posterior of $\eta$ concentrates near 0, so that little information is borrowed, and all methods agree.

\begin{figure}[H]
    \centering
    \includegraphics[width=\linewidth]{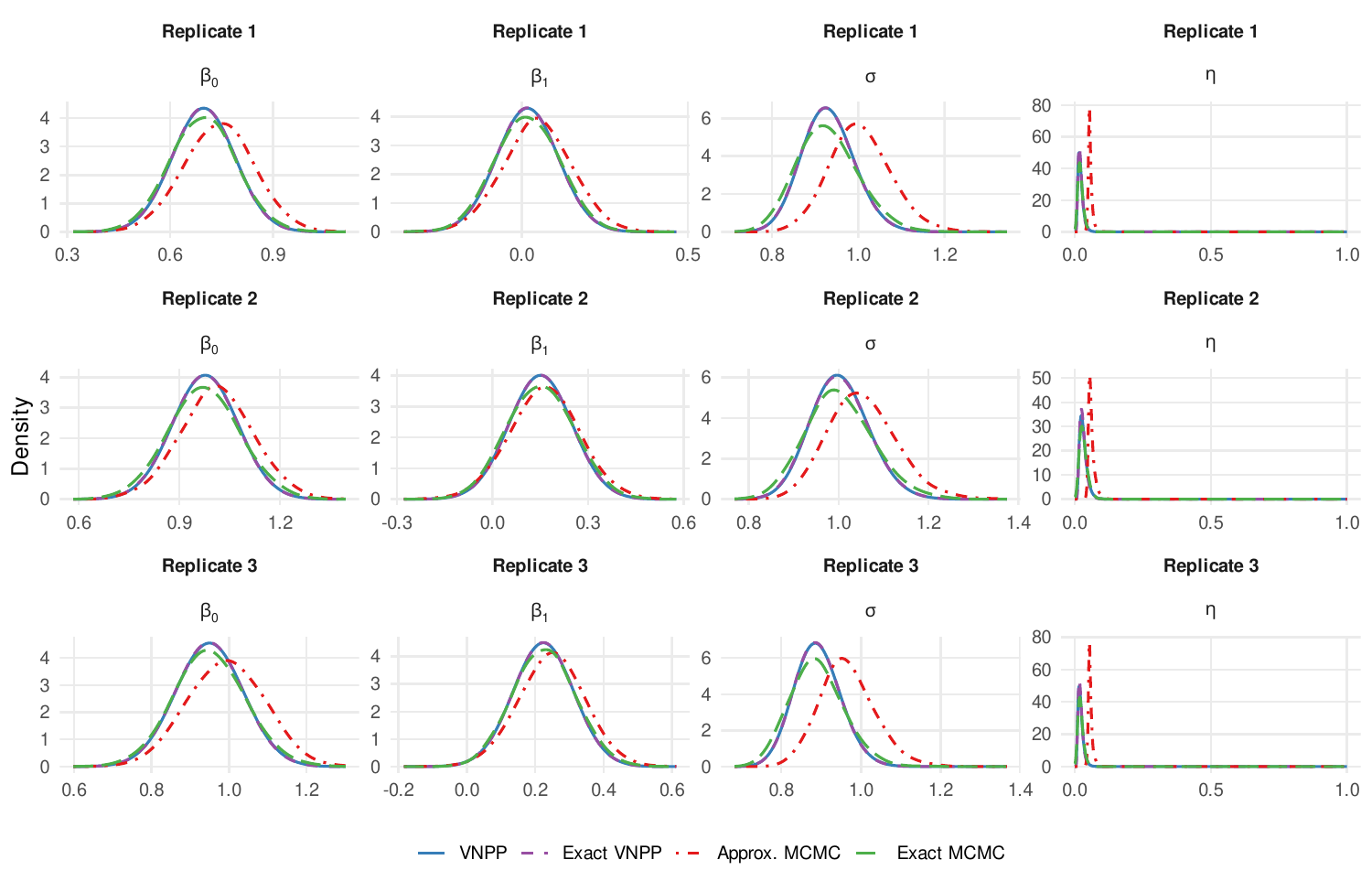}
    \caption{\textbf{Marginal posterior distributions for three replicates of the linear regression simulation study with incompatible historical data, with approximate MCMC on an equally spaced grid.} Linear interpolation of $\log c_0(\eta)$ between the first two grid points pushes the posterior of $\eta$ towards $1/19$, which biases the marginals of $\beta_0$, $\beta_1$ and $\sigma$.}
    \label{fig:lin_reg_sim_incompat_linear_marginals}
\end{figure}

This agreement, however, depends on the grid of approximate MCMC.
With 20 equally spaced points from 0 to 1 (Figure~\ref{fig:lin_reg_sim_incompat_linear_marginals}), the posterior of $\eta$ lies within the first interval, where linear interpolation overestimates $\log c_0(\eta)$ and pushes $\eta$ towards the grid point $1/19$.
The extra borrowing biases $\beta_0$, $\beta_1$ and $\sigma$, and nothing in the sampler's output signals it.
With compatible historical data, the posterior of $\eta$ spreads over $[0,1]$ and increases towards 1;
a Gaussian approximation to $\operatorname{logit}(\eta)$ cannot place mass at the boundary, so VNPP moves the mass of $\eta$ away from 1, while the marginals of $\beta_0$, $\beta_1$ and $\sigma$ are unaffected.

\input{lin_reg_sim_incompat_table}

\input{lin_reg_sim_compat_table}

\subsection{Logistic regression}
\label{sec:logreg}

We next illustrate the method on two clinical datasets from AIDS studies, ACTG019 and ACTG036.
The historical dataset (ACTG019) contains $n_0=822$ observations with a binary response and covariates including age, race, baseline CD4 cell count, and treatment assignment.
The current dataset (ACTG036) contains $n=183$ observations with the same variables.
Continuous predictors are standardised using the current dataset to improve numerical stability.

We use a normalised power prior with a uniform prior on $[0,1]$ for the discounting factor $\eta$, and specify independent $\mathrm{Normal}(0,1)$ priors for the regression coefficients and a $\mathrm{Normal}(0,25)$ prior for the intercept.
We fit VNPP with 10,000 iterations of stochastic gradient ascent warmup with learning rate $10^{-3}$,
followed by 20,000 iterations of Algorithm~\ref{alg:vnpp} with $\delta_k = 10^{-3} k^{-0.5}$ and $\gamma = 5 \times 10^{-4}$ to estimate the variational parameters.
Approximate MCMC uses four chains with 10,000 warmup and 10,000 sampling iterations.

\begin{figure}[!htb]
    \centering
    \includegraphics[width=\linewidth]{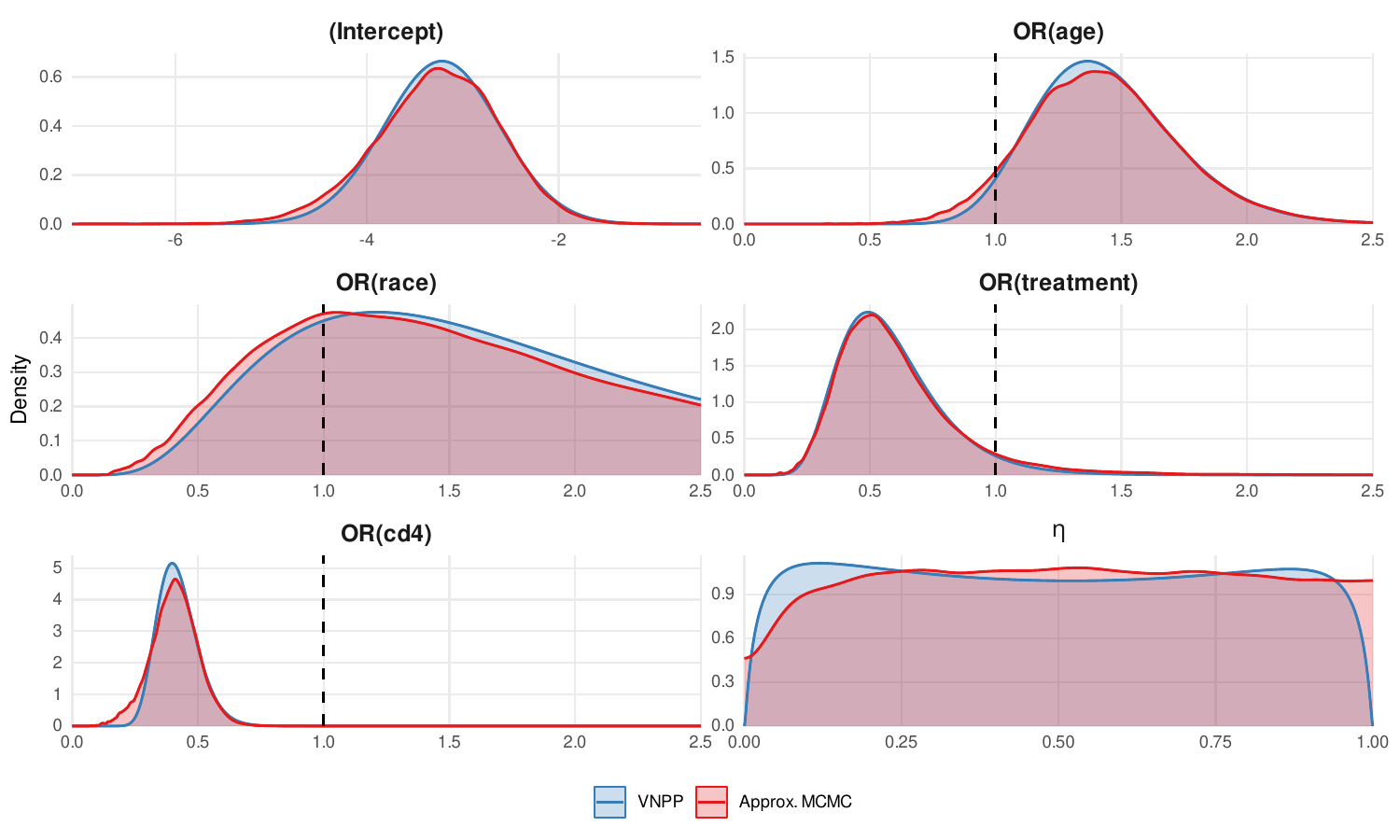}
    \caption{\textbf{Marginal posterior distributions for the logistic regression parameters.} Covariate effects are presented as odds ratios, while the intercept and the discounting factor $\eta$ are displayed on their original scales.
    Approximate MCMC is shown in red and VNPP is shown in blue, and we can see there is substantial agreement between the two methods.
    The dashed vertical line marks $\text{OR}=1$.}
    \label{fig:log_reg_odds_ratio}
\end{figure}

Figure~\ref{fig:log_reg_odds_ratio} compares marginal posterior distributions obtained by variational inference and approximate MCMC, presented on the odds ratio scale for the covariates.
Because the approximation targets the global joint distribution, minor distortions are perceptible in parameters that exhibit strong posterior dependence.
Figure~\ref{fig:log_reg_marginals} reports the corresponding posterior for the raw regression coefficients.

\subsubsection{Variable selection}

Suppose now that we are interested in knowing which predictors should be included in the model.
An approach for this is Bayesian subset selection, which captures model uncertainty and handles high-dimensional settings.

For this, let $\mathcal{S}$ be the collection of the $2^4 - 1 = 15$ non-empty subsets of the covariates; each $S \in \mathcal{S}$ defines a model with an intercept and the covariates in $S$ (we do not consider the model without covariates).
For each $S \in \mathcal{S}$, we define a prior $p(S)$, the marginal likelihood $p(D \mid S)$ and compute the posterior probability as
\begin{align*}
    p(S \mid D) = \frac{p(D \mid S) p(S)}{\sum_{S' \in \mathcal{S}} p(D \mid S') p(S')},
\end{align*}
where
\begin{align*}
    p(D \mid S) &= \int_{\mathbb{R}^{|S| + 1} \times [0,1] } L\left(D \mid \boldsymbol{\beta}^{(S)} \right) \pi_{\text{NPP}} \left( \boldsymbol{\beta}^{(S)}, \eta \mid D_0 \right) \dd\boldsymbol{\beta}^{(S)} \dd\eta.
\end{align*}

In this case, we set
\begin{align*}
    p(S) = \frac{p(D_0 \mid S)}{\sum_{S' \in \mathcal{S}} p(D_0 \mid S')},
\end{align*}
for
\begin{align*}
    p(D_0 \mid S) &= \int_{\mathbb{R}^{|S|+1}} L\left(D_0 \mid \boldsymbol{\beta}^{(S)} \right) \pi_0\left(\boldsymbol{\beta}^{(S)}\right) \dd\boldsymbol{\beta}^{(S)} = c_0(1).
\end{align*}

These marginal likelihoods are usually estimated by bridge sampling.
Since $\log p(D \mid S) = \mathcal{L}(q_S) + D_{\mathrm{KL}}(q_S(\boldsymbol{\beta}^{(S)}, \eta), p(\boldsymbol{\beta}^{(S)}, \eta \mid D, D_0, S))$, we propose to approximate the marginal likelihood for $D$ by $\hat{p}(D \mid S) = \exp(\mathcal{L}(q_S))$.
\cite{Zhang2024} study the consistency of this approximation for model selection.
Computing $\mathcal{L}(q_S)$ requires the normalising constant $c_0(\eta)$.
For this, we employ a Laplace approximation, which can be used to estimate $p(D_0 \mid S)$ as well. 

For each $\eta \in [0,1]$, the Laplace approximation of $c_0(\eta)$ is given by
\[
\log c_0(\eta) \approx \log[ L(D_0 \mid \hat{\boldsymbol{\beta}}_\eta)^\eta \pi_0(\hat{\boldsymbol{\beta}}_\eta)] - \frac{1}{2} \log{\det{\mathcal{J}(\hat{\boldsymbol{\beta}}_\eta)}} + \frac{d}{2}\log(2\pi),
\]
where $\hat{\boldsymbol{\beta}}_\eta$ maximises $L(D_0 \mid \beta)^\eta \pi_0(\beta)$ and $\mathcal{J}(\hat{\boldsymbol{\beta}}_\eta) = - (\nabla_\beta^2 \log[ L(D_0 \mid \beta)^\eta \pi_0(\beta)])\vert_{\beta = \hat{\boldsymbol{\beta}}_\eta}$ is the negative Hessian at the mode.
Since evaluating $\mathcal{L}(q)$ requires drawing multiple samples from the variational approximation and evaluating $c_0(\eta)$ for each sample, we compute the Laplace approximation for a linear grid of 20 points over $[0,1]$ and approximate the remaining values using interpolation. 
Each of the 15 models is fitted by VNPP as above, with 20,000 iterations of Algorithm~\ref{alg:vnpp}.
The reference model probabilities are obtained by bridge sampling from approximate MCMC samples with 1,000 warmup and 1,000 sampling iterations per model.

Table~\ref{tab:logistic_regression_var_sel_model_prob} presents the results for this analysis.
Both methods rank the 15 models in the same order, and their posterior probabilities differ by at most 0.04 -- for the full model ($0.399$ \textit{vs} $0.359$).

\begin{table}[!htb]
\centering
\resizebox{\ifdim\width>\linewidth\linewidth\else\width\fi}{!}{
\begin{tabular}{lc>{}c|lcc}
\toprule
Covariates & MCMC & VNPP & Covariates & MCMC & VNPP\\
\midrule
age, treatment, race, cd4 & 0.3989 & 0.3588 & age, treatment, race & $2.25\times 10^{-7}$ & $2.88\times 10^{-7}$\\
age, treatment, cd4 & 0.2658 & 0.2923 & age, treatment & $1.58\times 10^{-7}$ & $2.17\times 10^{-7}$\\
treatment, race, cd4 & 0.1198 & 0.1195 & treatment, race & $3.41\times 10^{-8}$ & $4.28\times 10^{-8}$\\
treatment, cd4 & 0.0699 & 0.0741 & age, race & $2.26\times 10^{-8}$ & $2.89\times 10^{-8}$\\
age, race, cd4 & 0.0688 & 0.0724 & treatment & $2.03\times 10^{-8}$ & $2.85\times 10^{-8}$\\
age, cd4 & 0.0395 & 0.0447 & age & $1.36\times 10^{-8}$ & $1.94\times 10^{-8}$\\
race, cd4 & 0.0256 & 0.0256 & race & $4.15\times 10^{-9}$ & $5.80\times 10^{-9}$\\
cd4 & 0.0117 & 0.0126 &  &  & \\
\bottomrule
\end{tabular}}
\caption{\textbf{Comparison between approximate MCMC and variational approximation for the posterior model probabilities.}
Posterior model probabilities $p(S\mid D, D_0)$ for the 15 subsets of covariates,
with $p(S)\propto p(D_0\mid S)$. MCMC, bridge sampling applied to approximate MCMC draws (four chains of 1,000 warm-up and 1,000 sampling iterations per model); VNPP,
$\exp\{\mathcal L(q_S)\}$, with $\log c_0(\eta)$ from a Laplace approximation interpolated over a grid of $\eta$.
Models are listed in decreasing order of their MCMC probability; the right-hand block contains the seven subsets that exclude cd4.
}
\label{tab:logistic_regression_var_sel_model_prob}
\end{table}

\subsection{Proportional hazards models in melanoma trials}
\label{sec:survival}

Time-to-event outcomes, such as progression-free survival (PFS) and overall survival (OS), are commonly used as primary endpoints in clinical trials. Unlike continuous or binary outcomes, the amount of information in survival data depends primarily on the number of observed events rather than the total sample size.
Thus, studies often require long follow-up periods to accumulate sufficient information, especially in the presence of censoring, making it particularly valuable to borrow information from compatible historical studies to improve estimation efficiency and potentially reduce study duration and cost. 

\begin{figure}[!htb]
    \centering
    \includegraphics[width=\linewidth]{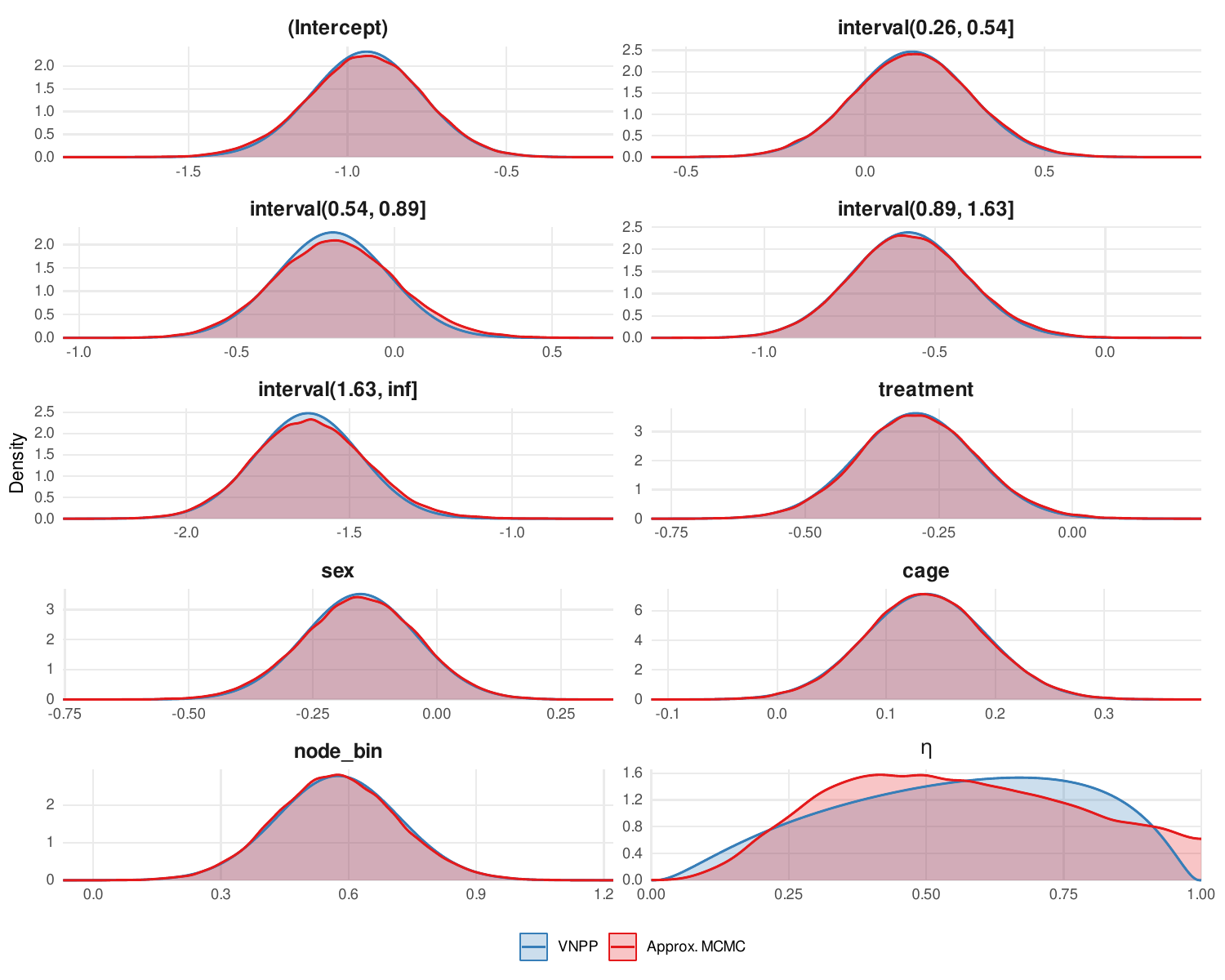}
    \caption{\textbf{Marginal posterior distributions for the Poisson regression parameters and the discounting factor.}
    Marginal posterior distributions for the melanoma proportional hazards model under VNPP (blue) and approximate MCMC (red). 
    The panels show the intercept (log baseline hazard in the first interval) and the log ratios of the baseline hazard in each later interval to that in the
first, with interval end points in years.
The log hazard ratios for treatment, sex, standardized age and more than one positive lymph node; and the discounting parameter $\eta$.}
    \label{fig:poisson_reg_marginals}
\end{figure}

Now we illustrate the proposed method using survival data from two melanoma clinical trials~\citep{Ibrahim2012}.
The historical dataset corresponds to study E1684 \citep{E1684} with $n_0 = 262$ subjects, while the current dataset corresponds to study E1690 \citep{E1690} with $n = 426$ subjects.
The event of interest is death or disease progression.
For each subject, we observe the event or censoring time (whichever occurs first) and an event indicator. 
The covariates are the treatment indicator, sex, age, and an indicator for having more than one cancerous lymph node (denoted node\_bin).
For ease of computation, the age variable is centred and scaled (denoted cage).

We consider a proportional hazards model with a piecewise constant baseline hazard, implemented via a Poisson representation of the likelihood (the so-called Poisson trick), with five disjoint time intervals chosen so that each interval contains approximately the same number of events in the current dataset.
Details of the Poisson representation and its equivalence with the proportional hazards likelihood are provided in Appendix~\ref{sec:ptrick}.
The baseline hazard is parametrised by an intercept, equal to the log baseline hazard $\log\lambda_1$ in the first interval, and four interval contrasts $\log(\lambda_j/\lambda_1)$, $j=2,\dots,5$, entering the linear predictor through interval indicators.
We specify a $\mathrm{Normal}(0,25)$ prior for the intercept, independent $\mathrm{Normal}(0,1)$ priors for the interval contrasts and the regression coefficients,
and a uniform prior for the discounting factor.
To approximate the posterior we run 20,000 iterations of gradient ascent warmup, followed by 20,000 iterations of Algorithm~\ref{alg:vnpp} with $\delta_k = 10^{-3} k^{-0.5}$ and $\gamma = 4\times 10^{-3}$ to estimate the variational parameters.
Approximate MCMC uses four chains with 10,000 warmup and 10,000 sampling iterations.

Figure~\ref{fig:poisson_reg_marginals} displays the marginal posterior distributions of the regression coefficients, baseline hazard parameters, and the discounting factor $\eta$, comparing the variational approximation with the approximate MCMC output.
The two marginals of $\eta$ differ slightly in shape and the
boundary limitation of the Gaussian family on $\alpha$ already seen in Figure~\ref{fig:lin_reg_sim_compat_marginals} is present here.
The other marginals agree nonetheless, as \S\,3.2 predicts: given $q_A$, the optimal $q_T$ depends on $q_A$ only through $\bar\eta=E_{q_A}(\eta)$.
Overall, the variational approximation closely matches the MCMC benchmark for all regression parameters and baseline hazards. 

%% file: lin_reg_pred_table.tex
\begin{table}[!htb]

\centering

\begin{tabular}{llrrrrrc}
\toprule
Dimension & Method & 2.5\% & Median & 97.5\% & Mean & SD & MCSE ($\times 10^{-3}$)\\
\midrule
 & Approx. MCMC & 7.54 & 9.63 & 11.91 & 9.66 & 1.12 & $24.14$\\

 & Exact MCMC & 7.59 & 9.71 & 11.87 & 9.71 & 1.07 & $23.34$\\

 & VNPP & 7.57 & 9.68 & 11.64 & 9.67 & 1.06 & $23.60$\\

\multirow[t]{-3}{*}[\normalbaselineskip]{\raggedright\arraybackslash 10} & Exact VNPP & 7.61 & 9.67 & 11.88 & 9.68 & 1.11 & $24.83$\\
\cmidrule{1-8}
 & Approx. MCMC & 18.08 & 20.22 & 22.30 & 20.23 & 1.08 & $23.70$\\

 & Exact MCMC & 18.10 & 20.27 & 22.39 & 20.26 & 1.10 & $22.92$\\

 & VNPP & 18.12 & 20.24 & 22.43 & 20.24 & 1.09 & $24.47$\\

\multirow[t]{-3}{*}[\normalbaselineskip]{\raggedright\arraybackslash 20} & Exact VNPP & 18.09 & 20.22 & 22.28 & 20.21 & 1.07 & $23.89$\\






\cmidrule{1-8}
 & Approx. MCMC & 47.73 & 49.81 & 51.90 & 49.81 & 1.06 & $25.69$\\

 & Exact MCMC & 47.66 & 49.79 & 52.09 & 49.82 & 1.12 & $25.33$\\

 & VNPP & 47.63 & 49.86 & 52.00 & 49.85 & 1.10 & $24.60$\\

\multirow[t]{-3}{*}[\normalbaselineskip]{\raggedright\arraybackslash 50} & Exact VNPP & 47.81 & 49.84 & 51.91 & 49.83 & 1.06 & $23.60$\\












\cmidrule{1-8}
 & Approx. MCMC & 97.94 & 99.90 & 101.84 & 99.91 & 1.00 & $22.92$\\

 & Exact MCMC & 97.93 & 99.91 & 101.82 & 99.89 & 1.00 & $22.73$\\

 & VNPP & 97.94 & 99.90 & 101.95 & 99.88 & 1.04 & $23.34$\\

\multirow[t]{-3}{*}[\normalbaselineskip]{\raggedright\arraybackslash 100} & Exact VNPP & 97.87 & 99.84 & 101.93 & 99.85 & 1.00 & $22.45$\\
\bottomrule
\end{tabular}

\caption{\label{tab:pred_summaries}\textbf{Comparison of summaries of the posterior predictive distribution for the point $x = (1,\dots,1)$ across inference methods}.
We show the posterior mean, median and 95\% credibility interval, along with posterior standard deviation (SD) and the Monte Carlo standard error (MCSE).
All methods use 2,000 samples. Approximate and exact MCMC samples consist of 500 draws from each chain, whereas the samples from the variational approximation are independent.}
\end{table}

%% file: lin_reg_sim_incompat_table.tex
\begin{table}[H]
\centering

\begin{tabular}{llrrrc}
\toprule
Parameter & Method & Bias & MSE & WIS & Coverage (95\%)\\
\midrule
 & Approx. MCMC & 0.034 & 0.011 & 0.049 & 0.932\\

 & Exact MCMC & 0.035 & 0.011 & 0.049 & 0.926\\

 & VNPP & 0.035 & 0.011 & 0.049 & 0.922\\

\multirow[t]{-3}{*}[\normalbaselineskip]{\raggedright\arraybackslash $\beta_0$} & Exact VNPP & 0.034 & 0.011 & 0.049 & 0.922\\
\cmidrule{1-6}
 & Approx. MCMC & 0.019 & 0.009 & 0.044 & 0.948\\

 & Exact MCMC & 0.019 & 0.009 & 0.045 & 0.948\\

 & VNPP & 0.019 & 0.009 & 0.045 & 0.944\\

\multirow[t]{-3}{*}[\normalbaselineskip]{\raggedright\arraybackslash $\beta_1$} & Exact VNPP & 0.018 & 0.009 & 0.044 & 0.944\\
\cmidrule{1-6}
 & Approx. MCMC & -0.004 & 0.005 & 0.032 & 0.952\\

 & Exact MCMC & -0.004 & 0.005 & 0.032 & 0.952\\

 & VNPP & 0.000 & 0.005 & 0.033 & 0.924\\

\multirow[t]{-3}{*}[\normalbaselineskip]{\raggedright\arraybackslash $\sigma$} & Exact VNPP & -0.001 & 0.005 & 0.032 & 0.922\\
\bottomrule
\end{tabular}
\caption{\textbf{Linear regression simulation study, incompatible historical data.} Bias and mean squared error (MSE) of the posterior median, weighted interval score (WIS) and empirical coverage of the central 95\% credible interval, averaged over 500 replicates.}
\label{tab:lin_reg_incompat}
\end{table}

%% file: lin_reg_sim_compat_table.tex
\begin{table}[H]
\centering

\begin{tabular}{llrrrc}
\toprule
Parameter & Method & Bias & MSE & WIS & Coverage (95\%)\\
\midrule
 & Approx. MCMC & -0.001 & 0.005 & 0.034 & 0.966\\

 & Exact MCMC & -0.001 & 0.005 & 0.034 & 0.968\\

 & VNPP & -0.001 & 0.005 & 0.033 & 0.962\\

\multirow[t]{-3}{*}[\normalbaselineskip]{\raggedright\arraybackslash $\beta_0$} & Exact VNPP & -0.001 & 0.005 & 0.033 & 0.962\\
\cmidrule{1-6}
 & Approx. MCMC & -0.005 & 0.006 & 0.035 & 0.958\\

 & Exact MCMC & -0.005 & 0.006 & 0.034 & 0.960\\

 & VNPP & -0.005 & 0.006 & 0.034 & 0.960\\

\multirow[t]{-3}{*}[\normalbaselineskip]{\raggedright\arraybackslash $\beta_1$} & Exact VNPP & -0.005 & 0.006 & 0.034 & 0.960\\
\cmidrule{1-6}
 & Approx. MCMC & -0.031 & 0.003 & 0.026 & 0.954\\

 & Exact MCMC & -0.031 & 0.003 & 0.026 & 0.956\\

 & VNPP & -0.027 & 0.003 & 0.025 & 0.938\\

\multirow[t]{-3}{*}[\normalbaselineskip]{\raggedright\arraybackslash $\sigma$} & Exact VNPP & -0.027 & 0.003 & 0.025 & 0.940\\
\bottomrule
\end{tabular}
\caption{\textbf{Linear regression simulation study, compatible historical data.} Bias and mean squared error (MSE) of the posterior median, weighted interval score (WIS) and empirical coverage of the central 95\% credible interval, averaged over 500 replicates.}
\label{tab:lin_reg_sim_compat}
\end{table}

%% file: 005-discussion.tex
\section{Discussion and conclusions}
\label{sec:discussion}


As data accumulate, efficient methods for incorporating historical data in Bayesian analysis will become ever more relevant.
The normalised power prior (NPP) stands out as a straightforward and semi-automatic way of achieving dynamic borrowing of historical information.
In connection with the broader literature, the power prior can be seen as a "regular" update of a Gibbs posterior, i.e., a Bayesian update where the Gibbs posterior conditional on the historical data $p_\eta(\theta \mid D_0)$ is used as the prior for the likelihood of the current data $D$.
Alternatively, it can also be seen as a Gibbs posterior with an informative prior -- in this case the "regular posterior" $p(\theta \mid D)$.
The normalised power prior adds considerable difficulty because it leads to a doubly intractable problem~\citep{Carvalho2021}, thus being particularly amenable to variational approaches~\citep{Haran2026}.

In order to situate and motivate variational methods, in this paper we have provided a detailed asymptotic analysis of the NPP.
Our asymptotic analysis is more in line with classical analysis where one investigates what happens as the data grow under assumptions on the marginal distribution of the data (both historical and current), whereas other studies, such as \citet{Ye2022} and \citet{Shen2026}, adopt a perspective in which the observed data (or sufficient statistics, $T(D_0), T(D)$) take on certain values (e.g., $T(D_0) = T(D)$) even as $n_0, n \to \infty$.
The approach in \citet{Shen2026} relies on non-probabilistic convergence results \citep{Chen1985} and fixes the data event, which is awkward in terms of establishing frequentist properties. 

Our proposal employs a factorised variational family $q(\theta, \alpha) = q_T(\theta)q_A(\alpha)$, in which the model parameters $\theta$ and $\alpha = \operatorname{logit}(\eta)$ are independent under the approximation.
A joint Gaussian family on $(\theta, \alpha)$ would allow for posterior dependence between the two.
In practice, however, this choice leads to a considerably harder optimisation problem, since under discrepancy the parameters governing $\alpha$ are strongly correlated with the parameters governing $\theta$, and this makes gradient-based optimisers more sensitive to step size and to initialisation.
Separating the two blocks with the independent family removes much of this coupling and gives a better-conditioned objective at the cost of ignoring posterior correlation between $\theta$ and $\alpha$, which may lead to underestimated uncertainty in the resulting approximation when the correlation is strong \citep{Blei2017} -- see for instance Figure~\ref{fig:log_reg_bivariates}.

Overall, variational approaches to the normalised power prior show promise for real-world applications due to being computationally feasible for high-dimensional problems where approximate methods might be computationally prohibitive and having good guarantees for the parameter block whereas current approximate methods might fail without warning (Figure~\ref{fig:lin_reg_sim_incompat_linear_marginals}).
Future research should investigate better variational families, further improve ELBO gradient estimation, and develop adaptive tuning of the estimator hyperparameters.
As some of our results demonstrate, however, limitations in the variational family will sometimes lead to approximations which are not optimal, especially for the marginal posterior of the discounting factor $\eta$ -- see Figures~\ref{fig:lin_reg_sim_compat_marginals} and~\ref{fig:poisson_reg_marginals}.
Therefore, it is important to develop methods to sample from the posterior resulting from the NPP exactly~\citep{Park2018}, and this is the subject of ongoing work.

%% file: app.tex
\appendix

\setcounter{table}{0}
\setcounter{figure}{0}
\renewcommand{\thetable}{S\arabic{table}}
\renewcommand{\thefigure}{S\arabic{figure}}

\section{Alternative estimators of the normalising constant and variational families}
\label{suppsec:norm_const_estimation}

We study two components of VNPP in isolation: the estimator of $\dv*{\log c_0(\eta)}{\eta}$ used in the gradient of the ELBO \eqref{eq:elbo-grad}, and the variational family.
Both studies use the linear model of Section~\ref{sec:linreg}, for which $c_0(\eta)$ is known in closed form and the posterior can be computed exactly by integrating $\eta$ numerically.
The data are the first replicate of each scenario of the simulation study of Section~\ref{sec:sim_study} (incompatible and compatible historical data), with $p=9$ predictors, $n=100$ current observations and $n_0 = 100$ historical observations, and the initial prior is that of Section~\ref{sec:sim_study}.
Every fit uses the settings of VNPP in the simulation study: 80,000 iterations of Adam warmup and 100,000 iterations of Algorithm~\ref{alg:vnpp} with $\delta_k = 10^{-2}k^{-1/2}$ and $m_k = 4$.
We measure the quality of a fit $q$ by its Kullback--Leibler divergence from the exact posterior. 

\subsection{Estimators of the derivative of the log normalising constant}

With the factorised family of Section~\ref{sec:computation}, we compare four estimators of $\dv*{\log c_0(\eta)}{\eta} = \mathbb{E}_{\pi_{\scriptscriptstyle\mathrm{PP}}^{(\eta)}}[\log L(D_0 \mid \theta)]$:
\begin{enumerate}
    \item Exact: the closed-form derivative of \eqref{eq:c0_lin_reg};
    \item Langevin: $T = 20$ steps of the persistent ULA chain \eqref{eq:langevin} per estimate, as in Algorithm~\ref{alg:vnpp}, with the step size of the simulation study ($\gamma = 10^{-2}$ for incompatible and $\gamma = 10^{-3}$ for compatible historical data);
    \item MALA: $T=20$ Metropolis-adjusted Langevin steps of a persistent chain per estimate.
    Its step size is tuned before fitting at 20 equally spaced values of $\eta \in [0,1]$, by a search over up to 15 fresh chains of 2,000 steps targeting an acceptance rate of $0.574$, and interpolated in $\eta$ by monotone cubic interpolation.
    \item Laplace: the second-order approximation $\log L(D_0 \mid \hat\theta_\eta) + \tfrac{1}{2}\operatorname{tr}\{\mathcal{J}_\eta^{-1} \nabla^2 \log L(D_0 \mid \hat\theta_\eta)\}$, where $\hat\theta_\eta$ is the mode of the power prior and $\mathcal{J}_\eta$ the negative Hessian of its log density there, computed at $100$ equally spaced values of $\eta \in [0,1]$ and interpolated by monotone cubic interpolation.
\end{enumerate}

\begin{figure}[H]
    \centering
    \includegraphics[width=\linewidth]{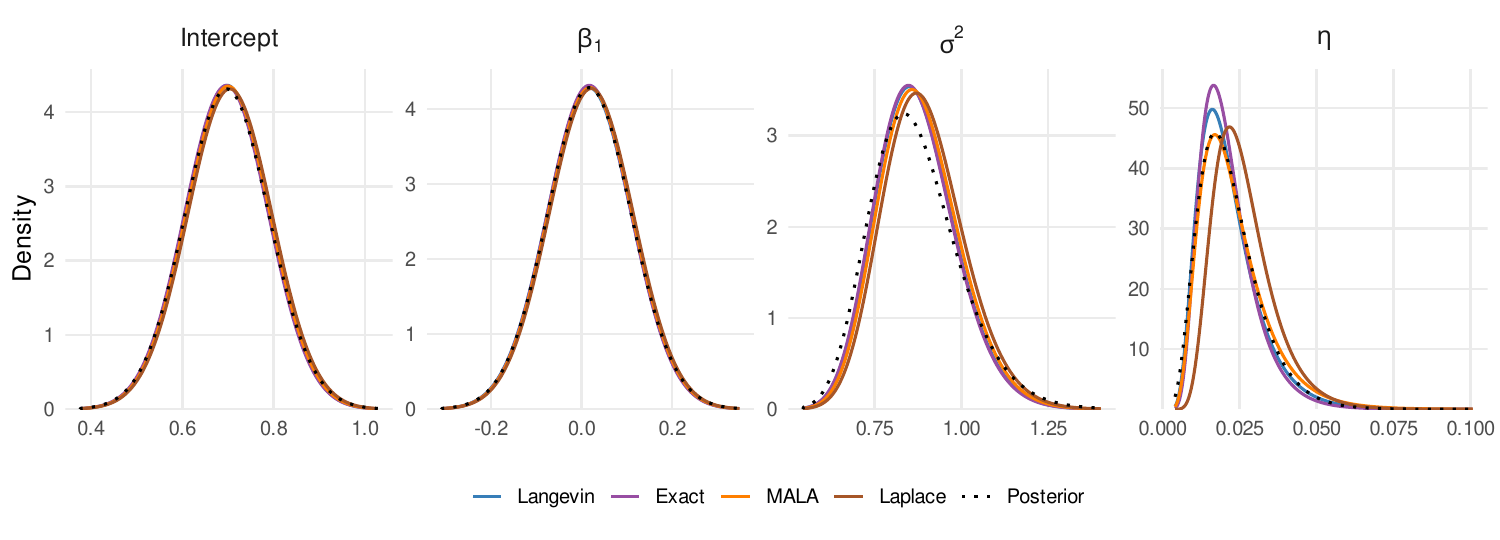}
    \caption{\textbf{Estimators of $\dv*{\log c_0(\eta)}{\eta}$ in VNPP with incompatible historical data.} Marginals of the factorised approximation for the intercept, the first regression coefficient, $\sigma^2$ and $\eta$, against the exact posterior.}
    \label{fig:incompat_normaliser_marginals}
\end{figure}

\begin{figure}[H]
    \centering
    \includegraphics[width=\linewidth]{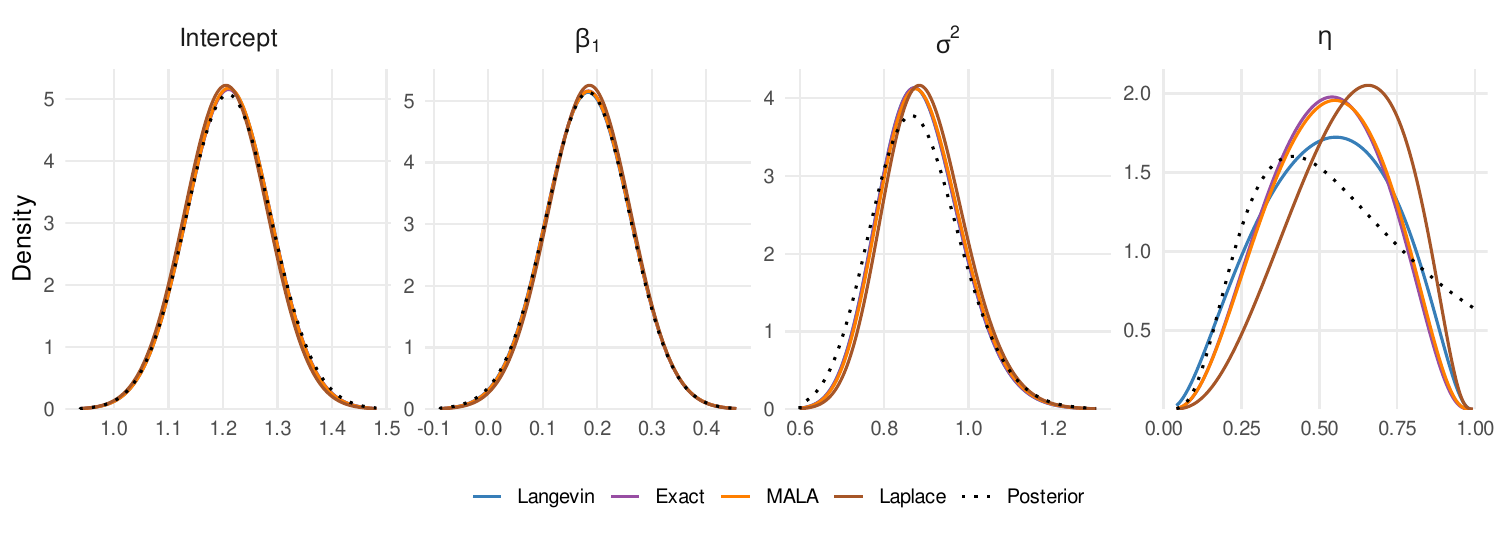}
    \caption{\textbf{Estimators of $\dv*{\log c_0(\eta)}{\eta}$ in VNPP with compatible historical data.} Marginals of the factorised approximation for the intercept, the first regression coefficient, $\sigma^2$ and $\eta$, against the exact posterior.}
    \label{fig:compat_normaliser_marginals}
\end{figure}

Figures~\ref{fig:incompat_normaliser_marginals} and \ref{fig:compat_normaliser_marginals} show the marginals of the fits.
All four estimators give practically the same marginals for the regression coefficients and $\sigma^2$, and differ only in $\eta$.
The Langevin estimator is about as accurate as the exact derivative ($D_{\mathrm{KL}} = 0.17$ against 0.16 with incompatible, and 0.36 against 0.35 with compatible historical data).
MALA is as accurate (0.20 and 0.35), but it requires tuning its step size over $\eta$ and takes about 50\% longer than the Langevin estimator (19 against 13 seconds).
The Laplace approximation is the least accurate (0.30 and 0.38), especially with incompatible historical data when the marginal of $\eta$ is concentrated near 0, where the Gaussian approximation is less accurate.

\subsection{Variational families}

We compare the factorised family $q_T(\theta)q_A(\alpha)$ of Section~\ref{sec:computation} with a full-rank Gaussian $q(\theta, \alpha)$ over all parameters jointly.
To separate the family from the estimator of $\dv*{\log c_0(\eta)}{\eta}$, each family is fitted both with the exact derivative and by VNPP with the Langevin estimator.

\begin{figure}[!htb]
    \centering
    \includegraphics[width=\linewidth]{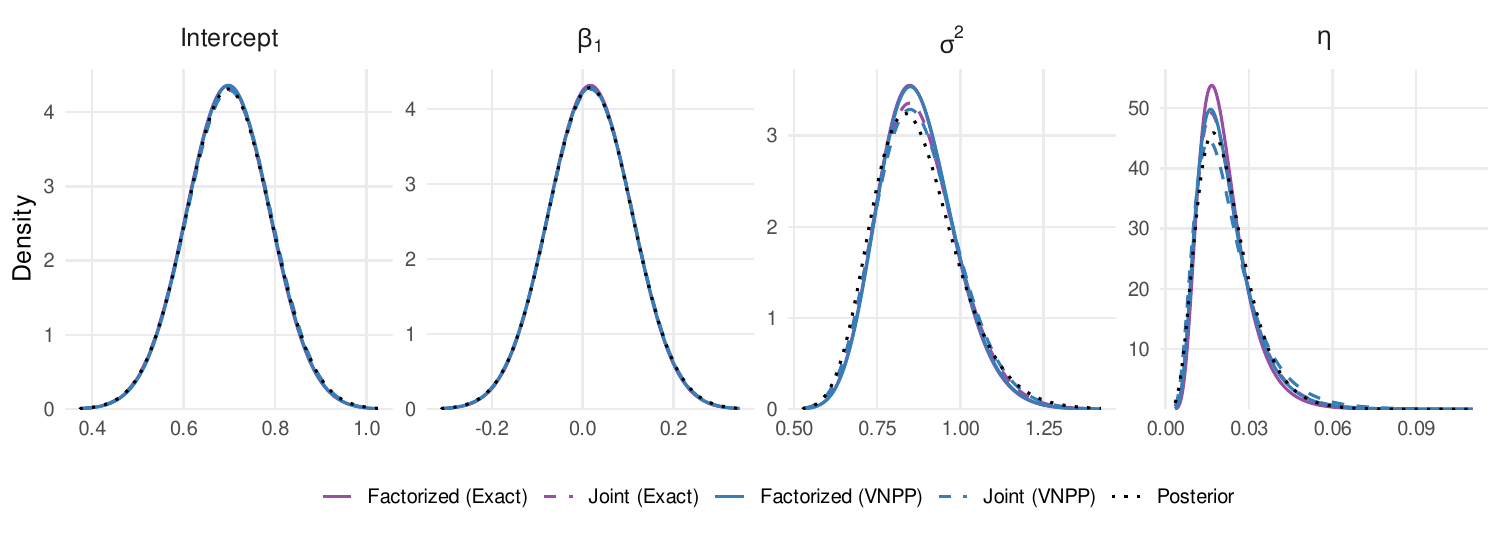}
    \caption{\textbf{Marginal posterior distributions for the factorised and joint variational families with incompatible historical data}, each fitted with the exact derivative of $\log c_0(\eta)$ (Exact) and with the Langevin estimator (VNPP), against the exact posterior.}
    \label{fig:incompat_family_marginals}
\end{figure}

\begin{figure}[!htb]
    \centering
    \includegraphics[width=\linewidth]{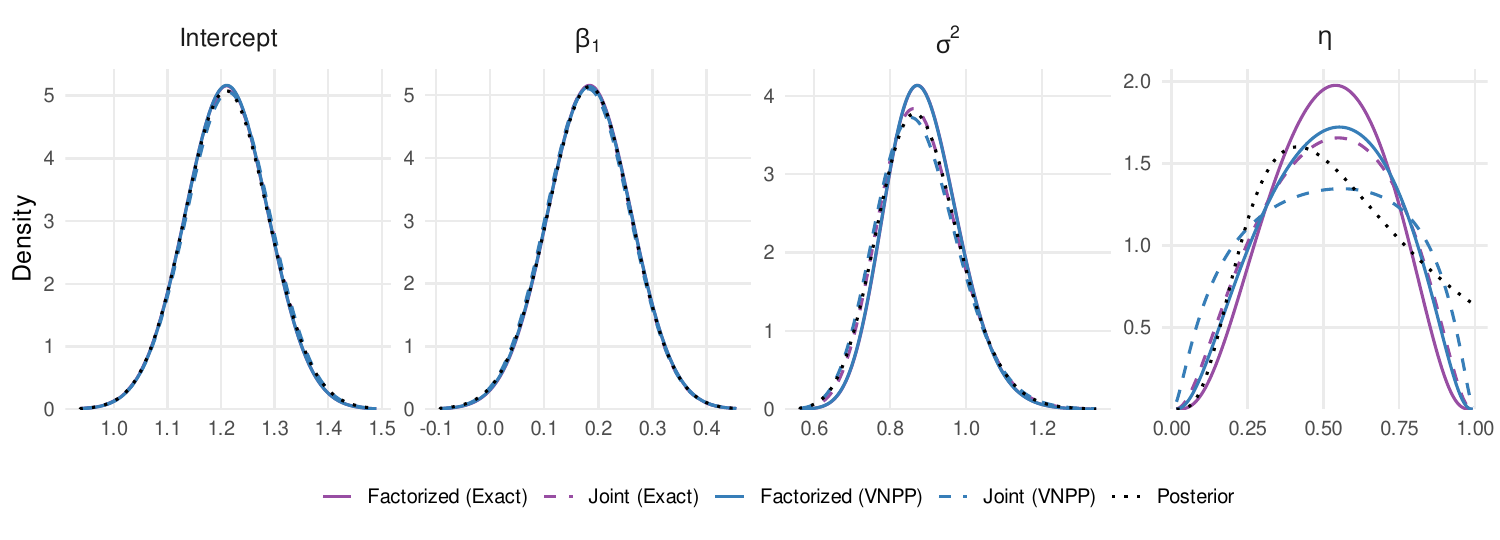}
    \caption{\textbf{Marginal posterior distributions for the factorised and joint variational families with compatible historical data}, each fitted with the exact derivative of $\log c_0(\eta)$ (Exact) and with the Langevin estimator (VNPP), against the exact posterior.}
    \label{fig:compat_family_marginals}
\end{figure}

Figures~\ref{fig:incompat_family_marginals} and \ref{fig:compat_family_marginals} show the marginals of the fits.
With the exact derivative, the joint family is clearly better ($D_{\mathrm{KL}} = 0.07$ against 0.16 with incompatible, and $0.13$ against 0.35 with compatible historical data), as it captures the dependence between $\eta$ and the other parameters.
With the Langevin estimator and $T=20$, both families come close to their fits with the exact derivative (0.08 and 0.19 for the joint family).

\begin{figure}[H]
    \centering
    \includegraphics[width=\linewidth]{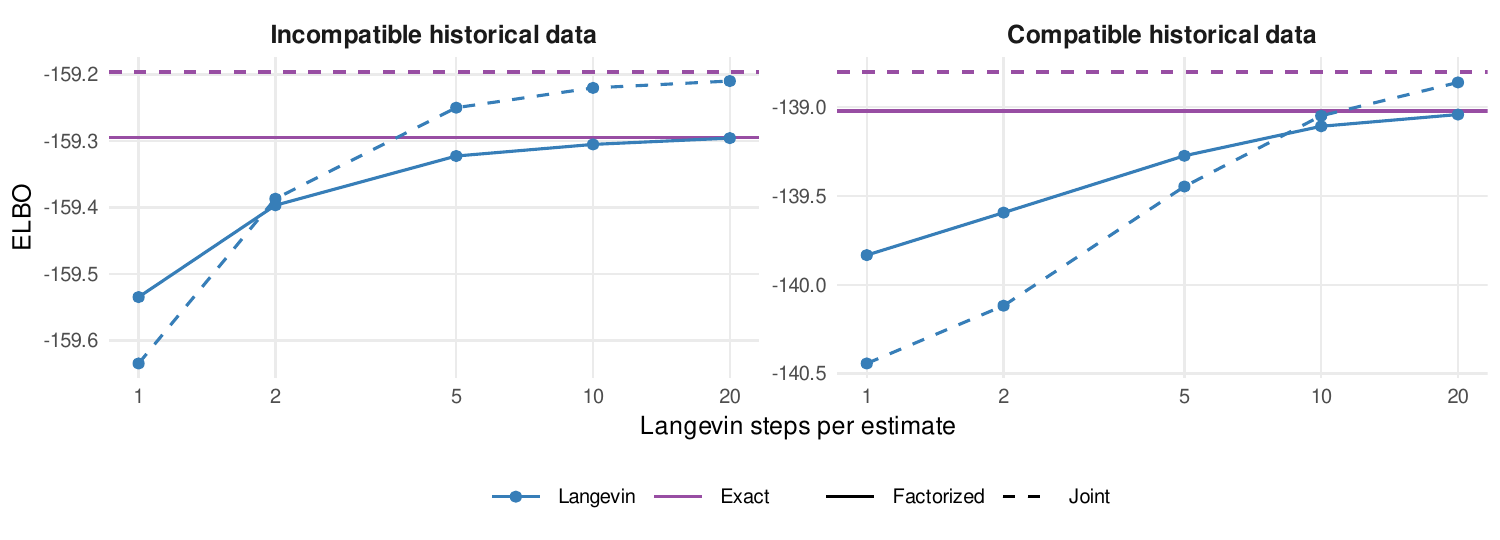}
    \caption{\textbf{ELBO of the factorised and joint families against the number $T$ of Langevin steps per estimate of $\dv*{\log c_0(\eta)}{\eta}$}. The horizontal lines show the ELBO of each family fitted with the exact derivative. The ELBO is evaluated with the exact $\log c_0(\eta)$.}
    \label{fig:family_steps}
\end{figure}

The Langevin estimate is, however, only accurate if the chain keeps up with $\eta$, which changes at every draw.
Figure~\ref{fig:family_steps} shows the ELBO of both families as the number $T$ of Langevin steps per estimate varies from 1 to 20.
With fewer steps, the chain lags behind $\eta$, its estimate $\dv*{\log c_0(\eta)}{\eta}$ is biased, and both families deteriorate, but the joint family does so much faster.
The factorised family, in contrast, is within 0.1 of the ELBO of its exact fit for $T \geq 10$ in both scenarios.
The joint family thus gives better approximations when $\dv*{\log c_0(\eta)}{\eta}$ is estimated accurately, but its accuracy depends more on that of the estimator, which cannot be checked in applications where $c_0(\eta)$ is intractable.
This motivates our use of the factorised family in the main text, while better estimators of the derivative $\dv*{\log c_0(\eta)}{\eta}$ could make the joint family a reliable alternative.

\section{Proportional hazards model via GLM (Poisson trick)}
\label{sec:ptrick}

Time-to-event analysis can be conducted using the so-called Poisson trick for proportional hazards (PH) models with piecewise constant baseline hazards \citep{friedman1982piecewise}. Let \[h(t \mid x) = h_0(t) \exp\{x^{\top} \beta\}\] denote the hazard function at time $t$ given covariates $x \in \mathbb{R}^{p}$, where $h_0(\cdot)$ is the baseline hazard function and $\beta \in \mathbb{R}^{p}$ is the vector of log hazard ratios. To model piecewise constant baseline hazards, we partition the time axis into $J$ disjoint intervals $\{ I_j = (s_{j-1}, s_j], j = 1, \ldots, J \}$, where $0 = s_0 < s_1 < \cdots < s_{J-1} < s_J = \infty$. The hazard function can then be written as
\begin{align}
     h(t \mid x) = \exp\{x^{\top} \beta\} \prod_{j=1}^J \lambda_j^{\mathbf{1}\{t \in I_j\}}, \label{eq:pwe_haz}
\end{align}
where $\lambda = (\lambda_1, \ldots, \lambda_J)$, with $\lambda_j > 0$ for $j = 1, \ldots, J$, is the vector of interval-specific baseline hazard parameters, and $\mathbf{1}\{A\}$ denotes the indicator function, which equals 1 if $A$ is true and $0$ otherwise. Note that the baseline hazard in \eqref{eq:pwe_haz} is constant within each interval $I_j$.

Let $R_j(t) = \left[ \min\{ t, s_j \} - s_{j-1} \right]_+$ denote the time at risk accrued in interval $I_j$ up to time $t$, where $[x]_+ = x\: \mathbf{1}\{x > 0\}$ denotes the positive part of $x$. The survival function corresponding to \eqref{eq:pwe_haz} is given by
\begin{align}
     S(t \mid x) &= \exp\left\{ -\int_0^t h(s \mid x) \dd s \right\} \notag \\
     &= \prod_{j=1}^J \exp\left\{ - \lambda_j \exp\{x^{\top} \beta\}\: R_j(t) \right\}.
\end{align}
Let $D = \{ (y_i, \nu_i, x_i), i = 1, \ldots, n \}$ denote the current dataset consisting of $n$ i.i.d. observations. For subject $i$, $y_i = \min\{ t_i, c_i \}$ is the observed time, where $t_i > 0$ is the event time and $c_i > 0$ is the censoring time; $\nu_i = \mathbf{1}\{t_i \le c_i\}$ is the event indicator; and $x_i$ is the vector of baseline covariates. Under the assumption of non-informative censoring, the likelihood based on the current data is
\begin{align}
     L(\lambda, \beta \mid D) &= 
     \prod_{i=1}^n h(y_i \mid x_i)^{\nu_i}\: S(y_i \mid x_i)\notag \\ 
    &= \prod_{i=1}^n \prod_{j=1}^J \left( \lambda_j \exp\{x_{i}^{\top} \beta\} \right)^{z_{ij}} \exp\left\{ -\lambda_j \exp\{x_{i}^{\top} \beta\}\: R_j(y_i) \right\}\notag \\
    &\propto \prod_{i=1}^n \prod_{j=1}^{J_i} f_{\text{Pois}}\left( z_{ij} \mid \exp\left\{ \log \lambda_j + x_{i}^{\top} \beta + \log R_j(y_i) \right\} \right), \label{eq:pweph_like}
 \end{align}
 where $J_i$ represents the index of the interval during which subject $i$ experienced the event or was censored, so that subject $i$ is at risk over intervals $I_j$ for $j = 1, \ldots, J_i$. Here, $z_{ij} = \nu_i\: \mathbf{1}\{y_i \in I_j\}$ equals $1$ if subject $i$ experienced the event in interval $I_j$ and $0$ otherwise, and $f_{\text{Pois}}(z \mid \lambda) =  e^{-\lambda} \lambda^z / (z!)$ denotes the Poisson probability mass function with mean $\lambda$. 
 
 The final expression in \eqref{eq:pweph_like} is equivalent to the likelihood of a Poisson generalised linear model (GLM) with the canonical log link function, \[\log \mu_{ij} = \log \lambda_j + x_{i}^{\top} \beta + \log R_j(y_i),\quad i = 1, \ldots, n,\: j = 1, \ldots, J_i.\]
 Thus, fitting a PH model with piecewise constant baseline hazards is equivalent to fitting a Poisson GLM with an interval-specific intercept and an offset given by the logarithm of the time at risk in interval $I_j$. Since the Poisson and survival likelihoods differ only by a multiplicative factor that is independent of the model parameters, they yield the same normalised power prior and the corresponding posterior distribution.

\section{Proofs}
\label{app:sec:proofs}

\subsection{Auxiliary results}

Lemmas~\ref{lemma:perturbed-theta} and~\ref{lemma:unif-conc-rate} are stated and proved in Section~\ref{app:sec:main-proofs} immediately after the proof of Lemma~\ref{lemma:LAN}, because their proofs use the quantities $\tau$, $K_0$ and $V(\theta,\eta)$ and the relations \eqref{eq:ulln-unif}, \eqref{eq:foc-emp}, \eqref{eq:taylor-crit} and \eqref{eq:delta-tight} established there.

\begin{lemma}
    Under the conditions in Theorem~\ref{thm:concentration_eta},
    \[
        \sup_{\eta \in [0,1]} \norm{\hat\theta_{n,\eta} - \theta_{\eta}^*} \xrightarrow[]{P_{n,n_0}} 0.
    \]
    \label{lemma:unif_conv_theta_hat}
\end{lemma}

\begin{proof}[Proof of Lemma~\ref{lemma:unif_conv_theta_hat}]
    The map $\eta \mapsto \theta_\eta^*$ is uniformly continuous by Berge's maximum theorem.
    For a fixed $\varepsilon > 0$, define
    \begin{equation}
    g(\varepsilon) = \inf_{\eta \in [0,1]} \qty[ \ell_\eta(\theta_\eta^*) - \sup_{\theta \in K\setminus B(\theta_\eta^*, \varepsilon)} \ell_\eta(\theta) ].
    \label{eq:gamma_gap}    
    \end{equation}
    Let us see that $g(\varepsilon) > 0$.
    Suppose otherwise. 
    Then there exist sequences $\eta_k \in [0,1], \theta_k \in K\setminus B(\theta_{\eta_k}^*, \varepsilon)$ with $\ell_{\eta_k}(\theta_{\eta_k}^*) - \ell_{\eta_k}(\theta_k) \to 0$.
    By compactness of $[0,1] \times K$, we can pass to a subsequence along which $\eta_k \to \tilde\eta$ and $\theta_{k} \to \tilde\theta \in K$.
    Using the continuity of $\eta \mapsto \theta_\eta^*$, we have $\theta_{\eta_k}^* \to \theta_{\tilde\eta}^*$, and since $\norm{\theta_k - \theta_{\eta_k}^*} \geq \varepsilon$ for every $k$, taking the limit gives $\norm{\tilde\theta-\theta_{\tilde\eta}^*} \geq \varepsilon >0$, so $\tilde\theta \neq \theta_{\tilde\eta}^*$.
    By joint continuity of $\ell_\eta$, $\ell_{\eta_k}(\theta_{\eta_k}^*) \to \ell_{\tilde\eta}(\theta_{\tilde\eta}^*)$ and $\ell_{\eta_k}(\theta_k) \to \ell_{\tilde\eta}(\tilde\theta)$, so $\ell_{\tilde\eta}(\theta_{\tilde\eta}^*) = \ell_{\tilde\eta}(\tilde\theta)$.
    This is a contradiction because $\theta_{\tilde\eta}^*$ is the unique maximiser of $\ell_{\tilde\eta}$.
    Therefore $g(\varepsilon) > 0$.

    Now fix $\varepsilon > 0$ such that $\varepsilon < \operatorname{dist}(\{\theta_\eta^* : \eta \in [0,1]\}, \partial K)$ and define the events
    \[
    E_n = \qty{ \sup_{\eta \in [0,1]} \sup_{\theta \in K} |\ell_{n,\eta}(\theta) - \ell_\eta(\theta)| \leq \min\qty(\frac{g(\varepsilon)}4, \frac{\kappa}{2} )},
    \]
    where $\kappa$ is from (B3) and $P_{n,n_0}(E_n) \to 1$ by assumption (B2).
    On $E_n$, for every $\eta \in [0,1]$ and $\theta \in K\setminus B(\theta_\eta^*, \varepsilon)$, 
    \[
    \ell_{n,\eta}(\theta_\eta^*) - \ell_{n,\eta}(\theta) \geq  \ell_\eta(\theta_\eta^*) - \ell_\eta(\theta) - g(\varepsilon)/2 \geq g(\varepsilon)/2 > 0.
    \]
    So on $E_n$, $\theta_\eta^*$ strictly beats every point of $K\setminus B(\theta_\eta^*, \varepsilon)$, uniformly in $\eta$.
    Hence the maximiser of $\ell_{n,\eta}$ restricted to $K$, $\tilde\theta_{n,\eta} = \argmax_{\theta \in K} \ell_{n,\eta}(\theta)$, satisfies $\tilde\theta_{n,\eta} \in B(\theta_\eta^*, \varepsilon)$ for every $\eta \in [0,1]$.

    Let $F_n$ denote the event in (B3).
    On $E_n \cap F_n$, for every $\eta$,
    \[
    \ell_{n,\eta}(\tilde\theta_{n,\eta}) \geq \ell_{n,\eta}(\theta_\eta^*) >  \ell_\eta(\theta_\eta^*) - \kappa \geq \sup_{\theta \in K^C} \ell_{n,\eta}(\theta).
    \]
    Hence the global maximiser over $\Theta = K\cup K^C$ satisfies $\hat\theta_{n,\eta} = \tilde\theta_{n,\eta} \in B(\theta_\eta^*, \varepsilon)$.

    Since $P_{n,n_0}(E_n \cap F_n) \to 1$,
    \[
    P_{n,n_0} \qty( \sup_{\eta \in [0,1]} \norm{\hat\theta_{n,\eta} - \theta_\eta^*} > \varepsilon ) \leq P_{n,n_0} ((E_n\cap F_n)^c) \to 0.
    \]
\end{proof}

\begin{lemma}
    Under the conditions of Theorem~\ref{thm:concentration_eta},
    \[
    \sup_{\eta\in[0,1]}\qty|
        \frac{1}{n} \log{Z_n(\eta)} - \ell_\eta(\theta_\eta^*) | \xrightarrow{P_{n,n_0}}0,
    \]
    where $Z_n(\eta) := \int_\Theta e^{n\ell_{n,\eta}(\theta)} \pi_0(\dd\theta)$.
    Moreover, for every $\varepsilon > 0$,
    \[
        \sup_{\eta \in [0,1]} p_{\scriptscriptstyle \mathrm{PP}}^{(\eta)} (\Theta \setminus B(\theta_\eta^*, \varepsilon) \mid D, D_0) \xrightarrow{P_{n,n_0}}0.
    \]
    \label{lemma:unif_conc_pp}
\end{lemma}

\begin{proof}[Proof of Lemma~\ref{lemma:unif_conc_pp}]
    Write $R_n = \sup_{\eta \in [0,1]}\sup_{\theta \in K} |\ell_{n,\eta}(\theta) - \ell_\eta(\theta)| = o_P(1)$.
    Let $F_n$ denote the event in (B3).
    On $F_n$,
    \[
        \sup_{\theta \in K^C} \ell_{n,\eta}(\theta) \leq \ell_{\eta}(\theta_\eta^*) - \kappa
    \]
    simultaneously for all $\eta \in [0,1]$.
    For $\theta \in K$, $\ell_{n,\eta}(\theta) \leq \ell_\eta(\theta) + R_n \leq \ell_\eta(\theta_\eta^*) + R_n$.
    Consequently, on $F_n$,
    \[
        Z_n(\eta) \leq \pi_0(K)e^{n[\ell_\eta(\theta_\eta^*) + R_n]} + \pi_0(K^C)e^{n[\ell_\eta(\theta_\eta^*) -\kappa]} \leq e^{n[\ell_\eta(\theta_\eta^*) + R_n]}.
    \]
    Hence
    \[
        \sup_{\eta \in [0,1]} \qty{ \frac{1}{n} \log{Z_n(\eta)} - \ell_\eta(\theta_\eta^*) } \leq R_n = o_P(1).
    \]

    For the lower bound, by (B1)  and continuity of $\eta \mapsto \theta_\eta^*$, there exists $\rho_0 > 0$ such that $T_{\rho_0} := \bigcup_\eta \bar{B}(\theta_\eta^*, \rho_0)$ is a compact subset of $\operatorname{int}(K)$.
    For $0\leq \rho \leq \rho_0$, define
    \[
        \omega(\rho) := \sup_{\eta \in [0,1]} \sup_{\theta \in B(\theta_\eta^*, \rho)} |\ell_\eta(\theta) - \ell_\eta(\theta_\eta^*)|.
    \]
    Uniform continuity of $(\theta,\eta) \mapsto \ell_\eta(\theta)$ on $[0,1]\times K$ implies $\omega(\rho) \to 0$ as $\rho \to 0$.

    Moreover, continuity and positivity of $\pi_0$ give
    \[
        c_\rho := \inf_{\eta \in [0,1]} \pi_0(B(\theta_\eta^*, \rho)) > 0.
    \]
    For every $\theta \in B(\theta_\eta^*, \rho)$, $\ell_{n,\eta}(\theta) \geq \ell_\eta(\theta_\eta^*) - \omega(\rho) - R_n$.
    Therefore $Z_n(\eta) \geq c_\rho e^{n[\ell_\eta(\theta_\eta^*) -\omega(\rho) - R_n]}$ uniformly in $\eta$, and hence
    \[
        \inf_{\eta \in [0,1]} \qty{ \frac{1}{n} \log{Z_n(\eta)} - \ell_\eta(\theta_\eta^*) } \geq -\omega(\rho) - R_n + \frac{\log{c_\rho}}{n}.
    \]
    For every $a > 0$, choose $\rho$ such that $\omega(\rho) < a/3$.
    Since $R_n = o_P(1)$ and $n^{-1}\log{c_\rho} \to 0$, the right-hand side is at least $-a$ with probability tending to one.
    This proves
    \[
    \sup_{\eta\in[0,1]}\qty|
        \frac{1}{n} \log{Z_n(\eta)} - \ell_\eta(\theta_\eta^*) | \xrightarrow{P_{n,n_0}}0.
    \]

    We now prove uniform concentration of the power posterior.
    Fix $\varepsilon > 0$ and define $g(\varepsilon) > 0$ as in \eqref{eq:gamma_gap}.
    Choose $0 < \rho < \operatorname{min}\{\rho_0, \varepsilon\}$ sufficiently small that $\omega(\rho) < \frac{1}{4} \operatorname{min}\{g(\varepsilon), \kappa\}$.
    On $F_n$,
    \[
        \int_{\Theta \setminus B(\theta_\eta^*, \varepsilon)} e^{n\ell_{n,\eta}(\theta)} \pi_0(\dd\theta) \leq \pi_0(K)e^{n[\ell_\eta(\theta_\eta^*)-g(\varepsilon) + R_n]} + \pi_0(K^C) e^{n[\ell_\eta(\theta_\eta^*)-\kappa]}.
    \]
    Dividing by $Z_n(\eta) \geq c_\rho e^{n[\ell_\eta(\theta_\eta^*) -\omega(\rho) - R_n]}$ yields
    \[
        p_{\scriptscriptstyle \mathrm{PP}}^{(\eta)} (\Theta \setminus B(\theta_\eta^*, \varepsilon) \mid D, D_0) \leq \frac{\pi_0(K)}{c_\rho}e^{-n[g(\varepsilon)-\omega(\rho)-2R_n]} + \frac{\pi_0(K^C)}{c_\rho}e^{-n[\kappa-\omega(\rho)-R_n]}.
    \]
    Since $R_n = o_P(1)$, with probability tending to one both quantities in square brackets are bounded below by a positive constant independent of $\eta$.
    Thus
    \[
        \sup_{\eta \in [0,1]} p_{\scriptscriptstyle \mathrm{PP}}^{(\eta)} (\Theta \setminus B(\theta_\eta^*, \varepsilon) \mid D, D_0) \xrightarrow{P_{n,n_0}}0.
    \]
\end{proof}

\begin{lemma}
    Under the conditions of Theorem~\ref{thm:concentration_eta}, there exists a sequence $\xi_n = o_P(1)$ such that, simultaneously for every $\eta \in (0,1]$,
    \[
        \int_\Theta \ell_{n_0}(\theta) p_{\scriptscriptstyle \mathrm{PP}}^{(\eta)}(\dd\theta \mid D, D_0) \leq \bar\ell_0(\theta_\eta^*) + \xi_n,
    \]
    where $\bar\ell_0(\theta) := \E_{\theta_0}[\log p_\theta(D_0^{(1)})]$.
\label{lemma:bound_exp_loglik}
\end{lemma}

\begin{proof}
    By (B2), $\Delta_n := \sup_{\theta \in K} |\ell_{n_0}(\theta) - \bar\ell_0(\theta)| = o_P(1)$.
    Indeed, 
    \[
        r\{ \ell_{n_0}(\theta) - \bar\ell_0(\theta) \} = \{\ell_{n,1}(\theta) - \ell_1(\theta)\} - \{ \ell_{n,0}(\theta) - \ell_0(\theta) \},
    \]
    and both terms on the right-hand side converge to zero uniformly over $K$.

    Let $b := \sup_{\theta \in K} |\bar\ell_0(\theta)| < \infty$.
    For sufficiently small $a > 0$, define
    \[
        q_n(a) := \sup_{\eta \in [0,1]} p_{\scriptscriptstyle \mathrm{PP}}^{(\eta)} (B(\theta_\eta^*, a)^C \mid D, D_0 ).
    \]
    By Lemma~\ref{lemma:unif_conc_pp}, $q_n(a) = o_P(1)$ for every fixed $a > 0$.
    Also define
    \[
        \omega_0(a) := \sup_{\eta \in [0,1]} \sup_{\theta \in B(\theta_\eta^*, a)} |\bar\ell_0(\theta) - \bar\ell_0(\theta_\eta^*)|.
    \]
    For $a$ small enough the balls are contained in $K$, and by uniform continuity of $\bar\ell_0$ on $K$, $\omega_0(a) \to 0$ as $a \to 0$.

    Write $P_{n}^{(\eta)} =p_{\scriptscriptstyle \mathrm{PP}}^{(\eta)}(\cdot\mid D,D_0)$.
    For every $\eta\in(0,1]$,
    \begin{align*}
        &\int_\Theta[\ell_{n_0}(\theta) - \bar\ell_0(\theta_\eta^*)] P_{n}^{(\eta)}(\dd\theta) \\
        &= \int_{B(\theta_\eta^*,a)} [\ell_{n_0}(\theta) - \bar\ell_0(\theta_\eta^*)] P_{n}^{(\eta)}(\dd\theta)\\
        &\quad+ \int_{K\setminus B(\theta_\eta^*,a)} [\ell_{n_0}(\theta) - \bar\ell_0(\theta_\eta^*)] P_{n}^{(\eta)}(\dd\theta) \\
        &\quad+
        \int_{K^c} [\ell_{n_0}(\theta) - \bar\ell_0(\theta_\eta^*)] P_{n}^{(\eta)}(\dd\theta).
    \end{align*}
    The first term is bounded above by $\omega_0(a)+\Delta_n$.
    The second is bounded above by $(2b+\Delta_n)q_n(a)$.
    Finally, by (B4), $\ell_{n_0}(\theta) \leq \hat\ell_{n_0} = O_P(1)$, so the third term is bounded above by $\bigl((\hat\ell_{n_0})_++b\bigr)q_n(a)$.
    Therefore
    
    \[
        \sup_{\eta \in(0,1]}
        \qty[\int_\Theta \ell_{n_0}(\theta)P_{n}^{(\eta)}(\dd\theta) - \bar\ell_0(\theta_\eta^*)] \leq
        \omega_0(a)+\Delta_n + \qty(3b+\Delta_n+(\hat\ell_{n_0})_+)q_n(a).
    \]
    For every fixed $a>0$, all random terms on the right-hand side except $\omega_0(a)$ are $o_P(1)$.
    Since $\omega_0(a)\to0$ as $a\to0$, it follows that
    \[
        \qty[\sup_{\eta\in(0,1]} \qty{\int_\Theta \ell_{n_0}(\theta)P_{n}^{(\eta)}(\dd\theta) - \bar\ell_0(\theta_\eta^*)}]_+ =o_P(1).
    \]
    The result follows by taking this positive part as $\xi_n$.
\end{proof}

\begin{lemma}
    Under the conditions of Theorem~\ref{thm:concentration_eta},
    \[
        \inf_{\eta \in [0,n^{-1}]} \frac{m(D \mid D_0,\eta)} {m(D \mid D_0,0)} \geq e^{B_n}
    \]
    for some $B_n = O_{P_{n,n_0}}(1)$.
    \label{lemma:denom_lower_bound}
\end{lemma}
\begin{proof}
    Recall that $Z_n(\eta) = \int_\Theta e^{n\ell_{n,\eta}(\theta)} \pi_0(\dd\theta)$, so that
    \[
        \frac{m(D\mid D_0,\eta)}{m(D\mid D_0,0)} = \frac{Z_n(\eta)} {Z_n(0)c_0(\eta)}.
    \]
    We bound the two terms on the right-hand side separately.
    Let $p_D(\dd\theta)$ denote the posterior based only on the current data.
    By Lemma~\ref{lemma:unif_conc_pp}, evaluated at $\eta = 0$, for every fixed neighbourhood $U$ of $\theta_1$ with $\overline{U} \subset \operatorname{int}(K)$, $p_D(U) \to 1$ in $P_{n,n_0}$-probability.
    Moreover,
    \[
        \frac{Z_n(\eta)}{Z_n(0)} = \int_\Theta e^{n\eta r\ell_{n_0}(\theta)}  p_{D}(\dd\theta).
    \]
    Then, for every $\eta\in[0,n^{-1}]$,
    \begin{align*}
        \frac{Z_n(\eta)}{Z_n(0)} &\geq \int_U e^{n\eta r\ell_{n_0}(\theta)}  p_{D}(\dd\theta) \\
        &\geq  p_{D}(U) \exp{ n\eta r \inf_{\theta\in U}\ell_{n_0}(\theta)}.
    \end{align*}
    As in the proof of Lemma~\ref{lemma:bound_exp_loglik}, (B2) implies $\sup_{\theta\in K} |\ell_{n_0}(\theta)-\bar\ell_0(\theta)| \xrightarrow{P_{n,n_0}}0$.
    Since $\bar\ell_0$ is continuous on the compact set $\overline U$,
    \[
        Y_n := \left( -\inf_{\theta\in U}\ell_{n_0}(\theta) \right)_+ = O_{P_{n,n_0}}(1).
    \]
    Because $n\eta\leq1$,
    \begin{equation}
        \inf_{\eta\in[0,n^{-1}]} \log\frac{Z_n(\eta)}{Z_n(0)} \geq \log p_{D}(U)-rY_n = O_{P_{n,n_0}}(1). \label{eq:local_Zn_lower}
    \end{equation}
    It remains to obtain a uniform upper bound on $c_0(\eta)$ over $\eta\in[0,n^{-1}]$.
    For $\eta\in[0,1]$, the map $x\mapsto x^\eta$ is concave on $\mathbb R_+$, and since $\pi_0$ is a probability measure, Jensen's inequality gives $c_0(\eta) \leq c_0(1)^\eta$.
    By (B4), $c_0(1) \leq e^{n_0 \hat\ell_{n_0}}$.
    Consequently,
    \begin{equation}
        \sup_{\eta\in[0,n^{-1}]}\log c_0(\eta) \leq \frac{1}{n} (\log{c_0(1)})_+ \leq r(\hat\ell_{n_0})_+ = O_{P_{n,n_0}}(1).
        \label{eq:local_c0_upper}
    \end{equation}
    Finally, combining \eqref{eq:local_Zn_lower} and \eqref{eq:local_c0_upper}, for every $\eta\in[0,n^{-1}]$,
    \[
        \log \frac{m(D\mid D_0,\eta)} {m(D\mid D_0,0)} \geq \log p_{D}(U)-rY_n-r(\hat\ell_{n_0})_+.
    \]
    Thus, setting $B_n := \log p_{D}(U)-rY_n-r(\hat\ell_{n_0})_+$, we have $B_n=O_{P_{n,n_0}}(1)$ and
    \[
        \inf_{\eta\in[0,n^{-1}]} \frac{m(D\mid D_0,\eta)} {m(D\mid D_0,0)} \geq e^{B_n}.
    \]
\end{proof}

\subsection{Proofs of the main results}
\label{app:sec:main-proofs}

\begin{proof}[Proof of Lemma~\ref{lemma:LAN}]
    Write $\dot\ell_\theta(x) := \nabla_\theta \log p_\theta(x)$, $\ddot\ell_\theta(x) := \nabla^2_\theta \log p_\theta(x)$, and
    \begin{equation*}
        \mathcal{I}_i(\theta) := -\E_{\theta_i}\qty[\ddot\ell_\theta(X)], \qquad i = 0,1,
    \end{equation*}
    so that $\mathcal{I}_{i,\eta} = \mathcal{I}_i(\theta_\eta^*)$ and $V_\eta = \mathcal{I}_1(\theta_\eta^*) + \eta r \mathcal{I}_0(\theta_\eta^*)$.
    Let
    \begin{equation*}
        \ell_{n,\eta}(\theta) = \frac{1}{n}\sum_{i=1}^n \log p_\theta(D^{(i)}) + \eta r\frac{1}{n_0}\sum_{j=1}^{n_0} \log p_\theta(D_{0}^{(j)}),
    \end{equation*}
    so that $M_{n,\eta}(\theta) := \log\qty[L(D\mid\theta) L(D_0\mid\theta)^\eta] = n \ell_{n,\eta}(\theta)$, and $\hat\theta_{n,\eta} = \argmax_\theta \ell_{n,\eta}(\theta)$.
    Since $\theta_\eta^* = \argmax_\theta \ell_\eta(\theta)$ with $\ell_\eta(\theta) = \E_{\theta_1}[\log p_\theta(X)] + \eta r\, \E_{\theta_0}[\log p_\theta(X)]$ and $\theta_\eta^* \in \operatorname{int}(\Theta)$, condition (A1) allows differentiation under the expectation, giving the first-order condition
    \begin{equation}
        \E_{\theta_1}\qty[\dot\ell_{\theta_\eta^*}(X)] + \eta r\, \E_{\theta_0}\qty[\dot\ell_{\theta_\eta^*}(X)] = 0, \qquad \text{for every } \eta \in [0,1].
        \label{eq:foc}
    \end{equation}
    
    Since $\mathcal{T} = \{\theta_\eta^* : \eta \in [0,1]\}$ is the continuous image of a compact set, it is compact.
    Since $\mathcal{T} \subset U$ and $U$ is open, $\tau := \operatorname{dist}(\mathcal{T},U^c) > 0$.
    Define
    \begin{equation*}
        K_0 := \{\theta \in \Theta : \operatorname{dist}(\theta,\mathcal{T}) \le \tau/2\}.
    \end{equation*}
    Then $K_0$ is compact and $\mathcal{T} \subset \operatorname{int}(K_0) \subset K_0 \subset U$.
    
    By (A1), for $i=0,1$ the map $\theta \mapsto \ddot\ell_\theta(x)$ is continuous on $U$ for $P_{\theta_i}$-a.e.\ $x$ and dominated there by $F(x)$ with $\E_{\theta_i}[F(X)^2] < \infty$ (hence $\E_{\theta_i}[F(X)] < \infty$).
    By the uniform law of large numbers for continuous, dominated families,
    \begin{equation}
        \sup_{\theta \in K_0} \norm{\frac{1}{n}\sum_{i=1}^n \ddot\ell_\theta(D^{(i)}) + \mathcal{I}_1(\theta)} \xrightarrow{P_{n,n_0}} 0, \qquad
        \sup_{\theta \in K_0} \norm{\frac{1}{n_0}\sum_{j=1}^{n_0} \ddot\ell_\theta(D_0^{(j)}) + \mathcal{I}_0(\theta)} \xrightarrow{P_{n,n_0}} 0,
        \label{eq:ulln}
    \end{equation}
    and moreover $\mathcal{I}_0, \mathcal{I}_1$ are continuous on $K_0$ (by dominated convergence, again using (A1)).
    
    Since $\eta$ enters $\nabla^2 \ell_{n,\eta}(\theta) = \frac{1}{n}\sum_i \ddot\ell_\theta(D^{(i)}) + \eta r\frac{1}{n_0}\sum_j \ddot\ell_\theta(D_{0}^{(j)})$ linearly, with $\eta r \in [0,r]$ bounded, \eqref{eq:ulln} upgrades immediately to joint uniformity in $(\theta,\eta)$:
    \begin{equation}
        \sup_{\eta \in [0,1]} \sup_{\theta \in K_0} \norm{\nabla^2 \ell_{n,\eta}(\theta) + \mathcal{I}_1(\theta) + \eta r \mathcal{I}_0(\theta)} \xrightarrow{P_{n,n_0}} 0.
        \label{eq:ulln-unif}
    \end{equation}
    Write $V(\theta,\eta) := \mathcal{I}_1(\theta) + \eta r \mathcal{I}_0(\theta)$, jointly continuous on $K_0 \times [0,1]$; note $V(\theta_\eta^*,\eta) = V_\eta$.
    
    By (A3), $P_{n,n_0}\qty(\sup_\eta \norm{\hat\theta_{n,\eta} - \theta_\eta^*} < \tau/4) \to 1$, so with probability tending to 1, uniformly in $\eta$, $\hat\theta_{n,\eta} \in U \subset \operatorname{int}(\Theta)$.
    On this event, since $\ell_{n,\eta}$ is a.s. $C^2$ on $U$ by (A1) and $\hat\theta_{n,\eta}$ maximises it,
    \begin{equation}
        \nabla \ell_{n,\eta}(\hat\theta_{n,\eta}) = 0.
        \label{eq:foc-emp}
    \end{equation}
    By Taylor's theorem with Lagrange remainder, for any $\theta$ such that the segment $[\hat\theta_{n,\eta},\theta]$ is contained in $U$ on the same event,
    \begin{equation}
        \ell_{n,\eta}(\theta) - \ell_{n,\eta}(\hat\theta_{n,\eta}) = \frac{1}{2}(\theta - \hat\theta_{n,\eta})^\top \nabla^2 \ell_{n,\eta}\qty(\bar\theta_{n,\eta}(\theta)) (\theta - \hat\theta_{n,\eta}),
        \label{eq:taylor-crit}
    \end{equation}
    for some $\bar\theta_{n,\eta}(\theta)$ on the segment $[\hat\theta_{n,\eta}, \theta]$, using \eqref{eq:foc-emp}.

    Fix $\theta = \theta_\eta^* + h/\sqrt{n}$ with $h \in \mathcal{H}$ compact, or $\theta = \theta_\eta^*$. In either case $\norm{\theta - \theta_\eta^*} \le \sup_{h \in \mathcal{H}}\norm{h}/\sqrt{n}$, which tends to $0$ deterministically.
    Hence, for all sufficiently large $n$, on the event $\sup_\eta \norm{\hat\theta_{n,\eta} - \theta_\eta^*} < \tau/4$, both $\hat\theta_{n,\eta}$ and $\theta$ belong to $B(\theta_\eta^*,\tau/4)$, so the whole segment $[\hat\theta_{n,\eta},\theta]$ is contained in $B(\theta_\eta^*,\tau/4) \subset K_0 \subset U$.
    Combined with (A3),
    \begin{equation*}
        \sup_\eta \norm{\bar\theta_{n,\eta}(\theta) - \theta_\eta^*} \le \sup_\eta \norm{\hat\theta_{n,\eta} - \theta_\eta^*} + \norm{\theta - \theta_\eta^*} \xrightarrow{P_{n,n_0}} 0,
    \end{equation*}
    uniformly in $(\eta, h)$.
    Using
    \begin{equation*}
        \norm{\nabla^2 \ell_{n,\eta}(\bar\theta_{n,\eta}(\theta)) + V_\eta} \le \sup_{\theta' \in K_0} \norm{\nabla^2 \ell_{n,\eta}(\theta') + V(\theta',\eta)} + \norm{V(\bar\theta_{n,\eta}(\theta),\eta) - V(\theta_\eta^*,\eta)},
    \end{equation*}
    the first term converges in probability to zero uniformly in $\eta$ by \eqref{eq:ulln-unif}, and the second also converges to zero uniformly in $\eta$ by joint continuity of $V(\cdot,\cdot)$ on $K_0 \times [0,1]$ and the uniform consistency above.
    Hence
    \begin{equation}
        \sup_{\eta \in [0,1]} \sup_{h \in \mathcal{H}} \norm{\nabla^2 \ell_{n,\eta}\qty(\bar\theta_{n,\eta}(\theta_\eta^* + h/\sqrt{n})) + V_\eta} \xrightarrow{P_{n,n_0}} 0, \qquad
        \sup_{\eta \in [0,1]} \norm{\nabla^2 \ell_{n,\eta}(\bar\theta_{n,\eta}(\theta_\eta^*)) + V_\eta} \xrightarrow{P_{n,n_0}} 0.
        \label{eq:hess-consist}
    \end{equation}
    
    Since $\nabla \ell_{n,\eta}(\hat\theta_{n,\eta}) = 0$ and $\theta \mapsto \nabla \ell_{n,\eta}(\theta)$ is $C^1$ on $U$, the fundamental theorem of calculus gives
    \begin{equation*}
        0 = \nabla \ell_{n,\eta}(\theta_\eta^*) + \bar H_{n,\eta} \qty(\hat\theta_{n,\eta} - \theta_\eta^*),
    \end{equation*}
    where
    \begin{equation*}
        \bar H_{n,\eta} := \int_0^1 \nabla^2 \ell_{n,\eta}\qty(\theta_\eta^* + t(\hat\theta_{n,\eta} - \theta_\eta^*))\,\dd t.
    \end{equation*}
    By (A3), uniformly in $\eta$, every point on the segment between $\theta_\eta^*$ and $\hat\theta_{n,\eta}$ converges in probability to $\theta_\eta^*$.
    Using \eqref{eq:ulln-unif} and the joint continuity of $V(\cdot,\cdot)$ on $K_0 \times [0,1]$,
    \begin{equation*}
        \sup_{\eta \in [0,1]} \norm{\bar H_{n,\eta} + V_\eta} \xrightarrow{P_{n,n_0}} 0.
    \end{equation*}
    Define
    \begin{equation*}
        W_{n,\eta} := \sqrt{n}\, \nabla \ell_{n,\eta}(\theta_\eta^*).
    \end{equation*}
    Using the identity \eqref{eq:foc},
    \begin{equation*}
        W_{n,\eta} = \underbrace{\frac{1}{\sqrt{n}} \sum_{i=1}^n \qty[\dot\ell_{\theta_\eta^*}(D^{(i)}) - \E_{\theta_1}\dot\ell_{\theta_\eta^*}(X)]}_{A_{n,\eta}} + \eta \sqrt{r}\, \underbrace{\frac{1}{\sqrt{n_0}} \sum_{j=1}^{n_0} \qty[\dot\ell_{\theta_\eta^*}(D_{0}^{(j)}) - \E_{\theta_0}\dot\ell_{\theta_\eta^*}(X)]}_{B_{n,\eta}}.
    \end{equation*}
    If $\theta \in \mathcal{T}$ and $\norm{\theta - \theta'} < \tau$, the segment $[\theta,\theta']$ is contained in $B(\theta, \tau) \subset U$, and by (A1) the mean value inequality gives
    \begin{equation*}
        \norm{\dot\ell_\theta(x) - \dot\ell_{\theta'}(x)} \le F(x)\norm{\theta-\theta'}.
    \end{equation*}
    By compactness, $\mathcal{T}$ is covered by finitely many balls $B(t_1, \tau/2), \dots, B(t_N, \tau/2)$ with $t_k \in \mathcal{T}$.
    Any two points of $\mathcal{T}_k := \mathcal{T} \cap B(t_k, \tau/2)$ are at distance less than $\tau$, so on each $\mathcal{T}_k$ the map $\theta \mapsto \dot\ell_\theta$ is Lipschitz with $L^2(P_{\theta_i})$ envelope $F$, and each class $\{\dot\ell_\theta : \theta \in \mathcal{T}_k\}$ is $P_{\theta_i}$-Donsker.
    Since a finite union of Donsker classes is Donsker, for $i=0,1$ the class $\{\dot\ell_{\theta_\eta^*} : \eta \in [0,1]\} \subset \bigcup_{k=1}^N \{\dot\ell_\theta : \theta \in \mathcal{T}_k\}$ is $P_{\theta_i}$-Donsker.
    Hence $\{A_{n,\eta}\}_\eta$ and $\{B_{n,\eta}\}_\eta$ are asymptotically tight empirical-process terms, and
    \begin{equation*}
        \sup_\eta \norm{A_{n,\eta}} = O_{P_{n,n_0}}(1), \qquad \sup_\eta \norm{B_{n,\eta}} = O_{P_{n,n_0}}(1).
    \end{equation*}
    Since $\eta \in [0,1]$,
    \begin{equation*}
        \sup_{\eta \in [0,1]} \norm{W_{n,\eta}} \le \sup_\eta \norm{A_{n,\eta}} + \sqrt{r} \sup_\eta \norm{B_{n,\eta}} = O_{P_{n,n_0}}(1).
    \end{equation*}
    By (A2), $\inf_\eta \lambda_{\min}(V_\eta) \ge c > 0$.
    Together with $\sup_\eta \norm{\bar H_{n,\eta} + V_\eta} \xrightarrow{P_{n,n_0}} 0$, this implies that $\bar H_{n,\eta}$ is invertible with probability tending to 1, uniformly in $\eta$, and
    \begin{equation*}
        \sup_{\eta \in [0,1]} \norm{-\bar H_{n,\eta}^{-1} - V_\eta^{-1}} \xrightarrow{P_{n,n_0}} 0.
    \end{equation*}
    Therefore, uniformly in $\eta$,
    \begin{equation}
        \Delta_{n,\eta} = \sqrt{n}(\hat\theta_{n,\eta} - \theta_\eta^*) = -\bar H_{n,\eta}^{-1} W_{n,\eta} = V_\eta^{-1} W_{n,\eta} + o_{P_{n,n_0}}(1).
        \label{eq:delta-repr}
    \end{equation}
    Because $\sup_\eta \norm{V_\eta^{-1}} \le 1/c < \infty$ by (A2), \eqref{eq:delta-repr} gives
    \begin{equation}
        \sup_{\eta \in [0,1]} \norm{\Delta_{n,\eta}} = O_{P_{n,n_0}}(1),
        \label{eq:delta-tight}
    \end{equation}
    as required by the LAN condition.
    
    Apply \eqref{eq:taylor-crit} at $\theta = \theta_\eta^* + h/\sqrt{n}$ and at $\theta = \theta_\eta^*$, and subtract:
    \begin{align*}
        &\ell_{n,\eta}(\theta_\eta^* + h/\sqrt{n}) - \ell_{n,\eta}(\theta_\eta^*)\\
        &\quad= \frac{1}{2}(\theta_\eta^* + h/\sqrt{n} - \hat\theta_{n,\eta})^\top G_1 (\theta_\eta^* + h/\sqrt{n} - \hat\theta_{n,\eta})
        - \frac{1}{2}(\theta_\eta^* - \hat\theta_{n,\eta})^\top G_2 (\theta_\eta^* - \hat\theta_{n,\eta}),
    \end{align*}
    where $G_1 := \nabla^2 \ell_{n,\eta}\qty(\bar\theta_{n,\eta}(\theta_\eta^* + h/\sqrt{n}))$ and $G_2 := \nabla^2 \ell_{n,\eta}(\bar\theta_{n,\eta}(\theta_\eta^*))$.
    Writing $\theta_\eta^* - \hat\theta_{n,\eta} = -\Delta_{n,\eta}/\sqrt{n}$ and $\theta_\eta^* + h/\sqrt{n} - \hat\theta_{n,\eta} = (h - \Delta_{n,\eta})/\sqrt{n}$, and multiplying by $n$,
    \begin{equation}
        M_{n,\eta}(\theta_\eta^* + h/\sqrt{n}) - M_{n,\eta}(\theta_\eta^*)
        = \frac{1}{2}(h - \Delta_{n,\eta})^\top G_1 (h - \Delta_{n,\eta}) - \frac{1}{2}\Delta_{n,\eta}^\top G_2 \Delta_{n,\eta}.
        \label{eq:z-diff}
    \end{equation}
    By \eqref{eq:hess-consist}, $G_1 = -V_\eta + R_{1,n,\eta}$ and $G_2 = -V_\eta + R_{2,n,\eta}$ with $\sup_{\eta,h} \norm{R_{1,n,\eta}} \xrightarrow{P_{n,n_0}} 0$ and $\sup_\eta \norm{R_{2,n,\eta}} \xrightarrow{P_{n,n_0}} 0$. Substituting into \eqref{eq:z-diff} and expanding
    \begin{equation*}
        -\frac{1}{2}(h-\Delta_{n,\eta})^\top V_\eta (h - \Delta_{n,\eta}) = -\frac{1}{2} h^\top V_\eta h + h^\top V_\eta \Delta_{n,\eta} - \frac{1}{2}\Delta_{n,\eta}^\top V_\eta \Delta_{n,\eta},
    \end{equation*}
    the $\Delta_{n,\eta}^\top V_\eta \Delta_{n,\eta}$ terms cancel, yielding
    \begin{equation}
        M_{n,\eta}(\theta_\eta^* + h/\sqrt{n}) - M_{n,\eta}(\theta_\eta^*)
        = h^\top V_\eta \Delta_{n,\eta} - \frac{1}{2} h^\top V_\eta h
        + \frac{1}{2}(h - \Delta_{n,\eta})^\top R_{1,n,\eta} (h - \Delta_{n,\eta}) - \frac{1}{2}\Delta_{n,\eta}^\top R_{2,n,\eta} \Delta_{n,\eta}.
        \label{eq:lan-almost}
    \end{equation}
    
    It remains to show the two remainder terms in \eqref{eq:lan-almost} vanish uniformly over $\eta \in [0,1]$, $h \in \mathcal{H}$, in probability.
    Since $\mathcal{H}$ is compact and, by \eqref{eq:delta-tight}, $\sup_\eta \norm{\Delta_{n,\eta}} = O_{P_{n,n_0}}(1)$, the quantities $\sup_{\eta,h} \norm{h - \Delta_{n,\eta}}^2$ and $\sup_\eta \norm{\Delta_{n,\eta}}^2$ are $O_P(1)$.
    Hence
    \begin{equation*}
        \sup_{\eta \in [0,1]} \sup_{h \in \mathcal{H}} \abs{\frac{1}{2}(h - \Delta_{n,\eta})^\top R_{1,n,\eta} (h - \Delta_{n,\eta})}
        \le \frac{1}{2} \qty(\sup_{\eta,h} \norm{h - \Delta_{n,\eta}}^2) \qty(\sup_{\eta,h} \norm{R_{1,n,\eta}}) = o_{P_{n,n_0}}(1),
    \end{equation*}
    and similarly $\sup_\eta \abs{\frac{1}{2}\Delta_{n,\eta}^\top R_{2,n,\eta} \Delta_{n,\eta}} = o_{P_{n,n_0}}(1)$, by Slutsky's theorem applied uniformly over the compact index set.
    
    Substituting back into \eqref{eq:lan-almost},
    \begin{equation*}
        \sup_{\eta \in [0,1]} \sup_{h \in \mathcal{H}} \left|\
        \log \frac{L(D \mid \theta_\eta^* + h/\sqrt{n}) L(D_0 \mid \theta_\eta^* + h/\sqrt{n})^\eta}{L(D \mid \theta_\eta^*) L(D_0 \mid \theta_\eta^*)^\eta}
        - h^\top V_{\eta} \Delta_{n,\eta} + \frac{1}{2} h^\top V_{\eta} h
        \ \right| \xrightarrow{P_{n,n_0}} 0,
    \end{equation*}
    which is exactly \eqref{eq:LAN} with $\Delta_{n,\eta} = \sqrt{n}(\hat\theta_{n,\eta} - \theta_\eta^*)$ and $V_\eta = \mathcal{I}_{1,\eta} + \eta r \mathcal{I}_{0,\eta}$; moreover $\sup_\eta \norm{\Delta_{n,\eta}}$ is bounded in probability by \eqref{eq:delta-tight}, and $V_\eta$ is nonsingular by (A2). This completes the proof.
\end{proof}

\begin{lemma}
    Under the conditions of Lemma~\ref{lemma:LAN}, there exist $\eta_0 \in (0,1]$ and random variables $C_n = O_{P_{n,n_0}}(1)$ such that, with $P_{n,n_0}$-probability tending to one, $\|\hat\theta_{n,\eta} - \hat\theta_{n,0}\| \leq C_n\eta$ for every $\eta \in [0,\eta_0]$.
    In particular, for every $M > 0$, $\sup_{\eta \in [0,M/n]} \sqrt{n} \|\hat\theta_{n,\eta} - \hat\theta_{n,0}\| = O_{P_{n,n_0}}(n^{-1/2})$.
    \label{lemma:perturbed-theta}
\end{lemma}
\begin{proof}
    Let $\tau = \operatorname{dist}(\mathcal{T}, U^C)$, $K_0 = \{\theta \in \Theta : \operatorname{dist}(\theta, \mathcal{T}) \leq \tau/2\}$ and $V(\theta, \eta)$ be as in the proof of Lemma~\ref{lemma:LAN}.
    By uniform continuity of $V(\theta, \eta)$ on $K_0 \times [0,1]$, there exist $\varepsilon_1 \in (0,\tau/2]$ and $\eta_0 \in (0,1]$ such that $\|V(\theta, \eta) - V_0\| \leq c/4$ whenever $\|\theta-\theta_0^*\| \leq \varepsilon_1$ and $\eta \leq \eta_0$.
    By continuity of $\eta \mapsto \theta_\eta^*$, we can choose $\varepsilon_1$ and $\eta_0$ such that $\|\theta_\eta^* - \theta_0^*\| \leq \varepsilon_1/2$ whenever $\eta \leq \eta_0$.
    Let $B = \bar B(\theta_0^*, \varepsilon_1) \subset K_0$ and define the events
    \[
    E_n' = \qty{ \sup_{\eta \in [0,1]}\sup_{\theta \in K_0} \| \nabla^2 \ell_{n,\eta}(\theta) + V(\theta,\eta) \| \leq \frac{c}{4} } \cap \qty{ \sup_{\eta \in [0,1]} \| \hat\theta_{n,\eta} - \theta_\eta^*\| \leq \frac{\varepsilon_1}{2} }.
    \]
    By \eqref{eq:ulln-unif} and (A3), we have $P_{n,n_0}(E_n') \to 1$.
    On $E_n'$, for every $\eta \in [0,\eta_0]$, both $\hat\theta_{n,\eta}$ and $\hat\theta_{n,0}$ lie in $B$, and $\nabla^2 \ell_{n,\eta} (\theta) \preceq -(c/2)I_d$ for every $\theta \in B$,  since $\lambda_{\min}(V_0) \geq c$ by (A2).

    Recall that $\ell_{n,\eta} = \ell_{n,0} + \eta r\ell_{n_0}(\theta)$, where $\ell_{n_0}(\theta) = n_0^{-1} \sum_{j=1}^{n_0} \log p_\theta(D_0^{(j)})$.
    On $E_n'$, the fundamental theorem of calculus along the segment $[\hat\theta_{n,0}, \hat\theta_{n,\eta}] \subset B$ gives
    \[
    0 = \nabla \ell_{n,\eta}(\hat\theta_{n,\eta}) = \nabla \ell_{n,\eta}(\hat\theta_{n,0}) + \tilde H_{n,\eta}(\hat\theta_{n,\eta} - \hat\theta_{n,0}) = \eta r \nabla \ell_{n_0}(\hat\theta_{n,0}) + \tilde H_{n,\eta}(\hat\theta_{n,\eta} - \hat\theta_{n,0}),
    \]
    where $\tilde H_{n,\eta} = \int_0^1 \nabla^2 \ell_{n,\eta} (\hat\theta_{n,0} + t(\hat\theta_{n,\eta} - \hat\theta_{n,0})) \dd t$ is symmetric and satisfies $\tilde H_{n,\eta} \preceq -(c/2) I_d$.
    Therefore $\tilde H_{n,\eta}$ is invertible with $\|\tilde H_{n,\eta}^{-1}\| \leq 2/c$, so $\hat\theta_{n,\eta} - \hat\theta_{n,0} = -\eta r \tilde H_{n,\eta}^{-1} \nabla \ell_{n_0}(\hat\theta_{n,0}) $ and
    \[
    \| \hat\theta_{n,\eta} - \hat\theta_{n,0}\| \leq \frac{2r}{c} \eta \|\nabla \ell_{n_0}(\hat\theta_{n,0})\|.
    \]
    
    Since $\hat\theta_{n,0} \in U$, condition (A1) gives $\|\nabla \ell_{n_0}(\hat\theta_{n,0})\| \leq \bar F_{n_0} := n_0^{-1} \sum_{j=1}^{n_0} F(D_0^{(j)})$, and $\bar F_{n_0} \to \E_{\theta_0} [F(X)] < \infty$ almost surely.
    Setting $C_n := 2r \bar F_{n_0}/c$ proves the first claim.
    For the second, $M/n \leq \eta_0$ for all large $n$, so $\sup_{\eta \in [0,M/n]} \sqrt{n} \| \hat\theta_{n,\eta} - \hat\theta_{n,0} \| \leq C_n M n^{-1/2}$ with probability tending to one.
\end{proof}

\begin{lemma}
    Suppose that the conditions of Lemma~\ref{lemma:LAN} hold, that $\pi_0$ is a continuous and positive density, that $(\theta, \eta) \mapsto \ell_\eta(\theta)$ is jointly continuous, and that (B1)--(B3) hold for some compact $K \subset \Theta$ and $\kappa > 0$.
    Then the power posterior concentrates at rate $\sqrt{n}$ uniformly in $\eta$.
    \label{lemma:unif-conc-rate}
\end{lemma}
\begin{proof}
    Since $V$ is jointly continuous on the compact set $K_0 \times [0,1]$, it is uniformly continuous and bounded there.
    Let $\bar C := \sup_{K_0 \times [0,1]} \|V(\theta, \eta)\| < \infty$, where $V(\theta, \eta)$ is as in the proof of Lemma~\ref{lemma:LAN}.
    Choose $\varepsilon_1 \in (0,\tau/2]$ such that $\| V(\theta, \eta) - V_\eta \| \leq c/4$ whenever $\eta \in [0,1]$ and $\|\theta - \theta_\eta^*\| \leq \varepsilon_1$, and write $B_\eta = \bar B(\theta_\eta^*, \varepsilon_1) \subset K_0$.

    By (A2), $V(\theta, \eta) \succeq (3c/4) I_d$ for every $\eta \in [0,1]$ and $\theta \in B_\eta$.
    The set $\mathcal{T}_{\varepsilon_1} := \bigcup_\eta B_\eta = \{\theta \in \Theta : \operatorname{dist}(\theta, \mathcal{T}) \leq \varepsilon_1\}$ is compact, so $\pi_- := \inf_{\mathcal{T}_{\varepsilon_1}} \pi_0 > 0$ and $\pi_+ = \sup_{\mathcal{T}_{\varepsilon_1}} \pi_0 < \infty.$ 

    Define the events
    \[
    E_n = \qty{ \sup_{\eta \in [0,1]}\sup_{\theta \in K_0} \| \nabla^2 \ell_{n,\eta}(\theta) + V(\theta,\eta) \| \leq \frac{c}{4} } \cap \qty{ \sup_{\eta \in [0,1]} \| \hat\theta_{n,\eta} - \theta_\eta^*\| \leq \frac{\varepsilon_1}{2} }.
    \]
    By \eqref{eq:ulln-unif} and (A3), we have $P_{n,n_0}(E_n) \to 1$.
    On $E_n$, for every $\eta$ and every $\theta' \in B_\eta$, $-CI_d \preceq \nabla^2 \ell_{n,\eta} (\theta') \preceq -(c/2)I_d$, with $C := \bar C + c/4$.
    Moreover, $\hat\theta_{n,\eta}$ lies in the interior of the convex set $B_\eta$, so $\nabla \ell_{n,\eta}(\hat\theta_{n,\eta}) = 0$ by \eqref{eq:foc-emp} and \eqref{eq:taylor-crit} yields
    \begin{equation}
    -\frac{C}{2}\| \theta - \hat\theta_{n,\eta} \|^2 \leq \ell_{n,\eta}(\theta) - \ell_{n,\eta}(\hat\theta_{n,\eta}) \leq -\frac{c}{4}\|\theta - \hat\theta_{n,\eta}\|^2
    \label{eq:local-curv-bounds}    
    \end{equation}
    
    for every $\eta \in [0,1]$ and $\theta \in B_\eta$.

    Fix $M_n \to \infty$ and let $A_{n,\eta} := \{ \theta \in \Theta  :\sqrt{n} \|\theta - \theta_\eta^*\| > M_n \}$.
    Then
    \[
    p_{\scriptscriptstyle \mathrm{PP}}^{(\eta)}(A_{n,\eta} \mid D, D_0) \leq p_{\scriptscriptstyle \mathrm{PP}}^{(\eta)}(\Theta \setminus B_\eta \mid D, D_0 ) + p_{\scriptscriptstyle \mathrm{PP}}^{(\eta)}(A_{n,\eta} \cap B_\eta \mid D, D_0).
    \]
    The supremum over $\eta$ of the first term is $o_{P_{n,n_0}}(1)$ by Lemma~\ref{lemma:unif_conc_pp}.
    For the second, write $w_{n,\eta} := \exp\{ n[\ell_{n,\eta}(\theta) - \ell_{n,\eta}(\hat\theta_{n,\eta})] \}$, so that
    \[
    p_{\scriptscriptstyle \mathrm{PP}}^{(\eta)}(A_{n,\eta} \cap B_\eta \mid D, D_0) = \frac{\int_{A_{n,\eta} \cap B_\eta} w_{n,\eta} \pi_0(\theta) \dd \theta}{\int_\Theta w_{n,\eta} \pi_0(\theta) \dd \theta}.
    \]
    Let $u_n := \sup_{\eta} \|\Delta_{n,\eta}\| = \sup_\eta \sqrt{n} \|\hat\theta_{n,\eta} - \theta_\eta^*\|$, which is $O_{P_{n,n_0}}(1)$ by \eqref{eq:delta-tight}.
    On $\{u_n \leq M_n/2\}$, every $\theta \in A_{n,\eta}$ satisfies $\sqrt{n}\|\theta -\hat\theta_{n,\eta}\| \geq \sqrt{n}\|\theta - \theta_\eta^*\| - u_n \geq \sqrt{n}\|\theta-\theta_\eta^*\|/2$.
    Hence, on $E_n \cap \{u_n \leq M_n/2\}$, the upper bound in \eqref{eq:local-curv-bounds} and the change of variables $h = \sqrt{n}(\theta - \theta_\eta^*)$ give, for every $\eta$,
    \[
        \int_{A_{n,\eta} \cap B_\eta} w_{n,\eta}(\theta) \pi_0(\theta) \dd \theta \leq \pi_+ n^{-d/2} \int_{\|h\| > M_n} e^{-c\|h\|^2/16}\dd h =: \pi_+ n^{-d/2} t(M_n),
    \]
    where $t(M) \to 0$ as $M \to \infty$.
    For the denominator, if $n \geq 4/\varepsilon_1^2$, then on $E_n$ the ball $B(\hat\theta_{n,\eta}, n^{-1/2})$ is contained in $B_\eta$, and the lower bound in \eqref{eq:local-curv-bounds} gives $w_{n,\eta} \geq e^{-C/2}$ on it.
    Therefore
    \[
    \int_\Theta w_{n,\eta}(\theta)\pi_0(\theta)\dd\theta \geq \pi_- e^{-C/2} v_d n^{-d/2},
    \]
    where $v_d$ is the volume of the unit ball in $\R^d$.
    Combining the two bounds, on $E_n \cap \{u_n \leq M_n/2\}$,
    \[
    \sup_{\eta \in [0,1]} p_{\scriptscriptstyle \mathrm{PP}}^{(\eta)}(A_{n,\eta} \cap B_\eta \mid D, D_0) \leq \frac{\pi_+ e^{C/2}}{\pi_- v_d} t(M_n) \to 0.
    \]
    Since $P_{n,n_0}(E_n \cap \{u_n \leq M_n/2\}) \to 1$, the result follows.
\end{proof}

\begin{proof}[Proof of Theorem~\ref{thm:BvM}]
    The proof closely follows that of Theorem~1 in \citet{Medina2022} and of Theorem~2.1 in \citet{Kleijn2012}.

    By invariance of the total variation distance under centring and rescaling, it suffices to show that
    \begin{equation}
        \sup_{\eta \in [0,1]} d_{\mathrm{TV}} \qty(p_{\mathrm{LAN}}^{(\eta)}(\cdot \mid D,D_0), \phi_{n,\eta}(\cdot)) \xrightarrow{P_{n,n_0}} 0,
        \label{eq:bvm-rescaled}
    \end{equation}
    where $p_{\mathrm{LAN}}^{(\eta)}$ is the density of $\sqrt{n}(\theta-\theta_\eta^*)$ under the power posterior,
    \begin{equation*}
        p_{\mathrm{LAN}}^{(\eta)}(h \mid D,D_0) = n^{-d/2} p_{\scriptscriptstyle \mathrm{PP}}^{(\eta)}(\theta_\eta^* + h/\sqrt{n} \mid D,D_0),
    \end{equation*}
    and
    \begin{equation*}
        \phi_{n,\eta}(h) = \phi(h \mid \Delta_{n,\eta},V_\eta^{-1}).
    \end{equation*}
    Indeed, under the latter distribution, $\theta_\eta^* + h/\sqrt{n}$ has distribution
    $\operatorname{Normal}(\hat\theta_{n,\eta},V_\eta^{-1}/n)$.

    Since the map $\eta \mapsto \theta_\eta^*$ is continuous, $\mathcal{T} := \{\theta_\eta^*:\eta \in [0,1]\}$ is compact.
    By assumption, $\mathcal{T} \subset \operatorname{int}(\Theta)$ and $\pi_0$ is continuous and positive on a neighbourhood of $\mathcal{T}$.
    Hence there exists $\delta>0$ such that
    \begin{equation*}
        \mathcal{T}_\delta := \{\theta : \operatorname{dist}(\theta,\mathcal{T}) \leq \delta\}
    \end{equation*}
    is a compact subset of $\operatorname{int}(\Theta)$ and $\pi_0$ is continuous and positive on $\mathcal{T}_\delta$.
    In particular,
    \begin{equation*}
        \inf_{\theta \in \mathcal{T}_\delta} \pi_0(\theta)>0,
    \end{equation*}
    and $\pi_0$ is uniformly continuous on $\mathcal{T}_\delta$.

    For $h$ such that $\theta_\eta^*+h/\sqrt{n}\in\Theta$, define
    \begin{equation}
        s_{n,\eta}(h)
        =
        \frac{p_{\theta_\eta^*+h/\sqrt{n}}}{p_{\theta_\eta^*}}(D)
        \qty[
        \frac{p_{\theta_\eta^*+h/\sqrt{n}}}{p_{\theta_\eta^*}}(D_0)
        ]^\eta
    \end{equation}
    and
    \begin{equation*}
        \pi_{n,\eta}(h) = \pi_0(\theta_\eta^*+h/\sqrt{n}).
    \end{equation*}
    Then
    \begin{equation*}
        p_{\mathrm{LAN}}^{(\eta)}(h \mid D,D_0) \propto s_{n,\eta}(h)\pi_{n,\eta}(h).
    \end{equation*}

    For every fixed $a>0$, the uniform LAN assumption gives
    \begin{equation}
        R_n(a)
        :=
        \sup_{\eta \in [0,1]}
        \sup_{h \in \overline{B(0,a)}}
        \abs{
        \log s_{n,\eta}(h)
        -
        h^\top V_\eta\Delta_{n,\eta}
        +
        \frac{1}{2}h^\top V_\eta h
        }
        \xrightarrow{P_{n,n_0}}0.
        \label{eq:bvm-lan-rem}
    \end{equation}
    By a diagonal argument, there exists a deterministic sequence $M_n\to\infty$, which may be chosen such that $M_n/\sqrt{n}\to0$, for which
    \begin{equation}
        R_n(M_n) \xrightarrow{P_{n,n_0}}0.
        \label{eq:bvm-lan-rem-growing}
    \end{equation}
    Moreover, since $\pi_0$ is uniformly continuous and bounded away from zero on $\mathcal{T}_\delta$, the sequence $M_n$ may be chosen sufficiently slowly that
    \begin{equation}
        \sup_{\eta \in [0,1]}
        \sup_{g,h \in \overline{B(0,M_n)}}
        \abs{
        \log \frac{\pi_{n,\eta}(g)}{\pi_{n,\eta}(h)}
        }
        \longrightarrow 0.
        \label{eq:bvm-prior-ratio}
    \end{equation}

    For $\eta \in [0,1]$ and $g,h \in \overline{B(0,M_n)}$, define
    \begin{equation}
        f_{n,\eta}(g,h)
        =
        \qty{
        1
        -
        \frac{\phi_{n,\eta}(h)}
        {p_{\mathrm{LAN}}^{(\eta)}(h\mid D,D_0)}
        \frac{p_{\mathrm{LAN}}^{(\eta)}(g\mid D,D_0)}
        {\phi_{n,\eta}(g)}
        }^+.
        \label{eq:bvm-f}
    \end{equation}
    Since $M_n/\sqrt{n}\to0$, for all sufficiently large $n$, uniformly in $\eta$, $\theta_\eta^*+h/\sqrt{n}\in\mathcal{T}_\delta$ for every $h\in\overline{B(0,M_n)}$, so $f_{n,\eta}$ is well-defined.

    Define
    \begin{equation}
        b_{n,\eta}(g,h)
        =
        \frac{\phi_{n,\eta}(h)s_{n,\eta}(g)\pi_{n,\eta}(g)}
        {\phi_{n,\eta}(g)s_{n,\eta}(h)\pi_{n,\eta}(h)}.
        \label{eq:bvm-b}
    \end{equation}
    Since $p_{\mathrm{LAN}}^{(\eta)}(h \mid D,D_0) \propto s_{n,\eta}(h)\pi_{n,\eta}(h)$,
    \begin{equation*}
        f_{n,\eta}(g,h)=1-\min\{b_{n,\eta}(g,h),1\}.
    \end{equation*}

    Write
    \begin{equation*}
        \rho_{n,\eta}(h)
        =
        \log s_{n,\eta}(h)
        -
        h^\top V_\eta\Delta_{n,\eta}
        +
        \frac{1}{2}h^\top V_\eta h.
    \end{equation*}
    Since
    \begin{equation*}
        \log \frac{\phi_{n,\eta}(h)}{\phi_{n,\eta}(g)}
        =
        -\frac{1}{2}(h-\Delta_{n,\eta})^\top V_\eta(h-\Delta_{n,\eta})
        +
        \frac{1}{2}(g-\Delta_{n,\eta})^\top V_\eta(g-\Delta_{n,\eta}),
    \end{equation*}
    substituting the LAN expansion into \eqref{eq:bvm-b} gives
    \begin{align*}
        \log b_{n,\eta}(g,h)
        =\;&
        -\frac{1}{2}(h-\Delta_{n,\eta})^\top V_\eta(h-\Delta_{n,\eta})
        +
        \frac{1}{2}(g-\Delta_{n,\eta})^\top V_\eta(g-\Delta_{n,\eta}) \\
        &+
        (g-h)^\top V_\eta\Delta_{n,\eta}
        -
        \frac{1}{2}g^\top V_\eta g
        +
        \frac{1}{2}h^\top V_\eta h \\
        &+
        \rho_{n,\eta}(g)-\rho_{n,\eta}(h)
        +
        \log\frac{\pi_{n,\eta}(g)}{\pi_{n,\eta}(h)} \\
        =\;&
        \rho_{n,\eta}(g)-\rho_{n,\eta}(h)
        +
        \log\frac{\pi_{n,\eta}(g)}{\pi_{n,\eta}(h)}.
    \end{align*}
    Therefore, by \eqref{eq:bvm-lan-rem-growing} and \eqref{eq:bvm-prior-ratio},
    \begin{equation}
        \sup_{\eta \in [0,1]}
        \sup_{g,h \in \overline{B(0,M_n)}}
        \abs{\log b_{n,\eta}(g,h)}
        \xrightarrow{P_{n,n_0}}0.
        \label{eq:bvm-bound1}
    \end{equation}

    Since $f_{n,\eta}(g,h)=1-\min\{b_{n,\eta}(g,h),1\}$ and
    \begin{equation*}
        |\log b_{n,\eta}(g,h)|
        \geq
        |\log(\min\{1,b_{n,\eta}(g,h)\})|
        =
        |\log(1-f_{n,\eta}(g,h))|
        \geq
        f_{n,\eta}(g,h),
    \end{equation*}
    it follows from \eqref{eq:bvm-bound1} that
    \begin{equation}
        \sup_{\eta \in [0,1]}
        \sup_{g,h \in \overline{B(0,M_n)}}
        f_{n,\eta}(g,h)
        \xrightarrow{P_{n,n_0}}0.
        \label{eq:bvm-bound2}
    \end{equation}

    By Lemma~4 in \citet{Medina2022}, for every $\eta \in [0,1]$,
    \begin{align}
        d_{\mathrm{TV}}(p_{\mathrm{LAN}}^{(\eta)}(\cdot \mid D,D_0),\phi_{n,\eta}(\cdot))
        \leq\;&
        \sup_{g,h \in \overline{B(0,M_n)}} f_{n,\eta}(g,h)
        +
        \int_{\norm{h}>M_n}p_{\mathrm{LAN}}^{(\eta)}(h\mid D,D_0)\dd h \nonumber\\
        &+
        \int_{\norm{h}>M_n}\phi_{n,\eta}(h)\dd h.
        \label{eq:bvm-tv-bound}
    \end{align}

    Since $\norm{h} = \sqrt{n}\norm{\theta-\theta_\eta^*}$, the uniform $\sqrt{n}$-concentration assumption of Theorem~\ref{thm:BvM}, applied to the deterministic sequence $M_n \to \infty$, gives
    \begin{equation}
        \sup_{\eta \in [0,1]}
        \int_{\norm{h}>M_n}
        p_{\mathrm{LAN}}^{(\eta)}(h\mid D,D_0)\dd h
        \xrightarrow{P_{n,n_0}}0.
        \label{eq:bvm-posterior-tail}
    \end{equation}

    It remains to control the Gaussian tails uniformly in $\eta$.
    By assumption, for some $c > 0$, $cI_d \preceq V_\eta$ for every $\eta \in [0,1]$.
    Moreover, the LAN assumption gives
    \begin{equation*}
        \sup_{\eta\in[0,1]}\norm{\Delta_{n,\eta}}=O_{P_{n,n_0}}(1).
    \end{equation*}
    Let $Z\sim\operatorname{Normal}(0,I_d)$.
    For every $u>0$, on the event $\{\sup_\eta\norm{\Delta_{n,\eta}}\leq u\}$ and for $M_n>u$,
    \begin{align*}
        \sup_{\eta\in[0,1]}
        \int_{\norm{h}>M_n}\phi_{n,\eta}(h)\dd h
        &=
        \sup_{\eta\in[0,1]}
        P\qty(\norm{\Delta_{n,\eta}+V_\eta^{-1/2}Z}>M_n)\\
        &\leq
        P\qty(c^{-1/2}\norm{Z}>M_n-u)\\
        &=
        P\qty(\norm{Z}>\sqrt{c}(M_n-u)).
    \end{align*}
    Since $M_n\to\infty$ and $\sup_\eta\norm{\Delta_{n,\eta}}=O_{P_{n,n_0}}(1)$,
    \begin{equation}
        \sup_{\eta\in[0,1]}
        \int_{\norm{h}>M_n}\phi_{n,\eta}(h)\dd h
        \xrightarrow{P_{n,n_0}}0.
        \label{eq:bvm-normal-tail}
    \end{equation}

    Taking the supremum over $\eta\in[0,1]$ in \eqref{eq:bvm-tv-bound} and combining \eqref{eq:bvm-bound2}, \eqref{eq:bvm-posterior-tail}, and \eqref{eq:bvm-normal-tail}, we obtain
    \begin{equation*}
        \sup_{\eta\in[0,1]}
        d_{\mathrm{TV}}(p_{\mathrm{LAN}}^{(\eta)}(\cdot \mid D,D_0),\phi_{n,\eta}(\cdot))
        \xrightarrow{P_{n,n_0}}0.
    \end{equation*}
    Finally, by invariance of total variation distance under the bijection $h=\sqrt{n}(\theta-\theta_\eta^*)$,
    \begin{equation*}
        \sup_{\eta\in[0,1]}
        d_{\mathrm{TV}}\qty(
        p_{\scriptscriptstyle \mathrm{PP}}^{(\eta)}(\cdot\mid D,D_0),
        \phi(\cdot\mid\hat\theta_{n,\eta},V_\eta^{-1}/n)
        )
        \xrightarrow{P_{n,n_0}}0,
    \end{equation*}
    which proves the result.
\end{proof}

\begin{proof}[Proof of Theorem~\ref{thm:concentration_eta}]
    Let $m(D \mid D_0, \eta) = \int L(D \mid \theta) L(D_0 \mid \theta)^\eta (c_0(\eta))^{-1} \pi_0(\dd \theta)$ denote the marginal likelihood for a fixed $\eta \in [0,1]$.
    For a fixed threshold $\varepsilon \in (0,1]$, the posterior probability that $\eta > \varepsilon$ is
    \begin{equation}
        p(\eta > \varepsilon \mid D, D_0) = \frac{\int_{\varepsilon}^1  \frac{m(D \mid D_0, \eta)}{m(D \mid D_0, 0)} \pi_A(\dd \eta)}{\int_0^1  \frac{m(D \mid D_0, \eta)}{m(D \mid D_0, 0)} \pi_A(\dd\eta)}.
    \label{eq:prob_eta_epsilon}    
    \end{equation}
    
    Let $\bar\ell_1(\theta) = \E_{\theta_1}[\log p_\theta(D^{(1)})]$ and $\bar\ell_0(\theta) = \E_{\theta_0}[\log p_\theta(D_0^{(1)})]$.
    
    We first derive a uniform upper bound for the marginal-likelihood ratio.
    By (B4), $\hat\ell_{n_0} < \infty$ with probability tending to one.
    On this event, for each $\eta > 0$, differentiation under the integral is valid and
    \[
        \dv{\eta} \log{Z_n(\eta)} = nr \int_\Theta \ell_{n_0}(\theta) p_{\scriptscriptstyle \mathrm{PP}}^{(\eta)}(\dd \theta \mid D, D_0).
    \]
    Indeed, 
    \[
        \frac{Z_n(\eta)}{Z_n(0)} = \int_\Theta e^{nr\eta \ell_{n_0}(\theta)} p_D(\dd\theta),
    \]
    and, for fixed $\eta >0$, $x \mapsto |x|e^{nr\eta x}$ is bounded on $(-\infty, \hat\ell_{n_0}]$.
    
    By Lemma~\ref{lemma:bound_exp_loglik}, there exists $\xi_n = o_P(1)$ such that
    \[
        \dv{\eta} \log{Z_n(\eta)} \leq nr\{ \bar\ell_0(\theta_\eta^*) + \xi_n \}, \quad \eta \in (0,1].
    \]
    Since $Z_n(\eta) \to Z_n(0)$ as $\eta \to 0$,
    \[
        \log{\frac{Z_n(\eta)}{Z_n(0)}} = nr \int_0^\eta \int_\Theta \ell_{n_0}(\theta) p_{\scriptscriptstyle \mathrm{PP}}^{(s)}(\dd \theta \mid D, D_0) \dd s \leq nr \int_0^\eta \bar\ell_{0}(\theta_s^*) \dd s + n r \eta \xi_n.
    \]
    
    Since $\ell_{\eta}(\theta) = \bar\ell_{1}(\theta) + \eta r \bar\ell_{0}(\theta)$, Danskin's theorem gives $\dv{\eta} \ell_\eta(\theta_\eta^*) = r\bar\ell_0(\theta_\eta^*)$, and then
    \begin{equation}
        \log{\frac{Z_n(\eta)}{Z_n(0)}} \leq n [\ell_\eta(\theta_\eta^*) - \bar\ell_1(\theta_1)] + n r\eta \xi_n.
    \label{eq:upper_bound_Zn}
    \end{equation}

    We next obtain a lower bound on $c_0(\eta)$.
    Fix $\delta > 0$ sufficiently small.
    By (B1), $\theta_0$ is an interior point of $K$, and by continuity of $\bar\ell_0$ there exists a neighbourhood $U_\delta$ of $\theta_0$ such that $\overline{U}_\delta \subset K$ and $\bar\ell_0(\theta) \geq \bar\ell_0(\theta_0) - \delta$ for every $\theta \in U_\delta$.
    
    Moreover, (B2) implies $\sup_{\theta \in K} |\ell_{n_0}(\theta) - \bar\ell_0(\theta)| = o_P(1)$.
    Thus
    \[
        P_{n,n_0}\qty( \inf_{\theta \in U_\delta} \ell_{n_0} \geq \bar\ell_0(\theta_0) - 2\delta) \to 1,
    \]
    and on this event, simultaneously for every $\eta \in [0,1]$,
    \[
        c_0(\eta) \geq \int_{U_\delta} e^{n_0\eta \ell_{n_0}(\theta)} \pi_0(\dd\theta) \geq \pi_0(U_\delta) \exp{n_0\eta[\bar\ell_0(\theta_0) - 2\delta]}.
    \]
    Therefore
    \begin{equation}
        -\log{c_0(\eta)} \leq -nr\eta \bar \ell_0(\theta_0) + 2nr\eta\delta - \log \pi_0(U_\delta).
    \label{eq:upper_bound_logc0}    
    \end{equation}
    
    Combining \eqref{eq:upper_bound_Zn} and \eqref{eq:upper_bound_logc0}, we have
    \begin{align*}
        \log{\frac{m(D\mid D_0, \eta)}{m(D \mid D_0, 0)}} &= \log{\frac{Z_n(\eta)}{Z_n(0)c_0(\eta)}}\\
        &\leq -n [\bar\ell_1(\theta_1) - \ell_\eta(\theta_\eta^*) + \eta r \bar\ell_0(\theta_0)] + 2nr\eta\delta+ n r\eta \xi_n - \log \pi_0(U_\delta)\\
        &= -n \Psi(\eta) + 2nr\eta\delta+ n r\eta \xi_n - \log \pi_0(U_\delta)
    \end{align*}
    where $\Psi(\eta) := D_{\mathrm{KL}}(P_{\theta_1}, P_{\theta_\eta^*}) + \eta r D_{\mathrm{KL}}(P_{\theta_0}, P_{\theta_\eta^*})$.
    Because $\Psi$ is concave, $\Psi(0) = 0$ and $\Psi(\eta) > 0$ for $\eta > 0$, the ratio $\Psi(\eta)/\eta$ is non-increasing.
    Hence the minimum of $\Psi(\eta)/\eta$ over $(0,1]$ is attained at $\eta = 1$, and for every $\lambda \in (0, \Psi(1))$, we can choose $\delta > 0$ such that $2r\delta < (\Psi(1) - \lambda)/2$.
    Then
    \[
        \log{\frac{m(D\mid D_0, \eta)}{m(D \mid D_0, 0)}} + \lambda n\eta \leq -n\eta[\Psi(1)-\lambda -2r\delta - r\xi_n] - \log{\pi_0(U_\delta)}.
    \]
    Since $\xi_n = o_P(1)$, with probability tending to one the quantity in square brackets is strictly positive.
    Hence
    \[
        \sup_{\eta \in [0,1]} \qty{ \log{\frac{m(D \mid D_0, \eta)}{m(D \mid D_0, 0)}} + \lambda n \eta } = O_P(1).  
    \]
    Equivalently, for some $A_n = O_P(1)$, we have
    \begin{equation*}
        \frac{m(D \mid D_0, \eta)}{m(D \mid D_0, 0)} \leq A_n e^{-\lambda n\eta}
    \end{equation*}
    simultaneously for all $\eta \in [0,1]$.

    Now we bound the denominator in \eqref{eq:prob_eta_epsilon}.
    Since $\pi_A$ is continuous and positive at zero, for all sufficiently large $n$, $\pi_A(\eta)\geq \pi_A(0)/{2}$ for $\eta \in [0,n^{-1}]$.
    By Lemma~\ref{lemma:denom_lower_bound}, there exists $B_n = O_P(1)$ such that
    \begin{align}
        \int_0^1 \frac{m(D\mid D_0,\eta)} {m(D\mid D_0,0)} \pi_A(\dd\eta) \geq \int_0^{1/n} \frac{m(D\mid D_0,\eta)} {m(D\mid D_0,0)} \pi_A(\eta)\dd\eta \geq \frac{\pi_A(0)}{2n}e^{B_n}.
        \label{eq:lower_bound_den_eta_post}
    \end{align}
    
    On the other hand, continuity of $\pi_A$ on $[0,1]$ implies that $\|\pi_A\|_\infty<\infty$.
    Hence, uniformly in $\varepsilon\in(0,1]$,
    \begin{align}
        \int_\varepsilon^1 \frac{m(D\mid D_0,\eta)} {m(D\mid D_0,0)} \pi_A(\dd\eta) \leq A_n\|\pi_A\|_\infty \int_\varepsilon^1 e^{-\lambda n\eta}\dd\eta \leq \frac{A_n\|\pi_A\|_\infty} {\lambda n} e^{-\lambda n\varepsilon}.
        \label{eq:upper_bound_numerator_eta}
    \end{align}
    Combining \eqref{eq:prob_eta_epsilon}, \eqref{eq:lower_bound_den_eta_post}, and \eqref{eq:upper_bound_numerator_eta}, we obtain
    \[
        p(\eta>\varepsilon\mid D,D_0) \leq \frac{2\|\pi_A\|_\infty} {\lambda\pi_A(0)} A_n e^{-B_n} e^{-\lambda n\varepsilon}.
    \]
    Since $A_n=O_P(1)$ and $B_n=O_P(1)$,
    \[
        Q_n := \frac{2\|\pi_A\|_\infty} {\lambda\pi_A(0)} A_n e^{-B_n} = O_P(1).
    \]
    Therefore, $p(\eta>\varepsilon\mid D,D_0) \leq Q_n e^{-\lambda n\varepsilon}$ simultaneously for every $\varepsilon\in(0,1]$.
\end{proof}

\begin{proof}[Proof of Theorem~\ref{thm:npp-consistency}]
    Since all norms in $\R^{d+1}$ are equivalent, it suffices to show the result for $\norm{(\theta,\eta)}_\infty = \max\{\norm{\theta}_\infty, \eta\}$.
    Notice that
    \[
    p(\norm{(\theta, \eta) - (\theta_1,0)} > \varepsilon \mid D, D_0) \leq p(\eta > \varepsilon \mid D, D_0) + p(\norm{\theta - \theta_1} > \varepsilon \mid D, D_0).
    \]
    
    The first term on the right-hand side vanishes by Theorem~\ref{thm:concentration_eta}.
    It remains to show the second also vanishes.
    By assumption the map $\eta \mapsto \theta_\eta^*$ is continuous.
    Then, there exists $\delta > 0$ such that $\norm{\theta_\eta^* - \theta_1} < \varepsilon/4$ for every $\eta < \delta$.
    By the triangle inequality, $\qty{\norm{\theta - \theta_1} > \varepsilon} \subset \qty{\norm{\theta - \theta_\eta^*} > 3\varepsilon/4}$ for every $\eta \in [0,\delta]$.

    By Lemma~\ref{lemma:unif_conv_theta_hat}, the events
    \[
        G_n = \qty{\sup_{\eta \in [0,\delta]} \norm{\hat\theta_{n,\eta} - \theta_\eta^*} \leq \varepsilon/4}
    \]
    satisfy $P_{n,n_0}(G_n) \to 1$ as $n \to \infty$.
    
    We have that
    \begin{align*}
    p(\norm{\theta - \theta_1} > \varepsilon \mid D, D_0) &= \int_0^\delta p_{\mathrm{PP}}^{(\eta)}(\norm{\theta - \theta_1} > \varepsilon)p(\dd \eta \mid D, D_0)\\
    &\quad + \int_\delta^1 p_{\mathrm{PP}}^{(\eta)}(\norm{\theta - \theta_1} > \varepsilon)p(\dd \eta \mid D, D_0)\\
    &\leq \int_0^\delta p_{\mathrm{PP}}^{(\eta)}(\norm{\theta - \theta_1} > \varepsilon)p(\dd \eta \mid D, D_0) + p(\eta \geq \delta \mid D, D_0).
    \end{align*}

    Again, $p(\eta \geq \delta \mid D,D_0)$ vanishes by Theorem~\ref{thm:concentration_eta}.
    On $G_n$, for $\eta \in [0,\delta]$, if $\norm{\theta - \theta_\eta^*} > 3\varepsilon/4$ then by the triangle inequality $\norm{\theta - \hat{\theta}_{n,\eta}} \geq \norm{\theta - \theta_\eta^*} - \norm{\hat\theta_{n,\eta} - \theta_\eta^*} > \varepsilon/2$.
    So on $G_n$,
    \[
    p_{\mathrm{PP}}^{(\eta)}(\norm{\theta - \theta_1} > \varepsilon) \leq p_{\mathrm{PP}}^{(\eta)}\qty(\norm{\theta - \hat\theta_{n,\eta}} > \varepsilon/2)
    \]
    for every $\eta \in [0,\delta]$.
     
    The result follows if we show that
    \[
    \sup_{\eta \in [0,\delta]} p_{\mathrm{PP}}^{(\eta)} \qty(\norm{\theta - \hat\theta_{n,\eta}} > \varepsilon/2) \xrightarrow{P_{n,n_0}} 0.
    \]

    Let $\Phi_{n,\eta}$ denote the $\mathrm{Normal}(\hat\theta_{n,\eta}, V_\eta^{-1}/n)$ distribution.
    By definition of the $d_{\mathrm{TV}}$ distance,
    \[
    \qty|p_{\mathrm{PP}}^{(\eta)} \qty(\norm{\theta - \hat\theta_{n,\eta}} > \varepsilon/2) - \Phi_{n,\eta}\qty(\norm{\theta - \hat\theta_{n,\eta}} > \varepsilon/2)| \leq d_{\mathrm{TV}}(p_{\mathrm{PP}}^{(\eta)}, \Phi_{n,\eta}).
    \]
    Then, by Theorem~\ref{thm:BvM},
    \[
    \sup_{\eta \in [0,\delta]} p_{\mathrm{PP}}^{(\eta)} \qty(\norm{\theta - \hat\theta_{n,\eta}} > \varepsilon/2) \leq \sup_{\eta \in [0,\delta]} \Phi_{n,\eta} \qty(\norm{\theta - \hat\theta_{n,\eta}} > \varepsilon/2) + o_{P_{n,n_0}}(1).
    \]

    By definition, under $\Phi_{n,\eta}$, $\theta-\hat\theta_{n,\eta} \sim \mathrm{Normal}(0, V_\eta^{-1}/n)$.
    Let $Z \sim \mathrm{Normal}(0,I_d)$.
    Then
    \[
    \Phi_{n,\eta} \qty(\norm{\theta - \hat\theta_{n,\eta}} > \varepsilon/2) = \mathbb{P}\qty(\norm{V_\eta^{-1/2}Z} > \frac{\sqrt{n}\varepsilon}{2}).
    \]

    The map $\eta \mapsto V_\eta$ is continuous at 0 and $V_0$ is positive definite.
    Hence there exists $0 < c < \infty$ such that for all $\eta \in [0,\delta]$, $V_\eta \succeq cI_d$.
    Equivalently, $\norm{V_\eta^{-1/2}} \leq c^{-1/2}$.

    For all $\eta \in [0,\delta]$, $\norm{V_\eta^{-1/2} Z} \leq c^{-1/2}\norm{Z}$.
    Therefore
    \[
    \sup_{\eta \in [0,\delta]} \Phi_{n,\eta} \qty(\norm{\theta - \hat\theta_{n,\eta}} > \varepsilon/2) \leq \mathbb{P}\qty( \norm{Z} > \frac{\varepsilon\sqrt{nc}}{2} ).
    \]
    Since $\norm{Z}^2 \sim \chi_d^2$, the right-hand side decays exponentially in $n$, so that
    \[
    \sup_{\eta \in [0,\delta]} \Phi_{n,\eta}\qty(\norm{\theta - \hat\theta_{n,\eta}} > \varepsilon/2) \to 0.
    \]
    This proves the first part.

    Let $\Pi_n$ denote the marginal posterior distribution of $\eta$.
    The marginal posterior of $\theta$ can be written as
    \[
        p(\theta \mid D, D_0) = \int_0^1 p_{\scriptscriptstyle \mathrm{PP}}^{(\eta)}(\theta \mid D, D_0) \Pi_n(\dd\eta).
    \]

    Fix $M > 0$.
    By convexity of the total variation distance,
    \begin{align}
        d_{\mathrm{TV}}(p(\theta \mid D, D_0), \Phi_{n,0}) &\leq \int_0^1 d_{\mathrm{TV}}(p_{\scriptscriptstyle \mathrm{PP}}^{(\eta)}(\theta \mid D, D_0), \Phi_{n,0}) \Pi_n(\dd\eta)\notag \\
        &\leq \sup_{\eta \in [0,1]} d_{\mathrm{TV}}\qty(p_{\scriptscriptstyle \mathrm{PP}}^{(\eta)}(\theta\mid D,D_0), \Phi_{n,\eta})\notag \\
        &\quad + \sup_{\eta \in [0, M/n]} d_{\mathrm{TV}}(\Phi_{n,\eta}, \Phi_{n,0}) + \Pi_n(\eta > M/n).
        \label{eq:tv_dist_theta}
    \end{align}

    Since total variation distance is invariant under bijective transformations, we have
    \[
        d_{\mathrm{TV}}(\Phi_{n,\eta}, \Phi_{n,0}) = d_{\mathrm{TV}} \qty( \mathrm{Normal}(\sqrt n(\hat\theta_{n,\eta} - \hat\theta_{n,0}), V_\eta^{-1}), \mathrm{Normal}(0, V_0^{-1})).
    \]

    The Kullback--Leibler divergence between these two Gaussian measures is
    \begin{align*}
        &D_{\mathrm{KL}}\qty( \mathrm{Normal}(\sqrt n(\hat\theta_{n,\eta} - \hat\theta_{n,0}), V_\eta^{-1}), \mathrm{Normal}(0, V_0^{-1}))\\
        &=\frac{1}{2} \qty[ \tr(V_0 V_\eta^{-1}) -d + \log{\frac{\det V_\eta}{\det V_0}} + n (\hat\theta_{n,\eta} - \hat\theta_{n,0})^\top V_0(\hat\theta_{n,\eta} - \hat\theta_{n,0}) ].
    \end{align*}

    Continuity of $V_\eta$ implies that, for every fixed $M$,
    \[
        \sup_{\eta \in [0,M/n]} \qty| \tr(V_0 V_\eta^{-1}) -d + \log{\frac{\det V_\eta}{\det V_0}} | \to 0,
    \]
    while Lemma~\ref{lemma:perturbed-theta} gives $\sup_{\eta \in [0,M/n]} n (\hat\theta_{n,\eta} - \hat\theta_{n,0})^\top V_0(\hat\theta_{n,\eta} - \hat\theta_{n,0}) \to 0$ in probability.

    Hence the supremum of the KL divergences converges to 0 in probability, and Pinsker's inequality yields
    \begin{equation}
        \sup_{\eta \in [0,M/n]} d_{\mathrm{TV}}(\Phi_{n,\eta}, \Phi_{n,0}) \xrightarrow[]{P_{n,n_0}} 0.
        \label{eq:tv_dist_normal}
    \end{equation}

    Finally, Theorem~\ref{thm:concentration_eta} gives, for some $\lambda > 0$ and $Q_n = O_{P_{n,n_0}}(1)$, $\Pi_n(\eta > M/n) \leq Q_ne^{-\lambda M}$ for all sufficiently large $n$.
    Let $\varepsilon > 0$ and $\zeta > 0$. 
    Since $Q_n = O_{P_{n,n_0}}(1)$, there exists $u < \infty$ such that
    \[
        \limsup_{n \to \infty} P_{n,n_0}(Q_n > u) < \zeta.
    \]
    
    Choose $M$ sufficiently large that $ue^{-\lambda M} < \varepsilon/3$.
    For this fixed $M$, Theorem~\ref{thm:BvM} and \eqref{eq:tv_dist_normal} imply that, with probability tending to one, each of the first two terms on the right-hand side of \eqref{eq:tv_dist_theta} is smaller than $\varepsilon/3$.
    On the event $\{Q_n < u\}$, the third term satisfies $\Pi_n(\eta > M/n) < \varepsilon/3 $.
    Consequently,
    \[
        \limsup_{n \to \infty} P_{n,n_0} \qty[d_{\mathrm{TV}}(p(\theta \mid D,D_0), \Phi_{n,0}) > \varepsilon] \leq \zeta.
    \]
    Since $\zeta > 0$ is arbitrary, $d_{\mathrm{TV}}(p(\theta \mid D,D_0), \Phi_{n,0}) \to 0$ in probability.
    This completes the proof.
\end{proof}

\begin{proof}[Proof of Lemma~\ref{lemma:kl-posterior}]
    We can decompose $D_{\mathrm{KL}}(\rho_{n_0}, p(\cdot \mid D))$ as
    \[
        D_{\mathrm{KL}}(\rho_{n_0}, \pi_0) + \int \log{\frac{L(D \mid \theta_0)}{L(D \mid \theta)} \rho_{n_0}(\dd \theta)} + \log \qty(\int \frac{L(D \mid \theta)}{L(D \mid \theta_0)} \pi_0(\dd \theta)).
    \]
    
    We proceed by bounding each of these terms. By assumption, $D_{\mathrm{KL}}(\rho_{n_0}, \pi_0) \leq n_0 \varepsilon_{n_0}$. For the second term, we have by Fubini's theorem
    \begin{align*}
    \E_{\theta_0} \qty[ \int \log{\frac{L(D \mid \theta_0)}{L(D \mid \theta)} \rho_{n_0}(\dd \theta)} ] &= \int \E_{\theta_0} \qty[ \log \frac{L(D \mid \theta_0)}{L(D \mid \theta)} ] \rho_{n_0}(\dd \theta)\\
    &= n \int D_{\mathrm{KL}}(P_{\theta_0}, P_\theta) \rho_{n_0}(\dd \theta) \leq n \varepsilon_{n_0}.
    \end{align*}
    The variance of this term can also be bounded:
    \begin{align*}
    \mathrm{Var}_{\theta_0} \qty[ \int \log{\frac{L(D \mid \theta_0)}{L(D \mid \theta)} \rho_{n_0}(\dd \theta)} ]
    &= \sum_{i=1}^n \mathrm{Var}_{\theta_0} \qty[ \int \log{\frac{p_{\theta_0}(D^{(i)})}{p_\theta (D^{(i)})} \rho_{n_0}(\dd \theta)} ]\\
    &\leq n \E_{\theta_0} \qty[ \qty( \int\log{\frac{p_{\theta_0}(D^{(i)})}{p_\theta (D^{(i)})}} \rho_{n_0}(\dd \theta))^2 ]\\
    &\leq n \int \E_{\theta_0} \qty[ \log^2 \frac{p_{\theta}(D^{(i)})}{p_{\theta_0} (D^{(i)})} ] \rho_{n_0}(\dd \theta)\\
    &\leq n \varepsilon_{n_0}.
    \end{align*}
    By Chebyshev's inequality, we have that
    \begin{align*}
    \mathbb{P} &\qty[ \int \log \frac{L(D \mid \theta_0)}{L(D \mid \theta)} \rho_{n_0}(\dd \theta) \geq n_0 \varepsilon_{n_0} + \delta_1 ]\\
    &=\mathbb{P} \qty[ \int \log \frac{L(D \mid \theta_0)}{L(D \mid \theta)} \rho_{n_0}(\dd \theta) \geq n \varepsilon_{n_0} + (n_0-n)\varepsilon_{n_0} + \delta_1 ]\\
    &\leq \frac{n\varepsilon_{n_0}}{(\delta_1 + (n_0 - n)\varepsilon_{n_0})^2}.
    \end{align*}

    Finally, we bound the third term in the KL decomposition. Notice that
    \[
    \E_{\theta_0} \qty[ \int  \frac{L(D \mid \theta)}{L(D \mid \theta_0)} \pi_0(\dd \theta)] = \int \E_{\theta_0} \qty[\frac{L(D \mid \theta)}{L(D \mid \theta_0)}] \pi_0(\dd \theta) \leq 1.
    \]
    Therefore, by an application of Markov's inequality
    \[
    \mathbb{P} \qty[ \log \int  \frac{L(D \mid \theta)}{L(D \mid \theta_0)} \pi_0(\dd \theta) \geq \delta_2 ] \leq e^{-\delta_2}.
    \]

    Combining the bounds obtained so far, we conclude that with probability at least $1- e^{-\delta_2} - n\varepsilon_{n_0}/(\delta_1 + (n_0-n)\varepsilon_{n_0})^2$,
    \[
    D_{\mathrm{KL}}(\rho_{n_0}, p(\cdot \mid D)) \leq 2n_0\varepsilon_{n_0} + \delta_1 + \delta_2.
    \]
\end{proof}

\begin{proof}[Proof of Proposition~\ref{prop:unif-renyi-bound}]
    Write $p_D = p(\cdot \mid D)$ for the posterior based only on the current data, and $\mathcal{R}_{n_0}(\theta) := \sum_{j=1}^{n_0} \log\{p_{\theta_0}(D_0^{(j)})/p_\theta(D_0^{(j)})\}$.
    Since $p_{\scriptscriptstyle \mathrm{PP}}^{(\eta)}(\dd\theta \mid D, D_0) \propto e^{-\eta \mathcal{R}_{n_0}(\theta)} p_D(\dd\theta)$, 
    \[
    D_{\mathrm{KL}}(q, p_{\scriptscriptstyle \mathrm{PP}}^{(\eta)}) = \mathcal{A}_\eta(q) + \log \int e^{-\eta \mathcal{R}_{n_0}} \dd p_D,
    \]
    where
    \[
    \mathcal{A}_\eta(q) := \eta \int \mathcal{R}_{n_0} \dd q + D_{\mathrm{KL}}(q, p_D),
    \]
    so $p_{\scriptscriptstyle \mathrm{PP}}^{(\eta)}$ minimises $\mathcal{A}_\eta$ over $\mathcal{F}$.

    For $\eta \in (0,1)$ and fixed $\theta$, independence of the historical observations gives
    \[
    \E_{\theta_0}\qty[ e^{-\eta \mathcal{R}_{n_0}(\theta)} ] = \qty( \int p_\theta^\eta p_{\theta_0}^{1-\eta} \dd \mu )^{n_0} = e^{-(1-\eta)n_0 D_\eta(P_\theta, P_{\theta_0})}.
    \]
    For $\eta > \eta_-$, we have $D_{\eta_-} \leq D_\eta$ by monotonicity of the Rényi divergence.
    Since $p_D$ depends only on $D$, which is independent of $D_0$, Fubini's theorem gives, for every $\eta \in [\eta_-, \eta_+]$, that $\E[\mathcal{W}(\eta) \mid D] \leq 1$, where
    \[
    \mathcal{W}(\eta) := \int \exp\qty{-\eta \mathcal{R}_{n_0}(\theta) + (1-\eta)n_0D_{\eta_-}(P_\theta, P_{\theta_0})} p_D(\dd\theta).
    \]

    For each $\theta$ the exponent is affine in $\eta$, so $\eta \mapsto \mathcal{W}(\eta)$ is convex, and $\sup_{\eta \in [\eta_-, \eta_+]} \mathcal{W}(\eta) = \max\{\mathcal{W}(\eta_-), \mathcal{W}(\eta_+)\}$.
    By Markov's inequality at the two endpoints, with probability at least $1-\zeta_1$, $\mathcal{W}(\eta) \leq 2/\zeta_1$ for every $\eta \in [\eta_-, \eta_+]$.
    On this event, the Donsker--Varadhan variational formula gives, for every $\eta \in [\eta_-, \eta_+]$ and every $q \ll p_D$,
    \begin{equation}
        (1-\eta)n_0 \int D_{\eta_-}\dd q \leq \mathcal{A}_\eta(q) + \log\frac{2}{\zeta_1}.
        \label{eq:dv_unif}
    \end{equation}
    
    The remaining events do not depend on $\eta$.
    By \eqref{eq:thm_3_cond_1} and as in the proof of Lemma~\ref{lemma:kl-posterior}, the mean and the variance of $\int \mathcal{R}_{n_0}\dd\rho_{n_0}$ are both at most $n_0\varepsilon_{n_0}$, so Chebyshev's inequality gives $\int \mathcal{R}_{n_0}\dd\rho_{n_0} \leq n_0\varepsilon_{n_0} + \sqrt{n_0\varepsilon_{n_0}/\zeta_2}$ with probability at least $1-\zeta_2$.
    By \eqref{eq:thm_3_cond_2}, $D_{\mathrm{KL}}(\rho_{n_0},p_D)\leq n_0\varepsilon_{n_0}$ with probability at least $1-\delta_{n_0}$.
    On both events, for every $\eta\in[\eta_-,\eta_+]$,
    \[
    \mathcal{A}_\eta(\rho_{n_0}) \leq n_0\qty{(1+\eta)\varepsilon_{n_0} + \eta\sqrt{\frac{\varepsilon_{n_0}}{n_0\zeta_2}}}.
    \]
    On the intersection of these events, which has probability at least $1-\zeta_1-\zeta_2-\delta_{n_0}$, take $q = \tilde p_{\scriptscriptstyle \mathrm{PP}}^{(\eta)}$ in \eqref{eq:dv_unif} and use $\mathcal{A}_\eta(\tilde p_{\scriptscriptstyle \mathrm{PP}}^{(\eta)})\leq\mathcal{A}_\eta(\rho_{n_0})$.
    Dividing by $(1-\eta)n_0$ yields \eqref{eq:unif-renyi-bound}, simultaneously for every $\eta\in[\eta_-,\eta_+]$.
\end{proof}

\begin{proof}[Proof of Corollary~\ref{cor:conc-vnpp}]
    We have $q_T^* = \tilde p_{\scriptscriptstyle \mathrm{PP}}^{(\bar\eta)}$.
    Apply Proposition~\ref{prop:unif-renyi-bound} with $\zeta_1 = 2e^{-n_0\varepsilon_{n_0}}$ and $\zeta_2 = (n_0\varepsilon_{n_0})^{-1}$, which lie in $(0,1)$ for large $n_0$.
    The right-hand side of \eqref{eq:unif-renyi-bound} then equals $2(1+\eta)\varepsilon_{n_0}/(1-\eta)$, which is increasing in $\eta$, so on the event of the proposition intersected with $\{\bar\eta\in[\eta_-,\eta_+]\}$ it is at most $2(1+\eta_+)\varepsilon_{n_0}/(1-\eta_+)$ at $\eta=\bar\eta$.
\end{proof}

\section{Supplementary figures}
\label{sec:suppfig}

\begin{figure}[H]
    \centering
    \includegraphics[width=\linewidth]{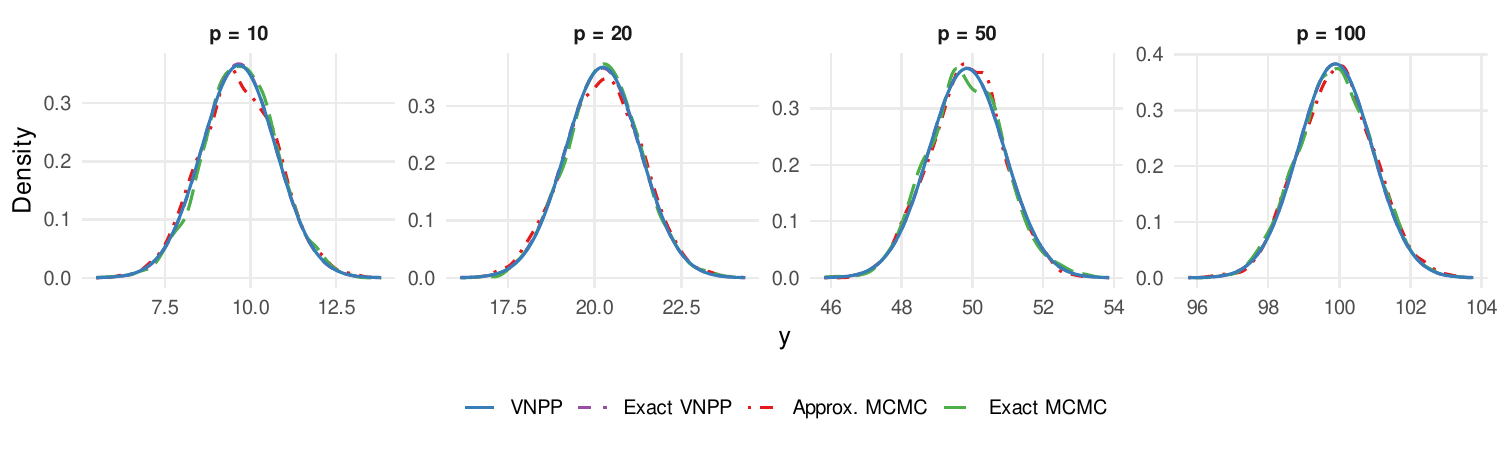}
    \caption{Posterior predictive distributions of $y \sim \mathrm{Normal}(\beta^\top (1,\dots,1), \sigma^2)$ for dimension $p \in \{10, 20, 50, 100\}$ for the approximate MCMC, exact MCMC and the variational approximation.}
    \label{fig:lin_reg_post_pred}
\end{figure}

\begin{figure}[H]
    \centering
    \includegraphics[width=\linewidth]{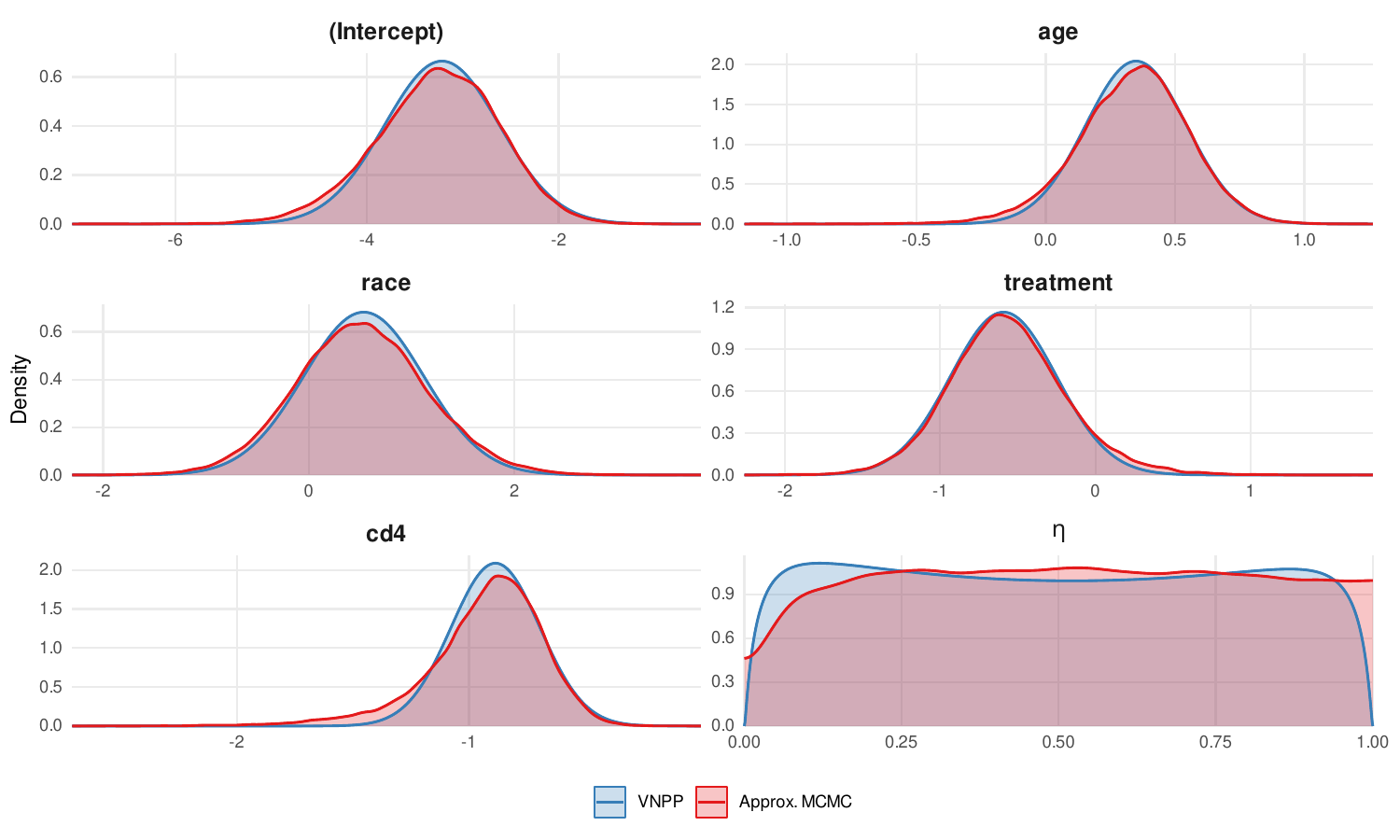}
    \caption{\textbf{Comparison of marginal posterior distributions for the logistic regression parameters and $\eta$.}
    Approximate MCMC \citep{Carvalho2021,Han2023} is shown in red and VNPP is shown in blue and we can see a great degree of overlap. In this figure we show the actual coefficient ($\boldsymbol{\beta}$) posteriors whereas Figure~\ref{fig:log_reg_odds_ratio} shows the odds ratios ($\exp(\boldsymbol{\beta})$), which are the usual parameter of interest.}
    \label{fig:log_reg_marginals}
\end{figure}

\begin{figure}[H]
    \centering
    \includegraphics[width=\linewidth]{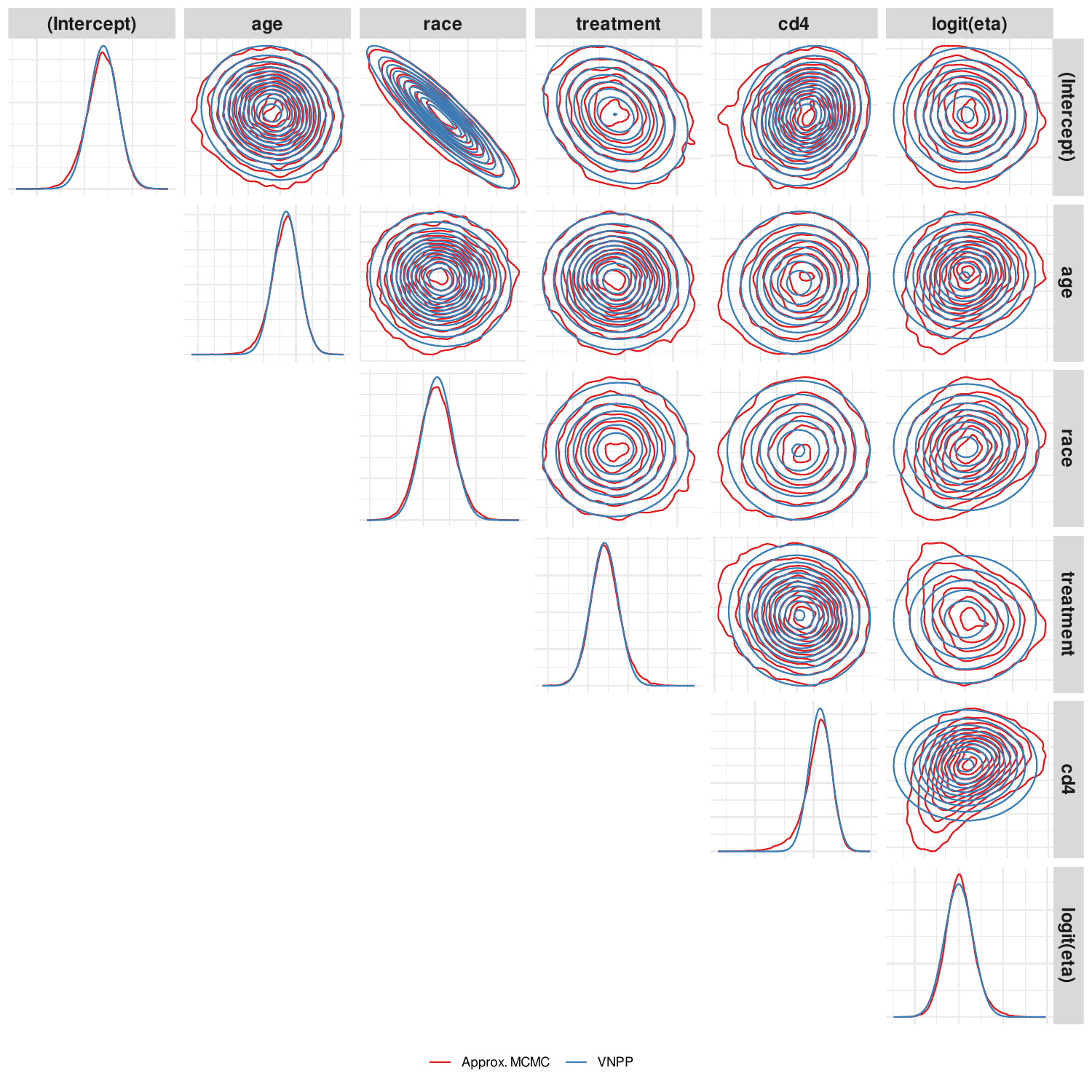}
    \caption{\textbf{Comparison of bivariate marginal distributions for the logistic regression coefficients and $\operatorname{logit}(\eta)$}.
    The mismatch between the VNPP approximation and the reference implementation (approximate MCMC as in \citealp{Carvalho2021}) seems to be due to the non-spherical correlations between $\operatorname{logit}(\eta)$ and some of the coefficients (especially cd4).
    }
    \label{fig:log_reg_bivariates}
\end{figure}

%% file: refs.bib
@article{Chen1985,
  title={On asymptotic normality of limiting density functions with {B}ayesian implications},
  author={Chen, Chan-Fu},
  journal={Journal of the Royal Statistical Society, Series B (Methodological)},
  volume={47},
  number={3},
  pages={540--546},
  year={1985}
}

@article{Ibrahim2000,
  title={Power prior distributions for regression models},
  author={Ibrahim, Joseph G. and Chen, Ming-Hui},
  journal={Statistical Science},
  volume={15},
  number={1},
  pages={46--60},
  year={2000}
}

@article{Ibrahim2003,
  title={On optimality properties of the power prior},
  author={Ibrahim, Joseph G. and Chen, Ming-Hui and Sinha, Debajyoti},
  journal={Journal of the American Statistical Association},
  volume={98},
  number={461},
  pages={204--213},
  year={2003}
}

@article{Chen2006,
  title={The relationship between the power prior and hierarchical models},
  author={Chen, Ming-Hui and Ibrahim, Joseph G.},
  journal={Bayesian Analysis},
  volume={1},
  number={3},
  pages={551--574},
  year={2006}
}

@article{Duan2006a,
  title={Using power priors to improve the binomial test of water quality},
  author={Duan, Yuyan and Smith, Eric P. and Ye, Keying},
  journal={Journal of Agricultural, Biological, and Environmental Statistics},
  volume={11},
  number={2},
  pages={151--168},
  year={2006},
  doi={10.1198/108571106X110919}
}

@article{Neuenschwander2009,
  title={A note on the power prior},
  author={Neuenschwander, Beat and Branson, Michael and Spiegelhalter, David J.},
  journal={Statistics in Medicine},
  volume={28},
  number={28},
  pages={3562--3566},
  year={2009}
}

@incollection{Grunwald2012,
  title={The safe {B}ayesian: learning the learning rate via the mixability gap},
  author={Gr{\"u}nwald, Peter},
  booktitle={Algorithmic Learning Theory: 23rd International Conference, ALT 2012},
  series={Lecture Notes in Computer Science},
  volume={7568},
  pages={169--183},
  year={2012},
  publisher={Springer},
  address={Berlin}
}

@article{Ibrahim2012,
  title={{B}ayesian methods in clinical trials: a {B}ayesian analysis of {ECOG} trials {E1684} and {E1690}},
  author={Ibrahim, Joseph G. and Chen, Ming-Hui and Chu, Haitao},
  journal={BMC Medical Research Methodology},
  volume={12},
  pages={183},
  year={2012}
}

@article{Kleijn2012,
  author={Kleijn, B. J. K. and van der Vaart, A. W.},
  title={The {B}ernstein--von {M}ises theorem under misspecification},
  journal={Electronic Journal of Statistics},
  volume={6},
  pages={354--381},
  year={2012},
  doi={10.1214/12-EJS675}
}

@book{Gelman2013,
  title={{B}ayesian Data Analysis},
  author={Gelman, Andrew and Carlin, John B. and Stern, Hal S. and Dunson, David B. and Vehtari, Aki and Rubin, Donald B.},
  edition={Third},
  year={2013},
  publisher={Chapman and Hall/CRC},
  address={Boca Raton, FL}
}

@book{Berger2013,
  title={Statistical Decision Theory and {B}ayesian Analysis},
  author={Berger, James O.},
  edition={Second},
  year={1985},
  publisher={Springer},
  address={New York}
}

@article{Pawel2023,
  title={Normalized power priors always discount historical data},
  author={Pawel, Samuel and Aust, Frederik and Held, Leonhard and Wagenmakers, Eric-Jan},
  journal={Stat},
  volume={12},
  number={1},
  pages={e591},
  year={2023}
}

@article{Ibrahim2015,
  title={The power prior: theory and applications},
  author={Ibrahim, Joseph G. and Chen, Ming-Hui and Gwon, Yeongjin and Chen, Fang},
  journal={Statistics in Medicine},
  volume={34},
  number={28},
  pages={3724--3749},
  year={2015}
}

@article{Bissiri2016,
  title={A general framework for updating belief distributions},
  author={Bissiri, Pier Giovanni and Holmes, Chris C. and Walker, Stephen G.},
  journal={Journal of the Royal Statistical Society, Series B (Statistical Methodology)},
  volume={78},
  number={5},
  pages={1103--1130},
  year={2016}
}

@article{Carpenter2017,
  title={{S}tan: a probabilistic programming language},
  author={Carpenter, Bob and Gelman, Andrew and Hoffman, Matthew D. and Lee, Daniel and Goodrich, Ben and Betancourt, Michael and Brubaker, Marcus and Guo, Jiqiang and Li, Peter and Riddell, Allen},
  journal={Journal of Statistical Software},
  volume={76},
  number={1},
  pages={1--32},
  year={2017},
  doi={10.18637/jss.v076.i01}
}

@article{Holmes2017,
  title={Assigning a value to a power likelihood in a general {B}ayesian model},
  author={Holmes, Chris C. and Walker, Stephen G.},
  journal={Biometrika},
  volume={104},
  number={2},
  pages={497--503},
  year={2017}
}

@article{Miller2019,
  author={Miller, Jeffrey W. and Dunson, David B.},
  title={Robust {B}ayesian inference via coarsening},
  journal={Journal of the American Statistical Association},
  volume={114},
  number={527},
  pages={1113--1125},
  year={2019},
  doi={10.1080/01621459.2018.1469995}
}

@article{Park2018,
  title={{B}ayesian inference in the presence of intractable normalizing functions},
  author={Park, Jaewoo and Haran, Murali},
  journal={Journal of the American Statistical Association},
  volume={113},
  number={523},
  pages={1372--1390},
  year={2018}
}

@article{Bhattacharya2019,
  author={Bhattacharya, Anirban and Pati, Debdeep and Yang, Yun},
  title={{B}ayesian fractional posteriors},
  journal={The Annals of Statistics},
  volume={47},
  number={1},
  pages={39--66},
  year={2019}
}

@article{Alquier2020,
  author={Alquier, Pierre and Ridgway, James},
  title={Concentration of tempered posteriors and of their variational approximations},
  journal={The Annals of Statistics},
  volume={48},
  number={3},
  pages={1475--1497},
  year={2020},
  doi={10.1214/19-AOS1855}
}

@misc{FDA2020,
  title={Interacting with the {FDA} on complex innovative trial designs for drugs and biological products: guidance for industry},
  author={{US Food and Drug Administration}},
  howpublished={U.S. Department of Health and Human Services, Food and Drug Administration, Silver Spring, MD},
  month=dec,
  year={2020},
  note={\url{https://www.fda.gov/media/130897/download}}
}

@article{Park2020,
  title={A function emulation approach for doubly intractable distributions},
  author={Park, Jaewoo and Haran, Murali},
  journal={Journal of Computational and Graphical Statistics},
  volume={29},
  number={1},
  pages={66--77},
  year={2020}
}

@article{Carvalho2021,
  author={Carvalho, Luiz Max and Ibrahim, Joseph G.},
  title={On the normalized power prior},
  journal={Statistics in Medicine},
  volume={40},
  number={24},
  pages={5251--5275},
  year={2021}
}

@article{Medina2022,
  title={On the robustness to misspecification of $\alpha$-posteriors and their variational approximations},
  author={{Avella Medina}, Marco and {Montiel Olea}, Jos{\'e} Luis and Rush, Cynthia and Velez, Amilcar},
  journal={Journal of Machine Learning Research},
  volume={23},
  number={147},
  pages={1--51},
  year={2022}
}

@article{Ye2022,
  title={Normalized power prior {B}ayesian analysis},
  author={Ye, Keying and Han, Zifei and Duan, Yuyan and Bai, Tianyu},
  journal={Journal of Statistical Planning and Inference},
  volume={216},
  pages={29--50},
  year={2022}
}

@article{Kucukelbir2017,
  author={Kucukelbir, Alp and Tran, Dustin and Ranganath, Rajesh and Gelman, Andrew and Blei, David M.},
  title={Automatic differentiation variational inference},
  journal={Journal of Machine Learning Research},
  volume={18},
  number={14},
  pages={1--45},
  year={2017}
}

@article{Mohamed2020,
  author={Mohamed, Shakir and Rosca, Mihaela and Figurnov, Michael and Mnih, Andriy},
  title={{M}onte {C}arlo gradient estimation in machine learning},
  journal={Journal of Machine Learning Research},
  volume={21},
  number={132},
  pages={1--62},
  year={2020}
}

@article{Zhang2020,
  author={Zhang, Fengshuo and Gao, Chao},
  title={Convergence rates of variational posterior distributions},
  journal={The Annals of Statistics},
  volume={48},
  number={4},
  pages={2180--2207},
  year={2020}
}

@article{Ghosal2000,
  author={Ghosal, Subhashis and Ghosh, Jayanta K. and van der Vaart, Aad W.},
  title={Convergence rates of posterior distributions},
  journal={The Annals of Statistics},
  volume={28},
  number={2},
  pages={500--531},
  year={2000}
}

@article{Yang2020,
  author={Yang, Yun and Pati, Debdeep and Bhattacharya, Anirban},
  title={$\alpha$-variational inference with statistical guarantees},
  journal={The Annals of Statistics},
  volume={48},
  number={2},
  pages={886--905},
  year={2020}
}

@article{Blei2017,
  author={Blei, David M. and Kucukelbir, Alp and McAuliffe, Jon D.},
  title={Variational inference: a review for statisticians},
  journal={Journal of the American Statistical Association},
  volume={112},
  number={518},
  pages={859--877},
  year={2017},
  doi={10.1080/01621459.2017.1285773}
}

@article{Jordan1999,
  author={Jordan, Michael I. and Ghahramani, Zoubin and Jaakkola, Tommi S. and Saul, Lawrence K.},
  title={An introduction to variational methods for graphical models},
  journal={Machine Learning},
  volume={37},
  number={2},
  pages={183--233},
  year={1999},
  doi={10.1023/A:1007665907178}
}

@article{Andersen1982,
  author={Andersen, P. K. and Gill, R. D.},
  title={{C}ox's regression model for counting processes: a large sample study},
  journal={The Annals of Statistics},
  volume={10},
  number={4},
  pages={1100--1120},
  year={1982}
}

@incollection{Tieleman2008,
  author={Tieleman, Tijmen},
  title={Training restricted {B}oltzmann machines using approximations to the likelihood gradient},
  booktitle={Proceedings of the 25th International Conference on Machine Learning},
  pages={1064--1071},
  year={2008},
  publisher={Association for Computing Machinery},
  address={New York}
}

@misc{Song2021,
  title={How to train your energy-based models},
  author={Song, Yang and Kingma, Diederik P.},
  howpublished={arXiv:2101.03288},
  year={2021}
}

@book{Vaart2000,
  title={Asymptotic Statistics},
  author={van der Vaart, Aad W.},
  series={Cambridge Series in Statistical and Probabilistic Mathematics},
  volume={3},
  year={2000},
  publisher={Cambridge University Press},
  address={Cambridge}
}

@manual{R,
  title={R: A Language and Environment for Statistical Computing},
  author={{R Core Team}},
  organization={R Foundation for Statistical Computing},
  address={Vienna, Austria},
  year={2026},
  url={https://www.R-project.org/}
}

@article{Grunwald2017,
  author={Gr{\"u}nwald, Peter and van Ommen, Thijs},
  title={Inconsistency of {B}ayesian inference for misspecified linear models, and a proposal for repairing it},
  journal={Bayesian Analysis},
  volume={12},
  number={4},
  pages={1069--1103},
  year={2017},
  doi={10.1214/17-BA1085}
}

@article{alt2025hdbayes,
  title={{hdbayes}: an {R} package for {B}ayesian analysis of generalized linear models using historical data},
  author={Alt, Ethan M. and Chen, Xinxin and Carvalho, Luiz Max and Ibrahim, Joseph G.},
  journal={The R Journal},
  volume={18},
  number={1},
  pages={69--93},
  year={2026},
  doi={10.32614/RJ-2026-010}
}

@article{friedman1982piecewise,
  title={Piecewise exponential models for survival data with covariates},
  author={Friedman, Michael},
  journal={The Annals of Statistics},
  volume={10},
  number={1},
  pages={101--113},
  year={1982},
  doi={10.1214/aos/1176345693}
}

@article{Knoblauch2022,
  title={An optimization-centric view on {B}ayes' rule: reviewing and generalizing variational inference},
  author={Knoblauch, Jeremias and Jewson, Jack and Damoulas, Theodoros},
  journal={Journal of Machine Learning Research},
  volume={23},
  number={132},
  pages={1--109},
  year={2022}
}

@article{Han2023,
  title={On efficient posterior inference in normalized power prior {B}ayesian analysis},
  author={Han, Zifei and Zhang, Qiang and Wang, Min and Ye, Keying and Chen, Ming-Hui},
  journal={Biometrical Journal},
  volume={65},
  number={5},
  pages={2200194},
  year={2023}
}

@article{Chen2024,
  title={Power priors for leveraging historical data: looking back and looking forward},
  author={Chen, Ming-Hui and Guan, Zhe and Lin, Min and Sun, Max},
  journal={Journal of Data Science},
  volume={23},
  number={1},
  pages={1--30},
  year={2025},
  doi={10.6339/24-JDS1161}
}

@article{Lesaffre2024,
  author={Lesaffre, Emmanuel and Qi, Hongchao and Banbeta, Akalu and van Rosmalen, Joost},
  title={A review of dynamic borrowing methods with applications in pharmaceutical research},
  journal={Brazilian Journal of Probability and Statistics},
  volume={38},
  number={1},
  pages={1--31},
  year={2024},
  doi={10.1214/24-BJPS598}
}

@article{Zhang2024,
  author={Zhang, Yangfan and Yang, Yun},
  title={{B}ayesian model selection via mean-field variational approximation},
  journal={Journal of the Royal Statistical Society, Series B (Statistical Methodology)},
  volume={86},
  number={3},
  pages={742--770},
  year={2024},
  doi={10.1093/jrsssb/qkad164}
}

@article{durmus2019,
  author={Durmus, Alain and Moulines, {\'E}ric},
  title={High-dimensional {B}ayesian inference via the unadjusted {L}angevin algorithm},
  journal={Bernoulli},
  volume={25},
  number={4A},
  pages={2854--2882},
  year={2019}
}

@incollection{Bengtsson2008,
  title={Curse-of-dimensionality revisited: collapse of the particle filter in very large scale systems},
  author={Bengtsson, Thomas and Bickel, Peter and Li, Bo},
  booktitle={Probability and Statistics: Essays in Honor of {D}avid {A}. {F}reedman},
  editor={Nolan, Deborah and Speed, Terry},
  series={Institute of Mathematical Statistics Collections},
  volume={2},
  pages={316--334},
  publisher={Institute of Mathematical Statistics},
  address={Beachwood, OH},
  year={2008},
  doi={10.1214/193940307000000518}
}

@misc{FDA2026,
  title={Use of {B}ayesian methodology in clinical trials of drug and biological products: draft guidance for industry},
  author={{US Food and Drug Administration}},
  howpublished={U.S. Department of Health and Human Services, Food and Drug Administration, Silver Spring, MD},
  month=jan,
  year={2026},
  note={Docket FDA-2025-D-3217}
}

@article{Lee2026,
  title={Embracing {B}ayesian methods in clinical trials: {FDA}'s long-awaited draft guidance},
  author={Lee, J. Jack and Harrell, Jr., Frank E. and LaVange, Lisa M. and Spiegelhalter, David J.},
  journal={JAMA},
  volume={335},
  number={19},
  pages={1664--1666},
  year={2026}
}

@article{E1684,
  author={Kirkwood, John M. and Strawderman, Myla H. and Ernstoff, Marc S. and Smith, Thomas J. and Borden, Ernest C. and Blum, Ronald H.},
  title={Interferon alfa-2b adjuvant therapy of high-risk resected cutaneous melanoma: the {E}astern {C}ooperative {O}ncology {G}roup trial {EST} 1684},
  journal={Journal of Clinical Oncology},
  volume={14},
  number={1},
  pages={7--17},
  year={1996}
}

@article{E1690,
  author={Kirkwood, John M. and Ibrahim, Joseph G. and Sondak, Vernon K. and Richards, Jon and Flaherty, Lawrence E. and Ernstoff, Marc S. and Smith, Thomas J. and Rao, Uma and Steele, Mary and Blum, Ronald H.},
  title={High- and low-dose interferon alfa-2b in high-risk melanoma: first analysis of intergroup trial {E1690/S9111/C9190}},
  journal={Journal of Clinical Oncology},
  volume={18},
  number={12},
  pages={2444--2458},
  year={2000}
}

@article{Friel2008,
  title={Marginal likelihood estimation via power posteriors},
  author={Friel, Nial and Pettitt, Anthony N.},
  journal={Journal of the Royal Statistical Society, Series B (Statistical Methodology)},
  volume={70},
  number={3},
  pages={589--607},
  year={2008}
}

@article{Shen2026,
  title={Optimal priors for the discounting parameter of the normalized power prior},
  author={Shen, Yueqi and Carvalho, Luiz Max and Psioda, Matthew A. and Ibrahim, Joseph G.},
  journal={Statistica Sinica},
  volume={36},
  number={2},
  pages={843--866},
  year={2026},
  doi={10.5705/ss.202023.0208}
}

@misc{Chen2026,
  title={From priors to performance: enhancing statistical efficiency with {B}ayesian dynamic borrowing},
  author={Chen, Xinxin and Braga, Ezequiel and Ibrahim, Joseph G. and Carvalho, Luiz Max and Alt, Ethan M.},
  howpublished={arXiv:2609.13976},
  year={2026}
}

@unpublished{Braga2026,
  title={Normalised power prior for multiple historical datasets},
  author={Braga, Ezequiel and Oliveira, Yure and Ibrahim, Joseph G. and Carvalho, Luiz Max},
  note={Manuscript in preparation},
  year={2026}
}

@incollection{Huber1967,
  title={The behavior of maximum likelihood estimates under nonstandard conditions},
  author={Huber, Peter J.},
  booktitle={Proceedings of the Fifth {B}erkeley Symposium on Mathematical Statistics and Probability},
  editor={Le Cam, Lucien M. and Neyman, Jerzy},
  volume={1},
  pages={221--233},
  year={1967},
  publisher={University of California Press},
  address={Berkeley, CA}
}

@article{Gronau2020,
  title={{bridgesampling}: an {R} package for estimating normalizing constants},
  author={Gronau, Quentin F. and Singmann, Henrik and Wagenmakers, Eric-Jan},
  journal={Journal of Statistical Software},
  volume={92},
  number={10},
  pages={1--29},
  year={2020},
  doi={10.18637/jss.v092.i10}
}

@incollection{Haran2026,
  author={Haran, Murali and Kang, Bokgyeong and Park, Jaewoo},
  title={Algorithms for models with intractable normalizing functions},
  booktitle={Handbook of {M}arkov Chain {M}onte {C}arlo},
  publisher={Chapman and Hall/CRC},
  address={Boca Raton, FL},
  year={2026},
  chapter={15},
  pages={397--417},
  doi={10.1201/9781003453420-15}
}

@article{Wang2019,
  title={Frequentist consistency of variational {B}ayes},
  author={Wang, Yixin and Blei, David M.},
  journal={Journal of the American Statistical Association},
  volume={114},
  number={527},
  pages={1147--1161},
  year={2019}
}

@article{DeBortoli2021,
  title={Efficient stochastic optimisation by unadjusted {L}angevin {M}onte {C}arlo: application to maximum marginal likelihood and empirical {B}ayesian estimation},
  author={De Bortoli, Valentin and Durmus, Alain and Pereyra, Marcelo and Vidal, Ana F.},
  journal={Statistics and Computing},
  volume={31},
  number={3},
  pages={29},
  year={2021}
}

@incollection{Dalalyan2017,
  title={Further and stronger analogy between sampling and optimization: {L}angevin {M}onte {C}arlo and gradient descent},
  author={Dalalyan, Arnak},
  booktitle={Proceedings of the 2017 Conference on Learning Theory},
  series={Proceedings of Machine Learning Research},
  volume={65},
  pages={678--689},
  year={2017},
  publisher={PMLR}
}

@article{Miller2021,
  title={Asymptotic normality, concentration, and coverage of generalized posteriors},
  author={Miller, Jeffrey W.},
  journal={Journal of Machine Learning Research},
  volume={22},
  number={168},
  pages={1--53},
  year={2021}
}

@misc{Kingma2014,
  title={Adam: a method for stochastic optimization},
  author={Kingma, Diederik P. and Ba, Jimmy},
  howpublished={arXiv:1412.6980},
  year={2014}
}

@article{Bracher2021,
  title={Evaluating epidemic forecasts in an interval format},
  author={Bracher, Johannes and Ray, Evan L. and Gneiting, Tilmann and Reich, Nicholas G.},
  journal={PLoS Computational Biology},
  volume={17},
  number={2},
  pages={e1008618},
  year={2021},
  doi={10.1371/journal.pcbi.1008618}
}
